%% file: main.tex
\documentclass[11pt,a4paper]{article}

\usepackage[T1]{fontenc}
\usepackage{lmodern}
\usepackage[margin=1in]{geometry}
\usepackage{amsmath,amssymb,amsthm}
\usepackage{graphicx}
\graphicspath{{art/}}
\usepackage{booktabs}
\usepackage{multirow}
\usepackage{threeparttable}

\usepackage[plain,noend]{algorithm2e}

\usepackage[authoryear,round]{natbib}
\usepackage{authblk}
\usepackage[hidelinks,hypertexnames=false]{hyperref}
\usepackage{cleveref}

\theoremstyle{plain}
\newtheorem{theorem}{Theorem}
\newtheorem{lemma}{Lemma}

\newtheorem{corollary}{Corollary}
\theoremstyle{definition}
\newtheorem{assumption}{Assumption}

\theoremstyle{remark}

\newcommand\indep{\mathrel{\perp\!\!\!\perp}}

\newenvironment{keywords}
  {\par\smallskip\noindent\textbf{Keywords:}\ }
  {\par\medskip}

\hypersetup{
  pdftitle={Efficient Inference for Quantile Treatment Effects under Right Censoring},
  pdfauthor={Yijia Zhang, Huijuan Ma, Yong Zhou}
}

\title{Efficient Inference for Quantile Treatment Effects under Right Censoring}
\author[1]{Yijia Zhang}
\author[1]{Huijuan Ma}
\author[1]{Yong Zhou}
\affil[1]{KLATASDS-MOE, School of Statistics, East China Normal University,
Shanghai 200062, China}
\affil[ ]{\small\texttt{52304404005@stu.ecnu.edu.cn};
\texttt{hjma@fem.ecnu.edu.cn}; \texttt{yzhou@fem.ecnu.edu.cn}}
\date{}

\begin{document}

\maketitle

\begin{abstract}
Marginal quantile treatment effects (QTEs) quantify treatment differences in the time required to reach the same cumulative mortality level, providing clinically interpretable comparisons across the survival distribution. Reliable estimation is challenging when survival times are right censored and censoring depends on baseline covariates. We develop doubly robust and efficient estimators of marginal QTEs based on efficient influence functions and incorporate cross-fitting to facilitate flexible nuisance estimation. For inference, we provide Wald intervals and a theoretically justified fixed-nuisance bootstrap that avoids repeated nuisance fitting and explicit marginal density estimation. 
Simulations demonstrate the superior performance of the proposed estimation and inference methods with finite samples.
We apply the proposed methods to the NPC-9901 nasopharyngeal carcinoma trial, where estimated QTEs favored chemoradiotherapy over radiotherapy and were largest near the middle quantiles. The estimated median difference was 4.75 years, with a pointwise confidence interval excluding zero.
\end{abstract}

\begin{keywords}
Causal inference; Double robustness; Efficient influence function; Quantile treatment effect; Right censoring.
\end{keywords}

\section{Introduction} 
\label{sec:intro}

For patients with regionally advanced nasopharyngeal carcinoma, adding chemotherapy to radiotherapy may improve tumor control, but treatment-related toxicity and noncancer deaths can limit the gain in overall survival. The NPC-9901 randomized trial compared concurrent-adjuvant chemoradiotherapy (CRT) with radiotherapy alone (RT) among these patients \citep{lee2010randomized}. Reported overall survival rates were 68\% under CRT and 64\% under RT at 5 years, and 62\% and 49\%, respectively, at 10 years \citep{lee2010randomized, lee2017multicenter}. These fixed-time comparisons describe differences in survival probabilities but do not directly quantify treatment differences in units of time. A complementary clinical question is how much the time to a given cumulative mortality level would differ if the same target population received CRT rather than RT, and whether this difference varies across mortality levels. Estimating these population-level survival-time contrasts requires accounting for right censoring, as the censoring rate in the NPC-9901 data is 47.4\%.

Marginal quantile treatment effects (QTEs) express this comparison as differences between corresponding quantiles of the potential survival-time distributions \citep{firpo2007efficient}. This marginal target differs from the conditional quantiles studied in censored quantile regression \citep{powell1986censored, portnoy2003censored, peng2008survival}, since averaging conditional quantiles generally does not recover marginal quantiles. For uncensored outcomes, \citet{firpo2007efficient} developed semiparametrically efficient QTE estimators. \citet{cheng2025inverting} developed an inverse estimating equation framework for causal quantiles, including debiased estimation and efficiency theory, without explicitly treating right-censored survival outcomes. For right-censored outcomes, \citet{sant2016program} proposed the two-step Kaplan--Meier (2SKM) framework for estimation and inference on marginal QTEs.

The basic 2SKM formulation does not generally accommodate settings in which event and censoring times are independent conditional on treatment and baseline covariates. It requires independence within treatment groups, together with additional restrictions on the relationship between covariates and censoring. Its theory also relies on consistent first-step nuisance estimation and does not establish double robustness. Under conditionally independent censoring, efficient influence function-based estimators of treatment-specific survival curves are available \citep{hubbard2000nonparametric, bai2013doubly, westling2024inference}. These methods provide a natural foundation for marginal QTE estimation through inversion. For QTEs, however, the unknown target quantiles enter the nuisance functions in the estimating equations \citep{kallus2024localized}, and the influence functions involve the marginal event-time densities at these quantiles. Establishing valid inference therefore requires controlling nuisance-estimation error near the target quantiles and numerical error in solving the quantile equations.

We develop estimators and pointwise inference procedures for marginal QTEs under right censoring. Our contributions are threefold. First, we derive the efficient influence functions (EIFs) and semiparametric efficiency bounds for treatment-specific survival quantiles and QTEs. Second, we construct cross-fitted estimating equations that accommodate flexible nuisance estimation and provide grid-search and iterative implementations.  
The estimators are consistent if either the conditional event-time survival function is consistently estimated or both the treatment mechanism and the conditional censoring survival function are consistently estimated. When all nuisance functions are consistently estimated at suitable rates and the required numerical accuracy conditions hold, the estimators are asymptotically linear and attain the semiparametric efficiency bound. Our analysis accounts for both nuisance-estimation error and approximate root-finding error. Third, we provide pointwise Wald inference and establish the asymptotic validity of a fixed-nuisance bootstrap, which avoids repeated nuisance fitting and explicit marginal density estimation. In NPC-9901, estimated QTEs favored CRT over RT and were largest near the middle quantiles. The estimated median difference was 4.75 years, with a pointwise confidence interval excluding zero.



\section{Notation, Estimands, and Identification} \label{sec:nota-iden}


Let $X \in \mathbb{R}^{p}$ denote the vector of the pretreatment covariates and $A \in \{1,0\}$ the binary treatment indicator. We adopt the potential outcomes framework \citep{rubin1974estimating} and assume the Stable Unit Treatment Value Assumption (SUTVA) \citep{rubin1980randomization}. For \(a\in \{0,1\}\), let \(T(a)\in(0,\infty]\) denote the potential event time under treatment \(a\), with \(T(a)=\infty\) indicating that the event would never occur.
Let $C(a) \in [0,\infty]$ denote the potential censoring time under treatment \(a\). 
Censoring may occur because a participant is lost to follow-up or because the study ends before the event is observed. We allow $C(a) = 0$, which means that participants may be censored immediately, just after the treatment $A$ is recorded. 
Define the ideal data unit as $O_F := (X,A,T(0),T(1),C(0),C(1))$, and let \(\mathbb P_F\) denote its distribution. Let \(T:=T(A)\) and \(C:=C(A)\) denote the event and censoring times corresponding to the treatment received.
We observe the follow-up time $Y := \min\{T, C\}$ and the event indicator $\Delta := I(T\leq C)$, where \(\Delta=1\) indicates that the event of interest was observed. Let $O:=(X,A,Y,\Delta)$ denote the observed data unit, and let \(\mathbb P\) denote its distribution. The observed data consist of \(n\) independent and identically distributed observations, and we write $\mathcal O_n :=\{O_i :i=1,\ldots,n\}$ for the observed sample. 

We use the following notation throughout. Expectations with respect to the ideal data law \(\mathbb P_F\) and the observed data law \(\mathbb P\) are denoted by \( \mathbb E_F\) and \(\mathbb E\), respectively. For any \(\mathbb P\)-measurable function \(h\), write $\mathbb P h = \int h(o)\,d\mathbb P(o) = \mathbb E\{h(O)\}.$ The empirical measure is $\mathbb P_n h = n^{-1} \sum_{i=1}^n h(O_i).$  We also write \(u\wedge v=\min(u,v)\), and denote the left limit of a function \(f\) by \(f(t-)=\lim_{s\uparrow t}f(s)\).

In this paper, we are interested in quantile treatment effects for time-to-event outcomes. For a quantile level $\tau \in (0,1)$, define 
\begin{align*}
    \Delta_\tau = q_{1,\tau}-q_{0,\tau},
\end{align*}
where $q_{a,\tau} = \inf_q\ \{ \mathbb P_F (T(a) \leq q ) \geq \tau \}, \  a=0,1.$
Identification is complicated by two forms of incomplete observation. For each individual, the counterfactual event time under the treatment not received is unobserved, and right censoring may also obscure the event time under the treatment actually received. We therefore impose assumptions that connect the observed data to the marginal potential event-time distributions.

To state the assumptions, define the propensity score as \(\pi(a\mid X):=\mathbb P(A=a\mid X)\). We also define \(G(t\mid a,X):=\mathbb  P_F(C\ge t\mid A=a,X)\) as the conditional probability of remaining uncensored through time \(t\) among individuals receiving treatment \(a\).   

\begin{assumption}[Treatment ignorability] \label{Ass:Treatment_ignorable}
    $T(a)\indep A \mid X$, for $a \in \{0,1\}$.
\end{assumption}

\begin{assumption}[Conditionally independent censoring] \label{Ass:indep_C}
    $T(a) \indep C(a) \mid A=a, X$ for $a \in \{0,1\}$.
\end{assumption}


\begin{assumption}[Positivity] \label{Ass:true_positive}
    For each \(a\in\{0,1\}\) and each quantile level \(\tau\) under consideration, there exist constants $c>0$ and $r>0$ such that $\pi(a \mid X) > c$ and $G(t\mid a,X) > c$ almost surely for all $0\le t\le q_{a,\tau}+r$.
\end{assumption}



\begin{assumption}[Uniqueness of quantiles] \label{Ass:unique_quantile}
    For each $a\in \{0,1\}$ and each quantile level $\tau$ under consideration, $q_{a,\tau}<\infty$, the marginal distribution function of $T(a)$ is continuous at $q_{a,\tau}$, and, for every sufficiently small $\varepsilon>0$, $\mathbb P_F(T(a) \le q_{a,\tau}-\varepsilon)<\tau<\mathbb P_F(T(a) \le q_{a,\tau}+\varepsilon)$.
\end{assumption}

Assumptions~\ref{Ass:Treatment_ignorable} and \ref{Ass:indep_C} require no unmeasured treatment confounding and conditionally independent censoring, respectively. Let \(\mathcal T_a\subset(0,1)\) denote the admissible quantile levels satisfying the follow-up support condition in assumption~\ref{Ass:true_positive} and the uniqueness of quantiles in assumption~\ref{Ass:unique_quantile} for treatment \(a\). For the QTE, we restrict attention to \(\tau\in\mathcal T_0\cap\mathcal T_1\). 

Following \citet{westling2024inference}, define the conditional event subdistribution \(H_1(t\mid a,x)=\mathbb P(Y\le t,\Delta=1\mid A=a,X=x)\) and the conditional at-risk probability \(R(t\mid a,x)=\mathbb P(Y\ge t\mid A=a,X=x).\) The corresponding observed-data cumulative hazard and survival functionals are
\[
\Lambda(t\mid a,x)
=\int_{(0,t]}\frac{H_1(du\mid a,x)}{R(u\mid a,x)},
\qquad
S(t\mid a,x)
=\prod_{(0,t]}\{1-\Lambda(du\mid a,x)\},
\]
where \(\prod\) denotes the Riemann--Stieltjes product integral \citep{gill1990survey}. Under assumptions~\ref{Ass:Treatment_ignorable}--\ref{Ass:unique_quantile}, \(S(t\mid a,x)\) identifies the conditional survival function of \(T(a)\) given \(X=x\) over the relevant follow-up region. 
Section 1.1 of the Supplementary Material discusses the identification assumptions ~\ref{Ass:Treatment_ignorable}--\ref{Ass:unique_quantile} and gives the observed-data construction of \(G\). The following lemma establishes identification.

\begin{lemma}[Identification]
\label{Lem:identify}
    Suppose that assumptions \ref{Ass:Treatment_ignorable}--\ref{Ass:unique_quantile} hold. Then,
    for each \(a\in\{0,1\}\) and \(\tau\in\mathcal T_a\), \(q_{a,\tau}\) is identified as the unique solution to $\mathbb E\{S(q|a, X) \} = 1-\tau$. Therefore, the QTE $\Delta_{\tau}=q_{1,\tau}-q_{0,\tau}$ is identifiable for all \(\tau\in\mathcal T_0\cap\mathcal T_1\).
\end{lemma}

Lemma~\ref{Lem:identify} shows that the causal quantile defined under the ideal-data law can be represented as a functional of the observed-data law.
Under assumptions~\ref{Ass:Treatment_ignorable}--\ref{Ass:true_positive}, the counterfactual survival function under treatment \(a\) is identified through the G-formula \citep{robins1986new}. Assumption~\ref{Ass:unique_quantile} ensures that the resulting one-dimensional equation has the unique solution \(q_{a,\tau}\). The proof is given in Section 2.1 of the Supplementary Material.
The next section builds on this identifying representation to develop semiparametric efficient estimators of the treatment-specific quantiles.

\section{Semiparametric efficient estimation}\label{sec:EIF-est}

\subsection{Efficient influence function (EIF)}
\label{sec:eif}

Lemma~\ref{Lem:identify} identifies the treatment-specific quantile \(q_{a,\tau}\) through the conditional survival function \(S(q\mid a,X)\). In practice, however, this function is unknown and must be estimated from right-censored data. A natural plug-in approach estimates \(S\) and inverts the resulting marginal survival curve. However, misspecification of the model for \(S\) can lead to inconsistent quantile estimation. Even when flexible methods consistently estimate \(S\), bias in the estimated survival function may vanish too slowly for standard large-sample inference on the quantile. To reduce sensitivity to errors in estimating \(S\), we derive the efficient influence function (EIF) for \(q_{a,\tau}\). 
The EIF characterizes how \(q_{a,\tau}\), viewed as a functional of the observed-data distribution, changes to first order under small perturbations of that distribution \citep{bickel1993efficient,tsiatis2006semiparametric}. 

For a generic observed data law \(P\), let \(q_{a,\tau}(P)\) denote the unique solution to the identifying equation in Lemma~\ref{Lem:identify}. The causal treatment-specific quantile is therefore identified as \( q_{a,\tau}=q_{a,\tau}(\mathbb P) \). Let $\eta=(S,G,\pi,\Lambda)$ denote a generic nuisance collection, where \(S\) is the conditional survival function of event time, \(G\) is the conditional survival function of censoring time, \(\pi\) is the propensity score, and \(\Lambda\) is the conditional cumulative hazard corresponding to \(S\). We write $\eta^*=(S^*,G^*,\pi^*,\Lambda^*)$ for the true nuisance collection under \(\mathbb P\), and use \(\widehat\eta\) for its estimator. The following theorem gives the EIF for \(q_{a,\tau}\) in the nonparametric observed-data model.

\begin{theorem}[Efficient influence function]
\label{Thm:EIF}
Fix \(a\in\{0,1\}\) and \(\tau\in\mathcal T_a\). Suppose that assumptions~\ref{Ass:Treatment_ignorable}--\ref{Ass:unique_quantile} hold. Assume further that the marginal distribution function is differentiable
in a neighborhood of \(q_{a,\tau}\), with density \(f_a\) satisfying $0<f_a(q_{a,\tau})<\infty$, and that \(S^*(u\mid a,X)\) is bounded away from zero for \(\mathbb P\)-almost every \(X\) and all \(u\in[0,q_{a,\tau}]\). Then the parameter mapping \( P\mapsto q_{a,\tau}(P)\) is pathwise differentiable at \(\mathbb P\) in the nonparametric observed-data model, and its efficient influence function is
\begin{align*}
\psi_{a,\tau}(O) = \frac{1}{f_a(q_{a,\tau})}
\Bigg[
S^*&(q_{a,\tau}\mid a,X)-1+\tau  
-S^*(q_{a,\tau}\mid a,X)
\frac{I(A=a)}{\pi^*(a \mid X)}\\
&\bigg\{
\frac{I(Y\le q_{a,\tau},\Delta=1)}
{S^*(Y\mid a,X)G^*(Y\mid a,X)}
-\int_0^{q_{a,\tau}\wedge Y}
\frac{\Lambda^*(\mathrm{d} u\mid a,X)}
{S^*(u\mid a,X)G^*(u\mid a,X)}
\bigg\}
\Bigg].
\end{align*}
\end{theorem}

Theorem~\ref{Thm:EIF} gives the canonical gradient for the treatment-specific quantile \(q_{a,\tau}\). Hence, the semiparametric efficiency bound for estimating \(q_{a,\tau}\) in the nonparametric observed-data model is \(\mathbb E\{\psi_{a,\tau}^2(O)\}\). The QTE \(\Delta_\tau=q_{1,\tau}-q_{0,\tau}\) has EIF \(\psi_{1,\tau}(O)-\psi_{0,\tau}(O)\). The proof is given in Section 2.2 of the Supplementary Material.

The quantile EIF also guides the construction of an estimator. For many smooth mean-type parameters, the influence function is affine in the target parameter, so setting its empirical mean to zero gives an explicit one-step, bias-corrected plug-in estimator. A treatment-specific survival probability at a fixed time is a standard
example in survival analysis. In contrast, the EIF in Theorem~\ref{Thm:EIF} contains \(q_{a,\tau}\) inside several terms, including \(S(q_{a,\tau}\mid a,X)\), the indicator \(I(Y\le q_{a,\tau})\), and the upper limit \(q_{a,\tau}\wedge Y\) of the cumulative hazard integral. Therefore, the estimating equation does not generally admit a closed-form solution. We instead construct an estimating equation indexed by the candidate quantile and solve it numerically.

For point estimation, a further simplification is available. The factor \(f_a(q_{a,\tau})^{-1}\), which arises from inverting the marginal treatment-specific survival curve, is a nonzero scalar at the target and therefore does not affect the root of the estimating equation. We thus construct the estimator using the unscaled bracketed term in Theorem~\ref{Thm:EIF}. This avoids estimating \(f_a(q_{a,\tau})\) for point estimation, although it remains necessary for EIF-based variance estimation and Wald-type inference.

\subsection{Cross-fitted EIF-based estimation}
\label{sec:estimation}


For a candidate value \(q\) and a generic nuisance collection \(\eta\), let \(\phi_{a,\tau}(O;q,\eta)\) denote the bracketed expression in Theorem \ref{Thm:EIF}, with \(q_{a,\tau}\) replaced by \(q\) and \(\eta^\ast\) replaced by \(\eta\). At the true nuisance value, \(\phi_{a,\tau}(O;q_{a,\tau},\eta^\ast)=f_a(q_{a,\tau})\psi_{a,\tau}(O)\), so the mean-zero property of the EIF yields the population moment condition
\begin{align*} 
    \mathbb P\{\phi_{a,\tau}(O;q_{a,\tau},\eta^*)\}=0.
\end{align*}
The population moment condition is doubly robust at the target quantile. A simple sufficient form of this property is that, at \(q=q_{a,\tau}\), the moment remains zero if either \((S,\Lambda)=(S^*,\Lambda^*)\) or \((G,\pi)=(G^*,\pi^*)\). Thus, not all nuisance components need to be correctly specified. In randomized trials, using the known treatment probabilities satisfies the requirement on \(\pi\), making the second route easier to justify when the censoring mechanism is well understood. The first route may be more plausible when prior knowledge supports the assumed form of the event-time model. 


In practice, parametric nuisance models may be restrictive when treatment assignment, event times, or censoring depend on covariates through nonlinear effects or interactions. We therefore allow the nuisance functions to be estimated using flexible data-adaptive methods, such as random forests and neural networks. However, nuisance estimators obtained using such methods may not satisfy the Donsker conditions commonly required by classical empirical-process analyses. To address this difficulty, we employ cross-fitting \citep{chernozhukov2018double}. Cross-fitting estimates the nuisance functions and evaluates the estimating equation on separate sample folds, thereby reducing the dependence between the two steps and avoiding Donsker conditions on the nuisance-function classes.

For a fixed \(K\ge2\), randomly partition \(\mathcal O_n\) into \(K\) disjoint folds \(\mathcal O_{n,1},\ldots,\mathcal O_{n,K}\). For each fold \(k\), estimate \(\widehat\eta_{n,k}\) using only the training sample \(\mathcal O_{n,-k}:=\mathcal O_n\setminus\mathcal O_{n,k}\).
For a fixed treatment level \(a\in\{0,1\}\) and quantile level \(\tau\in\mathcal T_a\), let \(\mathcal Q\subset\mathbb R_+\) be a compact search interval contained in the identifiable follow-up region, with \(q_{a,\tau}\) in its interior. 
For each candidate value \(q\in\mathcal Q\), we evaluate $\phi_{a,\tau}(O_i;q,\widehat\eta_{n,k})$ for every observation \(O_i\in\mathcal O_{n,k}\), using nuisance estimators trained on \(\mathcal O_{n,-k}\). Averaging estimating functions across all validation folds yields the following cross-fitted estimating equation 
\begin{align}\label{cfEE1}
    \frac{1}{n} \sum_{k=1}^K \sum_{O_i\in\mathcal O_{n,k}}    \phi_{a,\tau}(O_i;q,\widehat\eta_{n,k}) = 0.
\end{align}
When a root of \eqref{cfEE1} exists in \(\mathcal Q\), an exact-root estimator \(\widehat q_{a,\tau}\) may be defined as any such root.

In practice, however, directly solving \eqref{cfEE1} presents two implementation challenges. First, because \(q\) enters \(S(q\mid a,X)\), the integration limit \(q\wedge Y\), and \(I(Y\le q)\), we estimate \(S\), \(G\), and \(\Lambda\) once over the relevant follow-up interval, estimate \(\pi\) separately, and evaluate the time-indexed fits as required for all \(q\in\mathcal Q\). This avoids refitting the nuisance models for each candidate \(q\), while requiring uniform control of the relevant nuisance estimators over \(\mathcal Q\). 

Second, the indicator functions make the empirical moment generally nonsmooth in \(q\), so an exact zero may not exist. We therefore treat estimation as a generalized root-finding problem, allowing the estimator to be defined through an approximate root or minimizer under the standard Z- and M-estimation perspective \citep{chen2003estimation}. We implement \eqref{cfEE1} either by directly minimizing the absolute empirical moment or by solving a sequence of localized monotone estimating equations.

(i) Grid-search implementation.
Let \(\mathcal G\) be a finite grid contained in \(\mathcal Q\). We implement the approximate-root criterion by defining
\[
\widehat q^{\mathrm{grid}}_{a,\tau}
=
\arg\min_{q\in\mathcal G}
\left|
\frac{1}{n} \sum_{k=1}^K \sum_{O_i\in\mathcal O_{n,k}}    \phi_{a,\tau}(O_i;q,\widehat\eta_{n,k})
\right|.
\]
This implementation is simple and numerically stable. Its accuracy, however, depends on the resolution of the grid, and it may become computationally expensive when a very fine grid is required.

(ii) Iterative implementation.
As an alternative to an exhaustive search over a dense grid, we consider an iterative implementation based on localized surrogate equations. At each iteration, the survival and cumulative-hazard terms are evaluated at the current quantile estimate, while \(I(Y_i\le q)\) remains a function of the new candidate value \(q\). The resulting localized monotone equation is solved through an augmented weighted \(L_1\) minimization problem \citep{peng2009competing}. 
Because the update is not restricted to a prespecified grid, it can reduce the discretization error that arises when the root lies between adjacent grid points. 
The detailed construction of the resulting estimator \(\widehat q_{a,\tau}^{\mathrm{iter}}\) is given in Section 1.2 of the Supplementary Material.

For either implementation, we estimate the QTE by \(\widehat\Delta_\tau=\widehat q_{1,\tau}-\widehat q_{0,\tau}\), for \(\tau\in\mathcal T_0\cap\mathcal T_1\). The corresponding large-sample properties are established in Section~\ref{subsec:large_sample}.

\section{Large sample properties and inference}
\label{sec:prop}


\subsection{Large sample properties}
\label{subsec:large_sample}

We study the large-sample behavior of the treatment-specific quantile estimator for a fixed treatment level \(a\in\{0,1\}\) and a quantile level \(\tau\in\mathcal T_a\). Throughout this section, we maintain assumptions \ref{Ass:Treatment_ignorable}--\ref{Ass:unique_quantile} and the requirements on the search interval \(\mathcal Q\) stated in Section~\ref{sec:estimation}. To simplify the theoretical presentation, we write \(q^*_{a,\tau}\) for the true quantile \(q_{a,\tau}\) defined in Section~\ref{sec:nota-iden} and \(\Delta_\tau^*=q^*_{1,\tau}-q^*_{0,\tau}\) for the true QTE. The results apply to any estimator \(\widehat q_{a,\tau}\in\mathcal Q\) that approximately solves the cross-fitted estimating equation \eqref{cfEE1}. The additional conditions for consistency and asymptotic linearity, labeled (A1)--(A8), are stated and discussed in Section 1.3 of the Supplementary Material.
The proofs for this section can be found in Section 2 of the Supplementary Material.


\begin{theorem}[Consistency]
\label{Thm:consistency}
     Suppose that conditions (A1)--(A4) hold. Then $\widehat q_{a,\tau} \stackrel{p}{\longrightarrow} q^*_{a,\tau}$ for fixed $a\in\{0,1\}$ and $\tau\in\mathcal T_a$.
\end{theorem}


A simple sufficient condition for (A4) is that either the event-time component is consistently estimated over the relevant time region or both the censoring survival function and the propensity score are consistently estimated. Therefore, under conditions (A1)--(A3), either route is sufficient for consistency without requiring every nuisance component to be consistently estimated.

We next establish asymptotic linearity and normality under stronger conditions. In addition to conditions (A2) and (A3), conditions (A5)--(A8)
require a root-\(n\) approximate solution, convergence of all nuisance estimators to their true counterparts, local differentiability with a positive density at the target quantile, and second-order remainder terms that are \(o_p(n^{-1/2})\). 

\begin{theorem}[Asymptotic linearity and normality]
\label{Thm:asymp}
Suppose conditions (A2), (A3), and (A5)--(A8) hold. Then
\begin{align*}
\widehat q_{a,\tau} - q^*_{a,\tau}
=
\frac{1}{f_a(q^*_{a,\tau})}
\left(
\mathbb P_n - \mathbb P
\right)
\phi_{a,\tau}(O;q^*_{a,\tau},\eta^*)
+ o_p(n^{-1/2}).
\end{align*}
Moreover,
\begin{align*}
n^{1/2}(\widehat q_{a,\tau} - q^*_{a,\tau})
\rightsquigarrow
N\left(0,
\frac{\mathbb P [\{\phi_{a,\tau}(O;q^*_{a,\tau},\eta^*)\}^2]}
{f_a(q^*_{a,\tau})^2}
\right).
\end{align*}
\end{theorem}

Theorem~\ref{Thm:asymp} gives the first-order expansion of $\widehat q_{a,\tau}$ around $q_{a,\tau}^{*}$, with the empirical average of the EIF $\psi_{a,\tau}$ as its leading term. Thus, under the stated conditions, the estimator attains the semiparametric efficiency bound in the nonparametric observed-data model. 
The expansion also provides a basis for standard-error estimation and Wald-type confidence intervals. 
These conclusions require consistent estimation of all nuisance components and the stated regularity conditions, and the double robustness of the consistency result in Theorem~\ref{Thm:consistency} does not automatically extend to them.

\subsection{Inference} \label{subsec:infer_qte}
Throughout this subsection, we consider a fixed quantile level $\tau\in\mathcal T_0\cap\mathcal T_1$. Based on the asymptotic linear representation established in Theorem~\ref{Thm:asymp}, we develop two procedures for pointwise inference. 
The Wald-type procedure uses a plug-in estimate of the asymptotic variance and requires estimating the marginal density \(f_a(q_{a,\tau})\), whereas the fixed-nuisance empirical bootstrap re-solves the estimating equation in bootstrap samples while keeping the nuisance estimates fixed.
Simultaneous inference over a range of quantile levels would require additional uniform weak convergence conditions and is not pursued here.


For the Wald procedure, let \(k(i)\) denote the fold containing observation \(O_i\). We estimate the EIF value for \(O_i\) by
\[
    \widehat\psi_{a,\tau}(O_i)
    :=
    \frac{
        \phi_{a,\tau}
        (O_i;\widehat q_{a,\tau},\widehat\eta_{n,k(i)})
    }{
        \widehat f_a(\widehat q_{a,\tau})
    }.
\]
Here, $\widehat f_a(\widehat q_{a,\tau})$ estimates the marginal density of $T(a)$ at the target quantile. We estimate this density from the negative local slope of an estimated treatment-specific marginal survival curve near $\widehat q_{a,\tau}$. Wald inference additionally requires consistent estimation of this density. 


For the QTE, we define
\[
    \widehat\psi_{\Delta,\tau}(O_i)
    =\widehat\psi_{1,\tau}(O_i)
    -
    \widehat\psi_{0,\tau}(O_i),
    \qquad
    \widehat\sigma_{\Delta,\tau}^2
    =\mathbb P_n
    \left[
        \left\{
        \widehat\psi_{\Delta,\tau}(O)
        -
        \mathbb P_n\widehat\psi_{\Delta,\tau}(O)
        \right\}^2
    \right].
\]

Suppose that the conditions of Theorem 3 hold for both \(a=0\) and \(a=1\), and that $\widehat\sigma^2_{\Delta,\tau}\overset{p}{\longrightarrow}\sigma^2_{\Delta,\tau}:=\mathbb P\{\psi_{\Delta,\tau}^2(O)\}$, \(0<\sigma^2_{\Delta,\tau}<\infty\). Then a pointwise asymptotic \(100(1-\alpha)\%\) confidence interval for \(\Delta_\tau^*\) is
\[
\widehat\Delta_\tau
\pm z_{1-\alpha/2}
\frac{\widehat\sigma_{\Delta,\tau}}{n^{1/2}},
\]
where \(z_{1-\alpha/2}\) denotes the \((1-\alpha/2)\)-quantile of the standard normal distribution. Details of density estimation and the asymptotic normality and coverage result (Corollary~\ref{Cor:qte_inference}) are given in Section 1.5 of the Supplementary Material.


Wald-type inference requires estimating the density \(f_a(q^*_{a,\tau})\) at the target quantile. 
A full bootstrap that re-estimates all nuisance functions in each bootstrap sample can be computationally expensive, especially under cross-fitting or flexible machine learning. 
We therefore use a fixed-nuisance empirical bootstrap \citep{tang2024consistency}, which avoids nuisance refitting and explicit marginal density estimation. 

In this procedure, the nuisance estimates obtained from the original sample are held fixed across bootstrap repetitions, and each resampled observation is evaluated using its originally assigned fold-specific nuisance estimate. Let \(I_1^{\mathrm b},\ldots,I_n^{\mathrm b}\) be sampled independently and uniformly from \(\{1,\ldots,n\}\), conditionally on the observed data. Define
\[
\widehat M_{n,a,\tau}^{\mathrm b}(q)
:=
\frac1n\sum_{j=1}^n
\phi_{a,\tau}
\!\left(
O_{I_j^{\mathrm b}};
q,\widehat\eta_{n,k(I_j^{\mathrm b})}
\right).
\]
For \(a=0,1\), obtain \(\widehat q_{a,\tau}^{\mathrm b}\in\mathcal Q\) as an approximate solution to \(\widehat M_{n,a,\tau}^{\mathrm b}(q)=0\), and set \(\widehat\Delta_\tau^{\mathrm b}=\widehat q_{1,\tau}^{\mathrm b}-\widehat q_{0,\tau}^{\mathrm b}\). The same bootstrap resample is used for both treatment levels to preserve the dependence between the two quantile estimators. The complete procedure is given in Algorithm~\ref{alg:bootstrap} in Section~\ref{app:bootstrap} of the Supplementary Material.

Define the bootstrap empirical measure by $\mathbb P_n^{\mathrm b} f = n^{-1} \sum_{j=1}^n f(O_{I^{\mathrm b}_j}).$ Let \(\mathbb P_{\mathrm b}\) denote probability conditional on the observed data, with randomness induced only by the bootstrap resampling mechanism.

\begin{theorem}[Bootstrap validity]
\label{Thm:boot_valid}
Suppose conditions (A2), (A3), and (A5)--(A8) hold. Let
\(\widehat q^{\mathrm b}_{a,\tau}\) be the fixed-nuisance empirical bootstrap estimator defined above, and suppose that \(\left| \widehat M_{n,a,\tau}^{\mathrm b} \bigl(\widehat q_{a,\tau}^{\mathrm b}\bigr) \right| = o_{\mathbb P_{\mathrm b}}(n^{-1/2})\) in \(\mathbb P\)-probability. Then, conditionally on the observed data, 
\begin{align*}
    n^{1/2} \left( \widehat q^{\mathrm b}_{a,\tau} - \widehat q_{a,\tau} \right) = \frac{1}{f_a(q^*_{a,\tau})} n^{1/2} (\mathbb P_n^{\mathrm b}-\mathbb P_n)    \phi_{a,\tau}(O;q^*_{a,\tau},\eta^*) + o_{\mathbb P_{\mathrm b}}(1)
\end{align*}
in \(\mathbb P\)-probability. Consequently,
\begin{align*}
    n^{1/2} \left( \widehat q^{\mathrm b}_{a,\tau}   - \widehat q_{a,\tau} \right)    \rightsquigarrow_{\mathbb P_{\mathrm b}}  N \Big( 0, \frac{ \mathbb P \big [ \{    \phi_{a,\tau}(O;q^*_{a,\tau},\eta^*) \}^2 \big] }{f_a(q^*_{a,\tau})^2} \Big)
\end{align*}
in \(\mathbb P\)-probability.
\end{theorem}

Under the stated conditions, nuisance estimation contributes only higher-order remainder terms, so the fixed-nuisance bootstrap consistently approximates the first-order sampling distribution without refitting the nuisance functions. When the conditions hold for both treatment levels, subtracting the two expansions based on the common bootstrap resample gives the corresponding expansion for the QTE.

For pointwise inference, let \(q^{\mathrm b}_{a,\tau,p}\) denote the empirical \(p\)-quantile of the \(R\) bootstrap estimates. The \(100(1-\alpha)\%\) percentile and normal-based intervals are \(\big[q^{\mathrm b}_{a,\tau,\alpha/2},\,q^{\mathrm b}_{a,\tau,1-\alpha/2}\big]\) and \(\widehat q_{a,\tau}\pm z_{1-\alpha/2}\widehat{\mathrm{se}}\{\widehat q_{a,\tau}^{\mathrm b}\}\), respectively, where \(\widehat{\mathrm{se}}\{\widehat q_{a,\tau}^{\mathrm b}\}\) is the sample standard deviation of these estimates. Analogous intervals are constructed from the bootstrap QTE estimates.


\section{Simulation studies} \label{sec:sim}



\subsection{Simulation design}
\label{subsec:sim_design}

We conducted three simulation studies to evaluate the finite-sample estimation and inference performance of the proposed EIF-based methods under correct nuisance-model specification, nuisance-model misspecification, and complex nonlinear data-generating mechanisms.

All three simulation studies used Weibull event-time and censoring distributions conditional on treatment and covariates, with a marginal censoring rate of approximately 25\%. The complete data-generating mechanisms are specified in Section 3.1 of the Supplementary Material.

When parametric nuisance estimators were used, the propensity score was estimated by logistic regression, and the conditional event-time and censoring survival functions were estimated by Cox proportional hazards models.

More specifically, Study 1 used \(p=3\), with all parametric nuisance
models correctly specified. Study 2 considered three configurations: (i) a correctly specified event-time model with misspecified treatment and censoring models; (ii) correctly specified treatment and censoring models with a misspecified event-time model; and (iii) all three working models misspecified. The first two configurations represent the two routes to consistency implied by double robustness. In Study 3, we set \(p=20\). Only \(X_1,\ldots,X_8\) entered the data-generating mechanisms, while the remaining 12 covariates were noise variables.

For all studies, we used $B=500$ Monte Carlo replications with sample size $n=1000$, evaluated the quantile levels $\tau \in \{0.2,0.3,0.4,0.5,0.6,0.7\},$ and estimated the QTE $\Delta_{\tau}=q_{1,\tau}-q_{0,\tau}.$ The true values of $q_{1,\tau}$, $q_{0,\tau}$, and $\Delta_{\tau}$ were approximated by a large Monte Carlo sample of size $300,000$ generated from the corresponding uncensored potential event-time distributions. For point estimation, we report the empirical bias and Monte Carlo standard deviation of $\widehat\Delta_\tau$ across the $B$ replications. For inference, we report the empirical coverage of nominal \(95\%\) Wald and fixed-nuisance percentile bootstrap confidence intervals for \(\Delta_\tau\). Each bootstrap interval is based on $299$ resamples.

In Studies 1 and 2, we compared EIFgrid and EIFiter with IPCW, Cox standardization (Cox-Std), and the two-step Kaplan–Meier estimator (2SKM) \citep{sant2016program}. Study 1 additionally included naive and complete-case estimators, which ignored censoring and discarded censored observations, respectively. IPCW combines inverse treatment and censoring weighting, whereas Cox-Std inverts a standardized Cox survival curve. The two EIF implementations use the same estimating equation and nuisance estimators, differing only in the numerical procedure. In Study 3, we compared EIFgrid-Cox and EIFgrid-RF, which use parametric models and random forests, respectively, for nuisance estimation, and included 2SKM as a comparator. Five-fold cross-fitting was used for the proposed estimators. Estimator definitions and numerical settings are specified in Section 3.2 of the Supplementary Material.

In Studies 1 and 2, the empirical coverage probabilities of EIFgrid and EIFiter were similar for both the Wald and fixed-nuisance bootstrap intervals, so we report inference results only for EIFgrid.


\subsection{Study 1: Benchmark under correct specification}

\begin{figure}[htbp]  
    \centering        
    \includegraphics[width=\linewidth]{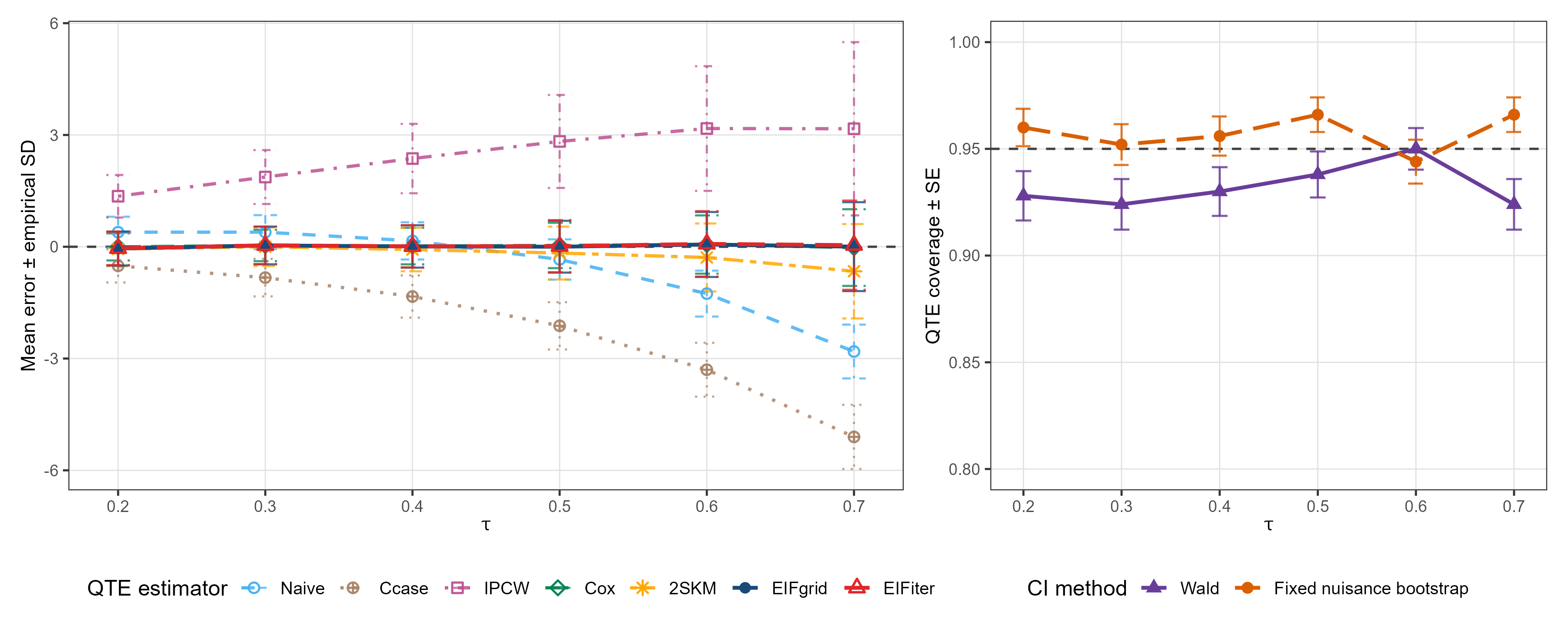}
    \caption{Finite-sample performance under correctly specified nuisance models. The left panel shows the empirical mean error of the estimated quantile treatment effect across quantile levels, with vertical bars representing one empirical Monte Carlo standard deviation. The right panel shows the empirical coverage of nominal \(95\%\) confidence intervals for EIFgrid, comparing Wald intervals and fixed-nuisance percentile bootstrap intervals, with vertical bars representing Monte Carlo standard errors. Dashed horizontal lines indicate zero error and nominal \(95\%\) coverage, respectively.}
    \label{fig:sim1}
\end{figure}

Figure~\ref{fig:sim1} summarizes the finite-sample performance of the estimators for \(\Delta_\tau\), together with the empirical coverage of the confidence intervals for the proposed EIF-based estimator.


The proposed EIF-based estimators had empirical mean errors close to zero and relatively small Monte Carlo standard deviations across all quantile levels. Cox-Std performed similarly well, as expected under its correctly specified event-time model. 
In contrast, IPCW showed larger errors across quantile levels. The naive and complete-case estimators performed well at lower quantiles, but their absolute empirical biases increased at higher quantile levels. The 2SKM estimator reduced bias relative to the naive, complete-case, and IPCW estimators, but still showed noticeable bias at higher quantiles and larger empirical variability than the EIF-based estimators.

For EIFgrid, the fixed-nuisance percentile bootstrap intervals achieved empirical coverage close to the nominal 95\% level, whereas the Wald intervals showed mild undercoverage at several quantile levels.

\subsection{Study 2: Robustness under nuisance-model misspecification}

\begin{figure}[htbp]  
    \centering
    \includegraphics[width=1\linewidth]      {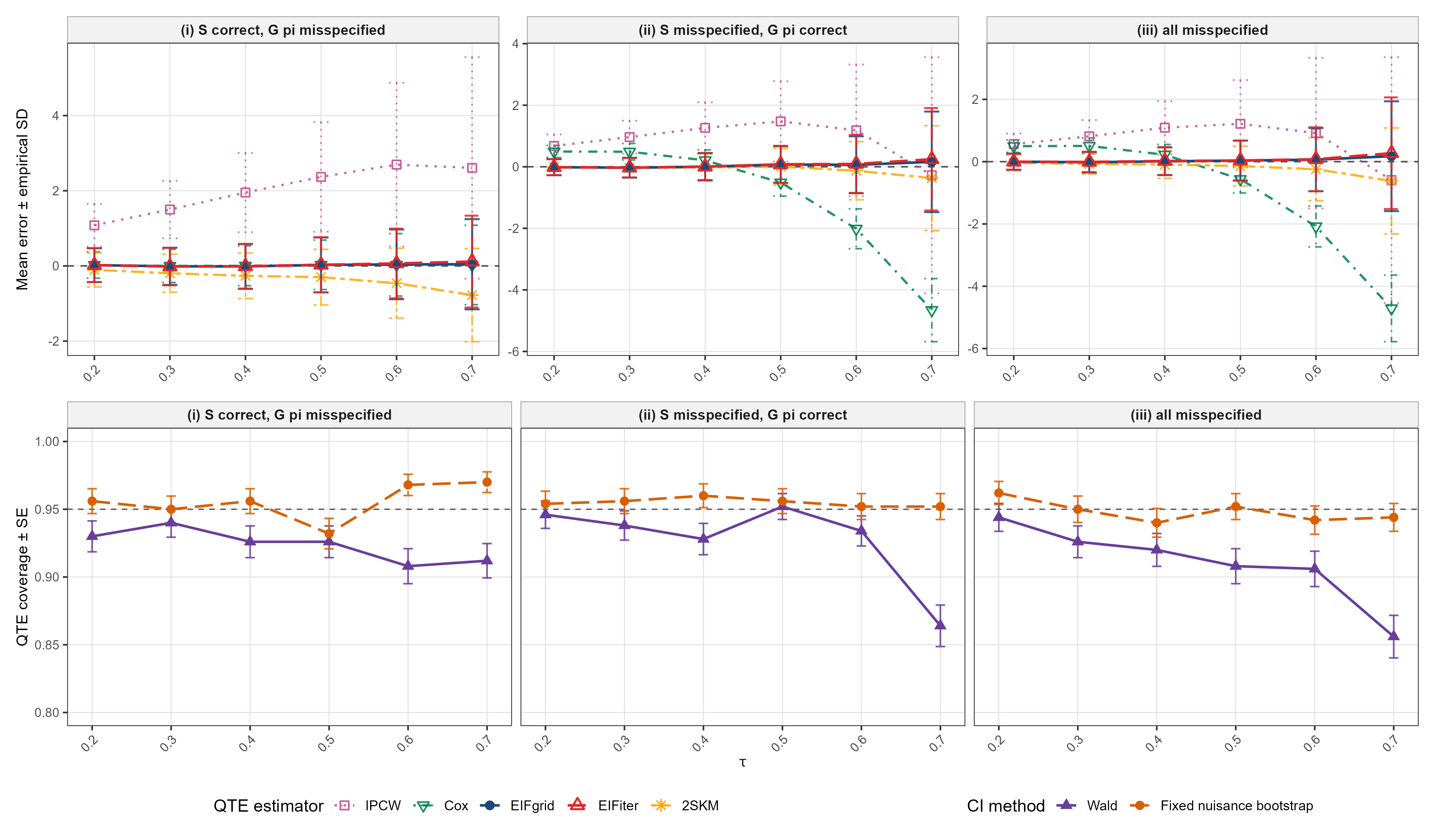}
    \caption{Finite-sample performance under nuisance model misspecification. Columns correspond to the three data scenarios. The top row shows the empirical mean error of \(\widehat\Delta_\tau\), with vertical bars representing one empirical Monte Carlo standard deviation. The bottom row shows the empirical coverage of nominal \(95\%\) fixed-nuisance percentile bootstrap and Wald confidence intervals for EIFgrid, with vertical bars representing Monte Carlo standard errors. Dashed horizontal lines indicate zero error and nominal \(95\%\) coverage, respectively.}
    \label{fig:sim2}
\end{figure}

Figure~\ref{fig:sim2} summarizes the estimation and inference results under the three nuisance-model specification scenarios.
The proposed EIFgrid and EIFiter had mean errors close to zero in the first two scenarios, supporting the two routes to consistency implied by double robustness. Their errors also remained comparatively small when all three working models were misspecified, although this scenario is not covered by the double-robustness guarantee. Their Monte Carlo standard deviations increased at higher quantile levels, consistent with the more limited information available in the upper tail.

Cox-Std performed well in scenario~(i), but became biased when \(S\) was misspecified in scenarios~(ii) and~(iii), particularly at the higher quantiles. Because 2SKM does not rely on an event-time regression model, it was less sensitive than Cox-Std to misspecification of \(S\), but its errors and variability were generally larger than those of the EIF-based estimators.


For EIFgrid, the fixed-nuisance percentile bootstrap intervals achieved empirical coverage close to the nominal 95\% level across most scenarios and quantile levels. The Wald intervals showed more pronounced undercoverage, particularly at higher quantiles in scenarios (ii) and (iii). Although the bootstrap intervals performed well in these misspecified settings, double robustness concerns consistency of the point estimator. The inference guarantees in Theorems~\ref{Thm:asymp} and~\ref{Thm:boot_valid} require consistent estimation of all nuisance components and the stated regularity conditions.

\subsection{Study 3: Flexible nuisance estimation under complex mechanisms}

\begin{figure}[htbp]  
    \centering      
    \includegraphics[width=1\linewidth]{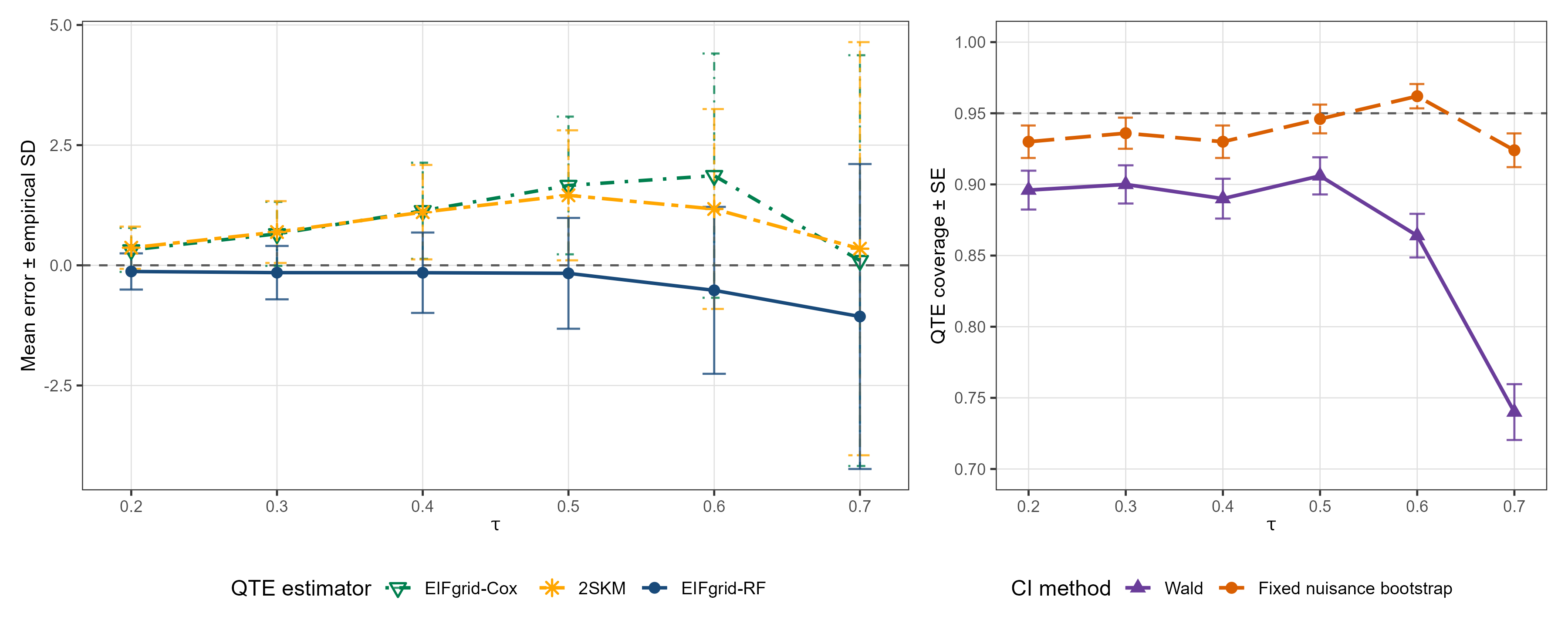}
    \caption{Finite-sample performance under the nonlinear design. The left panel shows the empirical mean error of the estimated quantile treatment effect across quantile levels, with vertical bars representing one empirical Monte Carlo standard deviation. The right panel shows the empirical coverage of nominal \(95\%\) confidence intervals for EIFgrid-RF, comparing Wald intervals and fixed-nuisance percentile bootstrap intervals, with vertical bars representing Monte Carlo standard errors. Dashed horizontal lines indicate zero error and nominal \(95\%\) coverage, respectively. }
    \label{fig:sim3}
\end{figure}

Figure~\ref{fig:sim3} compares EIFgrid-Cox, EIFgrid-RF, and 2SKM under the nonlinear design.
EIFgrid-Cox showed noticeable bias, especially at moderate and higher quantile levels, reflecting misspecification of its parametric nuisance models. By contrast, EIFgrid-RF had near-zero mean errors at most quantile levels and generally lower Monte Carlo variability than the other two methods. Although 2SKM outperformed EIFgrid-Cox at some quantiles, it was generally less accurate than EIFgrid-RF.

EIFgrid-Cox showed noticeable bias, especially at moderate and higher quantile levels, reflecting misspecification of its parametric nuisance models. By contrast, EIFgrid-RF had near-zero mean errors at most quantile levels and generally lower Monte Carlo variability than the other two methods. Although 2SKM outperformed EIFgrid-Cox at some quantiles, it was generally less accurate than EIFgrid-RF.

For EIFgrid-RF, Wald coverage was below the nominal 95\% level across the quantile levels considered, with more pronounced undercoverage at higher quantiles. The fixed-nuisance percentile bootstrap intervals generally achieved coverage closer to the nominal level. 

\section{Application to Nasopharyngeal Carcinoma} \label{sec:realdata}

We analyzed overall survival data from NPC-9901, a randomized trial conducted by the Hong Kong Nasopharyngeal Cancer Study Group to compare radiotherapy alone (RT) with concurrent-adjuvant chemoradiotherapy (CRT) among patients with regionally advanced nasopharyngeal carcinoma. Published reports from the trial described overall survival using Kaplan--Meier estimates at fixed follow-up times and Cox regression \citep{lee2010randomized, lee2017multicenter}. In an individual-patient-data network meta-analysis that included NPC-9901, \citet{petit2019individual} reported a mortality hazard ratio of 0.73 (95\% CI, 0.54--0.99) for CRT versus RT, corresponding to an estimated 27\% lower instantaneous mortality rate under CRT. The same analysis estimated CRT--RT differences in restricted mean survival time (RMST) of approximately 0.13 and 0.55 years over 5- and 10-year horizons, respectively. Both confidence intervals included zero, so these horizon-specific averages did not provide statistically significant evidence of an absolute survival-time gain. Moreover, because RMST averages survival over a prespecified horizon, these results leave open whether differences in survival time would be more pronounced at particular cumulative mortality levels, and whether they would vary with those levels. We therefore applied the proposed method to estimate marginal QTEs for overall survival, quantifying the CRT--RT difference in years across identifiable cumulative mortality levels while accommodating covariate-dependent censoring and incorporating prognostic baseline information into estimation.

We analyzed the 348 eligible patients enrolled in NPC-9901 between March 1999 and January 2004. These patients had nonkeratinizing nasopharyngeal carcinoma with advanced regional lymph node involvement and no distant metastasis. Patients were randomly assigned in a 1:1 ratio to RT (176 patients) or CRT (172 patients) \citep{lee2010randomized}. We coded CRT as $A=1$ and RT as $A=0$. The observed follow-up time $Y$ was measured in years from randomization to death or last follow-up, with $\Delta=1$ indicating an observed death and $\Delta=0$ indicating right censoring. The proportions censored were 41.5\% in the RT group and 53.5\% in the CRT group, or 47.4\% overall.

\begin{table}[htbp]
    \centering
    \begin{threeparttable}
        \caption{Baseline characteristics of patients in the NPC-9901
        trial by randomized treatment group.}
        \label{tab:baseline}

        \small
        \setlength{\tabcolsep}{6pt}
        \renewcommand{\arraystretch}{1.15}

        \begin{tabular}{@{}cccc@{}}
            \hline
            \multicolumn{2}{c}{Characteristic}
                & RT ($n=176$)
                & CRT ($n=172$) \\
            \hline
        
            \multicolumn{2}{c}{Age (years), mean (SD)}
                & 47.1 (10.1)
                & 46.3 (9.6) \\
            \hline
        
            \multicolumn{2}{c}{LDH, median [Q1, Q3]}
                & 268 [158, 358]
                & 252 [158, 372] \\
            \hline
        
            \multirow[c]{2}{*}{Sex, $n$ (\%)}
                & Male   & 139 (79.0) & 124 (72.1) \\
                & Female & 37 (21.0)  & 48 (27.9)  \\
            \hline
        
            \multirow[c]{3}{*}{Performance status, $n$ (\%)}
                & 0 & 151 (85.8) & 148 (86.0) \\
                & 1 & 23 (13.1)  & 24 (14.0)  \\
                & 2 & 2 (1.1)    & 0 (0.0)    \\
            \hline
        
            \multirow[c]{4}{*}{T category, $n$ (\%)}
                & T1 & 17 (9.7)  & 13 (7.6)  \\
                & T2 & 86 (48.9) & 87 (50.6) \\
                & T3 & 55 (31.2) & 51 (29.7) \\
                & T4 & 18 (10.2) & 21 (12.2) \\
            \hline
        
            \multirow[c]{2}{*}{N category, $n$ (\%)}
                & N2 & 119 (67.6) & 117 (68.0) \\
                & N3 & 57 (32.4)  & 55 (32.0)  \\
            \hline
        \end{tabular}

        \begin{tablenotes}[flushleft]
            \footnotesize
            \item[]
            SD, standard deviation. Q1 and Q3, first and third quartiles. Percentages are within-group. The three missing LDH values were imputed using the pooled observed mean.
        \end{tablenotes}
    \end{threeparttable}
\end{table}

Covariate adjustment can accommodate covariate-dependent censoring and may improve precision even when treatment is randomized. We included age, sex, performance status, lactate dehydrogenase (LDH), T category, and N category. Table~\ref{tab:baseline} summarizes the baseline characteristics by treatment group. The three missing LDH values were imputed using the pooled mean of the observed values. Age and LDH were standardized before model fitting. Because only two patients had performance status 2, categories 1 and 2 were combined, yielding a binary indicator distinguishing patients with activity limitations (status 1--2) from those who were fully active (status 0). T category was coded 1--4 as an ordinal variable and entered linearly in the working models, whereas N category and sex were treated as categorical variables. Histology and M category were excluded because neither varied in the analysis sample.

We estimated the treatment-specific marginal survival quantiles $q_{a,\tau}$ and their contrasts $\Delta_\tau$ for $\tau=0.10,\allowbreak 0.15,\ldots,0.60$. This range was chosen to limit instability in upper-tail estimation under right censoring. We used the grid-search implementation of the proposed EIF-based estimator with $K=5$ cross-fitting folds. Cox working models were fitted for the conditional event-time and censoring survival functions, and a logistic working model was fitted for the treatment probability. Pointwise 95\% normal-based confidence intervals were constructed using standard errors from 399 fixed-nuisance bootstrap replications. Wald intervals were also constructed using the same point estimates and normal critical values, with plug-in standard errors based on local slopes of the treatment-specific marginal survival curves used for quantile estimation. For each estimated quantile, the slope was obtained by regressing the estimated survival probabilities on time at the nine nearest grid points. For comparison, we applied the two-step Kaplan--Meier method of \citet{sant2016program}, implemented in the \texttt{kmte} package. 

\begin{table}[htbp]
\centering
\resizebox{\linewidth}{!}{
\begin{threeparttable}
\caption{Estimated marginal quantiles of overall survival under CRT and RT in NPC-9901.}
\label{tab:npc9901_quantiles}
\scriptsize
\setlength{\tabcolsep}{0.5pt}
\renewcommand{\arraystretch}{1.15}
\begin{tabular}{@{}l*{11}{c}@{}}
\toprule
$\tau$ & 0.10 & 0.15 & 0.20 & 0.25 & 0.30 & 0.35 & 0.40 & 0.45 & 0.50 & 0.55 & 0.60 \\
\midrule
\shortstack{$\widehat q_{1,\tau}$\\(CRT)}
& \shortstack{1.63\\(0.97,2.30)}
& \shortstack{2.11\\(1.33,2.88)}
& \shortstack{2.79\\(2.04,3.55)}
& \shortstack{3.27\\(1.71,4.83)}
& \shortstack{4.48\\(1.79,7.17)}
& \shortstack{6.65\\(2.90,10.40)}
& \shortstack{10.61\\(6.60,14.61)}
& \shortstack{13.41\\(10.56,16.25)}
& \shortstack{13.88\\(12.71,15.05)}
& \shortstack{13.88\\(13.49,14.27)}
& \shortstack{13.88\\(13.49,14.27)} \\[3pt]
\shortstack{$\widehat q_{0,\tau}$\\(RT)}
& \shortstack{1.05\\(0.60,1.50)}
& \shortstack{1.79\\(1.09,2.49)}
& \shortstack{2.21\\(1.62,2.80)}
& \shortstack{2.74\\(1.73,3.75)}
& \shortstack{3.69\\(2.47,4.91)}
& \shortstack{4.48\\(2.90,6.07)}
& \shortstack{5.59\\(3.60,7.59)}
& \shortstack{7.18\\(4.60,9.76)}
& \shortstack{9.13\\(6.44,11.82)}
& \shortstack{11.08\\(8.03,14.13)}
& \shortstack{13.56\\(11.49,15.64)} \\[3pt]
\bottomrule
\end{tabular}
\begin{tablenotes}[flushleft]
\footnotesize
\item Values are estimates in years, with pointwise 95\% confidence intervals in parentheses. Intervals use normal approximation with standard errors from 399 fixed-nuisance bootstrap replications. CRT and RT correspond to $a=1$ and $a=0$, respectively.
\end{tablenotes}
\end{threeparttable}
}
\end{table}

Table~\ref{tab:npc9901_quantiles} reports treatment-specific quantile estimates from the proposed method, with pointwise 95\% fixed-nuisance bootstrap confidence intervals. The estimated survival quantiles were larger under CRT than under RT at all reported levels. At \(\tau=0.40\), for example, the estimated time by which 40\% of the target population would have died was 10.61 years under CRT, compared with 5.59 years under RT. The estimated median overall survival was 13.88 years under CRT and 9.13 years under RT. The CRT estimates at \(\tau=0.50\), \(0.55\), and \(0.60\) coincided because the same grid point minimized the absolute estimating-equation residual at these levels.

\begin{figure}[htbp]
    \centering
    \includegraphics[width=0.9\linewidth]{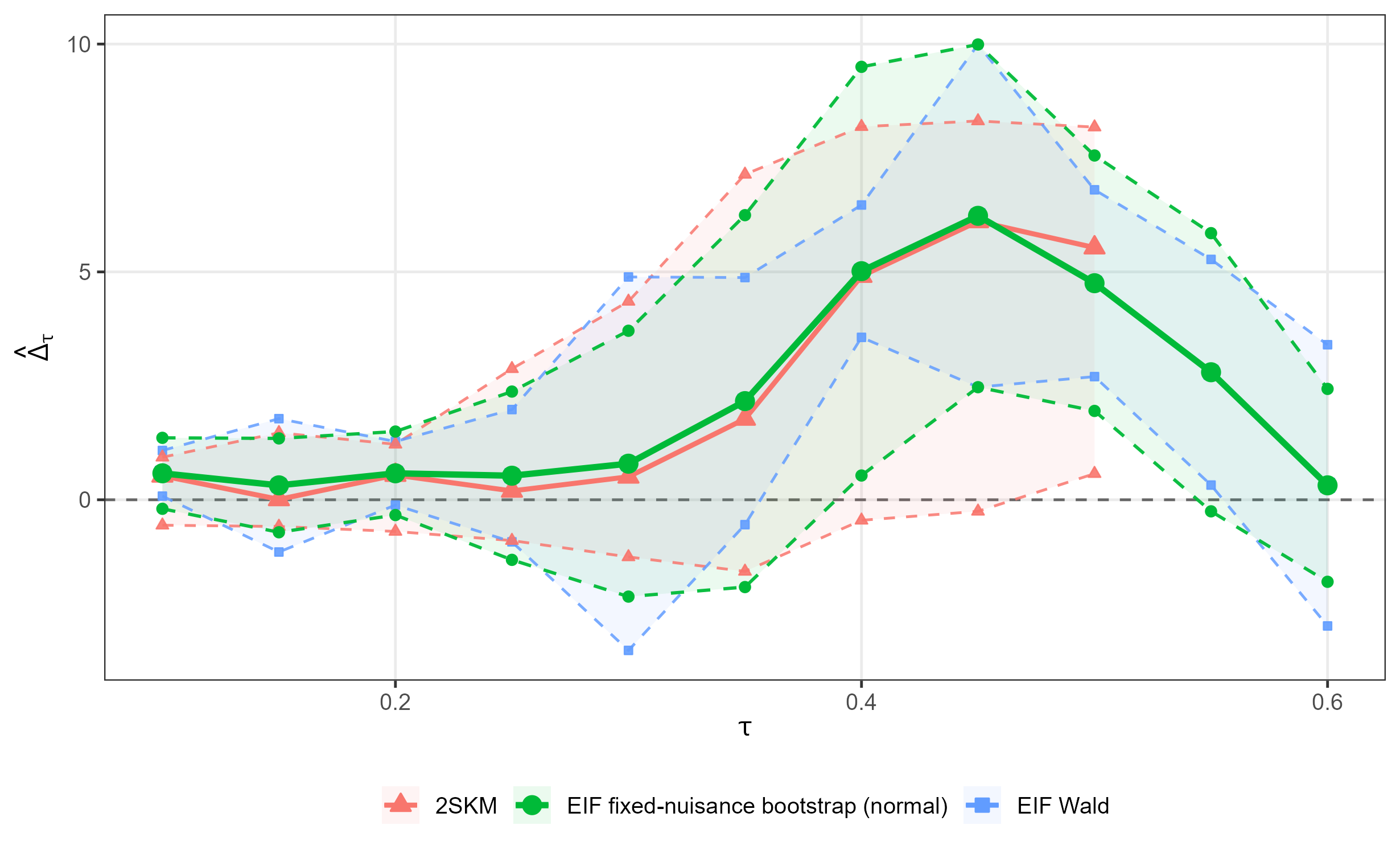}
    \caption{Estimated quantile treatment effects (CRT minus RT, in years) for overall survival in the NPC-9901 trial. Solid lines connect the QTE estimates, and shaded regions with dashed boundaries represent pointwise 95\% confidence intervals. The horizontal dashed line indicates a zero QTE.}
    \label{fig:npc9901_qte}
\end{figure}

Figure~\ref{fig:npc9901_qte} presents the QTE estimates and confidence intervals for the proposed estimator and 2SKM. For the proposed estimator, the QTE estimates were relatively small at lower quantiles and larger around the middle of the distribution. The largest estimate was 6.23 years at \(\tau=0.45\) (95\% fixed-nuisance bootstrap CI, 2.47--9.99). The estimated median QTE was 4.75 years (95\% fixed-nuisance bootstrap CI, 1.95--7.55). The fixed-nuisance bootstrap intervals excluded zero at $\tau=0.40$, $0.45$, and $0.50$, providing pointwise evidence of longer survival quantiles under CRT at these levels. The Wald intervals also excluded zero at these three levels and additionally at $\tau=0.10$ and $0.55$. 

The 2SKM point estimates were broadly similar to those from the proposed estimator over $\tau=0.10$--$0.50$. Estimates were unavailable at $\tau=0.55$ and $0.60$ because the estimated cumulative distribution in at least one treatment arm did not reach the corresponding quantile levels. At $\tau=0.40$ and $0.45$, the 2SKM confidence intervals included zero, whereas the fixed-nuisance bootstrap intervals for the proposed estimator excluded zero. 

\section{Discussion} \label{sec:discussion}

This article develops doubly robust and semiparametrically efficient estimators of marginal QTEs under right censoring, together with pointwise inference procedures. By expressing treatment differences in units of time across the survival distribution, marginal QTEs complement comparisons of survival probabilities at fixed time points. The NPC-9901 application illustrates these survival-time comparisons, with the largest estimated benefits of CRT over RT occurring near the middle quantiles.

The proposed methods rely on conditional treatment ignorability and conditionally independent censoring. Randomization supports the former in NPC-9901, whereas the latter remains an assumption about the censoring mechanism. In observational studies, unmeasured confounding presents an additional concern. Sensitivity analyses for violations of these assumptions are an important direction for future work. Moreover, cross-fitting does not eliminate finite-sample difficulties arising from unstable nuisance estimates or limited overlap.

Two extensions warrant further investigation. First, simultaneous confidence bands would allow inference across a range of quantiles, extending the current pointwise results. Second, integrated QTEs could summarize treatment differences over a prespecified quantile range. For example, contrasts in the normalized area above quantile \citep{zhang2025normalized} can be expressed as averages of QTEs over the corresponding lower-tail range. The quantile influence functions derived here provide a starting point for this extension. 

\section*{Supplementary material}
\label{SM}
The Supplementary Material follows the references and contains additional methodological details, regularity conditions, proofs of the main results, and details of the simulation designs and estimators.




\bibliographystyle{plainnat}
\bibliography{paper-ref}

\clearpage
\input{supplementary}

\end{document}

%% file: supplementary.tex

\allowdisplaybreaks

\setcounter{section}{0}
\setcounter{subsection}{0}
\renewcommand{\thesection}{\arabic{section}}

\setcounter{equation}{0}
\renewcommand{\theequation}{S\arabic{equation}}

\setcounter{lemma}{0}
\renewcommand{\thelemma}{S\arabic{lemma}}

\setcounter{corollary}{0}
\renewcommand{\thecorollary}{S\arabic{corollary}}

\setcounter{algocf}{0}
\renewcommand{\thealgocf}{S\arabic{algocf}}

\crefname{assumption}{assumption}{assumptions}
\Crefname{assumption}{Assumption}{Assumptions}

\begin{center}
    {\Large\bfseries Supplementary Material\par}

    \vspace{0.5em}

    {\large
    Efficient Inference for Quantile Treatment Effects
    under Right Censoring\par}

    \vspace{0.5em}

    Yijia Zhang, Huijuan Ma, and Yong Zhou
\end{center}

\medskip

\section{Additional methodological details}
\label{supp:methods}

\subsection{Additional details on identification and assumptions} \label{app:identification}

This section supplements the identification setup in Section \ref{sec:nota-iden} of the main paper. Using the notation introduced there, we discuss the Assumptions 1--4 and then give the observed-data representations of the event-time and censoring survival functions.

Assumption~\ref{Ass:Treatment_ignorable}, also known as unconfoundedness, rules out unmeasured confounding between treatment assignment and the event time. It holds, for example, in a randomized experiment where $A \indep (T(1),T(0),X)$. In observational studies, assumption~\ref{Ass:Treatment_ignorable} is plausible when the collected covariates are sufficient to control for all confounding between treatment assignment and the potential event times.

Assumption~\ref{Ass:indep_C} does not require the event and censoring times to be independent within treatment groups before conditioning on \(X\). They may be associated because both can depend on baseline covariates. The censoring distribution may also differ across treatment groups. By consistency, among individuals with \(A=a\), the event and censoring times equal $T(a)$ and $C(a)$. Therefore, the assumption can be equivalently expressed in factual event and censoring times as $T\indep C\mid A=a,X.$

Assumption~\ref{Ass:true_positive} imposes two support conditions. First, the treatment mechanism must have sufficient overlap. Second, the censoring mechanism must provide sufficient follow-up to identify the event-time distribution around the target quantile. The requirement on \(G(t\mid a,X)\) does not require the overall censoring rate in the study to be small. Rather, it rules out settings in which censoring occurs too early for some covariate values. From an estimation perspective, assumption~\ref{Ass:true_positive} also prevents the inverse probability weights involving \(\pi(a\mid X)\) and \(G(t\mid a,X)\) in the EIF from becoming unstable or arbitrarily large.

Assumption~\ref{Ass:unique_quantile} ensures that the target quantile is finite and that the marginal distribution crosses the level \(\tau\) at this quantile without a jump. Continuity gives \(\mathbb P_F\{T(a)\le q_{a,\tau}\}=\tau\), while the strict inequalities exclude flat regions at level \(\tau\) and ensure uniqueness of the corresponding root. This assumption is weaker than the local positive-density condition in condition (A7) of Section~\ref{app:conditions}, which is used for asymptotic linearity and inference.

The identifying equation and the EIF in Sections~\ref{sec:nota-iden} and~\ref{sec:EIF-est} of the main paper are built from functionals of the observed-data law. We therefore restate the event-time representation and give the corresponding construction for the censoring distribution. For \(\delta\in\{0,1\}\), define the conditional subdistribution functions and at-risk probability by
\[
H_\delta(t\mid a,x)
=\mathbb P(Y\le t,\Delta=\delta\mid A=a,X=x),
\quad
R(t\mid a,x)=\mathbb P(Y\ge t\mid A=a,X=x).
\]
Here, \(H_1\) accumulates observed event times, whereas \(H_0\) accumulates observed censoring times. The observed-data cumulative hazard functional for the event time is $\Lambda(t\mid a,x) = \int_{(0,t]}\frac{H_1(\text{d}u\mid a,x)}{R(u\mid a,x)}$. We define $S(t \mid a,x) := \prod_{(0,t]} \{1 - \Lambda(\text{d}u \mid a,x)\}$, where $\prod$ denotes the Riemann-Stieltjes product integral \citep{gill1990survey}. Similarly, the observed-data cumulative hazard functional for censoring is $\Lambda_C(t\mid a,x) = \int_{[0,t)} \frac{S(u-\mid a,x)}{S(u\mid a,x)}\frac{H_0(\text{d}u\mid a,x)}{R(u\mid a,x)}.$ The corresponding conditional censoring survival function is $G(t\mid a,x) = \prod_{[0,t)}\{1-\Lambda_C(\text{d}u\mid a,x)\}$. The factor \(S(u-\mid a,x)/S(u\mid a,x)\) accounts for possible jumps in the event-time distribution at time \(u\). When event and censoring times are continuous, this factor equals one.

Under Assumptions \ref{Ass:Treatment_ignorable}--\ref{Ass:unique_quantile}, \(\mathbb E\{S(q\mid a,X)\}\) identifies the marginal survival curve under treatment \(a\) over the relevant follow-up region. Equating this curve to \(1-\tau\) gives the identifying equation in Lemma 1 of the main paper. The proof is given in Section~\ref{app:proof-identification}.

\subsection{Additional details for the iterative implementation} \label{app:iteration}

This appendix provides further details on the iterative implementation introduced in Section~\ref{sec:estimation} of the main paper. It targets the cross-fitted EIF estimating equation by repeatedly solving localized surrogate equations. We use the notation \(\mathcal Q\), \(\mathcal O_{n,k}\), and \(\widehat\eta_{n,k}\) defined there and initialize the procedure at \(q_{a,\tau}^{(0)}\in\mathcal Q\). 

At iteration \(m\), we construct a local approximation by evaluating the survival term \( \widehat S(q\mid a,X_i) \) and the upper limit of the cumulative-hazard integral at the current value \(q^{(m)}_{a,\tau}\), while keeping the threshold indicator \(I(Y_i\le q)\) as a function of the new candidate value \(q\). This yields a localized monotone estimating equation, and we characterize its generalized solution through an augmented weighted \(L_1\) minimization problem \citep{peng2009competing}. For each fold \(k=1,\ldots,K\) and observation \(O_i\in\mathcal O_{n,k}\), define
\begin{align*}
\widehat V^{(m)}_{n,k,a,\tau}(O_i)
:=&
\widehat S_{n,k}(q^{(m)}_{a,\tau}\mid a,X_i)-1+\tau \\
&+\widehat S_{n,k}(q^{(m)}_{a,\tau}\mid a,X_i)
\frac{I(A_i=a)}{\widehat\pi_{n,k}(a\mid X_i)}
\int_0^{q^{(m)}_{a,\tau}\wedge Y_i}
\frac{\widehat\Lambda_{n,k}(\text{d}u\mid a,X_i)}
{\widehat S_{n,k}(u\mid a,X_i)\widehat G_{n,k}(u\mid a,X_i)},
\\
\widehat W^{(m)}_{n,k,a,\tau}(O_i)
:=&
\widehat S_{n,k}(q^{(m)}_{a,\tau}\mid a,X_i)
\frac{I(A_i=a)}{\widehat\pi_{n,k}(a\mid X_i)}
\frac{I(\Delta_i=1)}
{\widehat S_{n,k}(Y_i\mid a,X_i)\widehat G_{n,k}(Y_i\mid a,X_i)}.
\end{align*}
With these quantities fixed, the localized estimating equation takes the form
\begin{align*}
\frac{1}{n}
\sum_{k=1}^K
\sum_{O_i\in\mathcal O_{n,k}}
\left\{
\widehat V^{(m)}_{n,k,a,\tau}(O_i)
-
\widehat W^{(m)}_{n,k,a,\tau}(O_i)
I(Y_i\le q)
\right\}
=0.
\end{align*}
This localized moment is nonincreasing and piecewise constant in \(q\), with downward jumps at observed times carrying positive weights. Consequently, an exact zero may not exist because the step function can jump over zero. Therefore, the generalized solution of the localized estimating equation can be obtained by minimizing a convex \(L_1\)-type criterion 
\begin{align}
\widetilde U^{(m)}_{n,a,\tau}(q)
=&
\sum_{k=1}^K
\sum_{O_i\in\mathcal O_{n,k}}
\widehat W^{(m)}_{n,k,a,\tau}(O_i)
|Y_i-q| \notag\\
&+ \bigg| M - q
\sum_{k=1}^K
\sum_{O_i\in\mathcal O_{n,k}}
\left\{
2\widehat V^{(m)}_{n,k,a,\tau}(O_i)
-
\widehat W^{(m)}_{n,k,a,\tau}(O_i)
\right\} \bigg|,
\label{eq:local_L1_objective}
\end{align}
where $M$ is a positive number large enough to satisfy 
\begin{align*}
    M> \sup_{q\in\mathcal Q} \left| q \sum_{k=1}^K \sum_{O_i\in\mathcal O_{n,k}} \left\{ 2\widehat V^{(m)}_{n,k,a,\tau}(O_i) - \widehat W^{(m)}_{n,k,a,\tau}(O_i) \right\} \right|.
\end{align*}
The equivalence follows from the subgradient condition of \eqref{eq:local_L1_objective}. We therefore define the iterative update by \[ q^{(m+1)}_{a,\tau} = \arg\min_{q\in\mathcal Q} \widetilde U^{(m)}_{n,a,\tau}(q). \]

Since this is a one-dimensional convex \(L_1\)-type minimization problem, the update can be computed using standard weighted quantile or weighted median algorithms. 
Starting from an initial value \(q_{a,\tau}^{(0)}\in\mathcal Q\), the update is repeated until either \(\lvert q_{a,\tau}^{(m+1)}-q_{a,\tau}^{(m)}\rvert\) falls below a prespecified tolerance or a prespecified maximum number of iterations is reached. We denote the resulting estimator by \(\widehat q_{a,\tau}^{\mathrm{iter}}\).

This iterative implementation targets the same EIF-based estimating equation \eqref{cfEE1} as the grid-search estimator, but it avoids an exhaustive search over a dense grid. Each iteration solves a one-dimensional convex problem, which can often be implemented by a weighted quantile update. Because the update is not restricted to a prespecified grid, it can reduce the discretization error that arises when the root lies between adjacent grid points. The iterative procedure may depend on its initial value, and convergence from arbitrary starting values is not established here. We can use a coarse grid-search estimator or simple inverse-probability-of-censoring weighted quantile estimator as \(q^{(0)}_{a,\tau}\), which provides a practical starting point while avoiding the computational cost of a dense grid search. The large-sample results in Section~\ref{subsec:large_sample} of the main paper apply to either implementation, provided that its output satisfies (A1) for consistency or (A5) for asymptotic linearity, together with the other conditions of the corresponding theorem.

The numerical settings used in the simulation studies are specified in Section~\ref{app:sim-settings}.

\subsection{Conditions for consistency and asymptotic linearity} \label{app:conditions}

We use the notation of Section~\ref{subsec:large_sample} and maintain assumptions 1--4 and the requirements on the search interval \(\mathcal Q\) stated in Section~\ref{sec:estimation} of the main paper. Let \(\eta_\infty=(S_\infty,G_\infty,\pi_\infty,\Lambda_\infty)\) denote the probability limit of the fold-specific nuisance estimators. We begin with conditions ensuring consistency.

\begin{enumerate}
\item[(A1)] (Approximate solution.)
The estimator $\widehat q_{a,\tau}$ satisfies
\[
    \left|
    \frac{1}{n}
    \sum_{k=1}^K
    \sum_{O_i\in\mathcal O_{n,k}}
    \phi_{a,\tau}
    (O_i;\widehat q_{a,\tau},\widehat\eta_{n,k})
    \right| =o_p(1).
\]

\item[(A2)] (Nuisance convergence.)
There exist nuisance functions
$\eta_\infty=(S_\infty,G_\infty,\pi_\infty,\Lambda_\infty)$ such that, as $n\to\infty$,
\begin{align*}
    &\max_{1\le k\le K} \mathbb{P} \left[ \Big\{ \frac{1}{ \widehat\pi_{n,k}(a \mid X)} - \frac{1}{\pi_\infty(a \mid X)} \Big\}^2 \right] \overset{p}{\longrightarrow}0, \\
    &\max_{1\le k\le K} \mathbb P \left[ \bigg\{ \sup_{u\in[0,\bar q]} \Big| \frac{1}{\widehat G_{n,k}(u\mid a,X)} - \frac{1}{G_\infty(u\mid a,X)} \Big| \bigg\}^2 \right]    \overset{p}{\longrightarrow}0, \\
    &\max_{1\le k\le K} \mathbb P \left[ \bigg\{ \sup_{q\in\mathcal Q} \sup_{u\in[0,q]} \sup_{v\in[0,u]} \Big|    \frac{\widehat S_{n,k}(u\mid a,X)}{\widehat S_{n,k}(v\mid a,X)} - \frac{S_\infty(u\mid a,X)}       {S_\infty(v\mid a,X)} \Big| \bigg\}^2 \right] \overset{p}{\longrightarrow}0,
\end{align*}
where $\bar q:=\sup\mathcal Q$.

\item[(A3)] (Positivity.)
There exists a constant $c>0$ such that, with probability tending to one, for $\mathbb P$-almost every $x$, $\widehat\pi_{n,k}(a\mid x)\ge c, \ \pi_\infty(a\mid x)\ge c,\ $ and $\inf_{u\in[0,\bar q]}\widehat G_{n,k}(u\mid a,x)\ge c, \  \inf_{u\in[0,\bar q]}G_\infty(u\mid a,x)\ge c$ for every $k=1,\ldots,K$.

\item[(A4)] (Double robustness of the nuisance limit.)
For $\mathbb P$-almost every $x$, there exist measurable sets
$\mathcal S_x,\mathcal G_x\subset[0,\bar q]$ such that $\mathcal S_x\cup\mathcal G_x=[0,\bar q], \  $ $\Lambda^*(u\mid a,x)=\Lambda_\infty(u\mid a,x) \ \text{for all }u\in\mathcal S_x,$ and $G^*(u\mid a,x)=G_\infty(u\mid a,x)
\ \text{for all }u\in\mathcal G_x$. In addition, if $\mathcal S_x$ is a strict subset of $[0,\bar q]$, then
$\pi^*(a\mid x)=\pi_\infty(a\mid x)$. In particular, a sufficient condition is that either \(S_\infty=S^*\) on \([0,\bar q]\), or both \(G_\infty=G^*\) on \([0,\bar q]\) and \(\pi_\infty=\pi^*\).
\end{enumerate}

Conditions (A1)--(A4) are sufficient for consistency of the proposed estimator. Condition (A1) allows the numerical procedure to return an approximate solution to the cross-fitted estimating equation, rather than an exact root. This formulation is useful because the empirical moment may be nonsmooth in \(q\) and an exact root may not exist in finite samples. 
Condition (A2) requires the fold-specific nuisance estimators to converge, in appropriate \(L_2(\mathbb P)\) senses, to fixed limiting functions. Condition (A2) is stated in terms of the nuisance-dependent quantities that enter the estimating function, namely inverse propensity and censoring probabilities and ratios of conditional survival functions. The uniformity over \(q\in\mathcal Q\) is needed because the estimating equation is evaluated over the search interval \(\mathcal Q\), and the estimator is required to approximately solve it within this interval. 
Condition (A3) imposes positivity on the estimated and limiting propensity and censoring survival functions over the estimation interval, whereas assumption~\ref{Ass:true_positive} concerns their true counterparts. These lower bounds prevent unstable inverse-probability weights in the estimating function. In practice, the bounds can be enforced by truncating the estimated probabilities away from zero.
Condition (A4) encodes the double robustness of the population moment. A simple sufficient condition is that either the event-time component is consistently estimated over the relevant time region, or both the censoring survival function and the propensity score are consistently estimated. Thus, consistency of the estimator does not require all nuisance components to converge to their true counterparts.

We now present additional conditions under which $\widehat q_{a,\tau}$ is asymptotically linear.

\begin{enumerate}

\item[(A5)] (Root-\(n\) approximate solution.)
The estimator \(\widehat q_{a,\tau}\in\mathcal Q\) satisfies
\[
\left|
    \frac{1}{n}
    \sum_{k=1}^K
    \sum_{O_i\in\mathcal O_{n,k}}
    \phi_{a,\tau}
    (O_i;\widehat q_{a,\tau},\widehat\eta_{n,k})
\right|
=o_p(n^{-1/2}).
\]

\item[(A6)] (Correct nuisance limits.)
For asymptotic linearity, the nuisance estimators converge to the true nuisance functions, that is, $\eta_\infty=\eta^* = (S^*,G^*,\pi^*,\Lambda^*)$.

\item[(A7)] (Local differentiability.)
The marginal distribution of \(T(a)\) admits a continuous density \(f_a\) in a neighborhood of \(q^*_{a,\tau}\), with $0<f_a(q^*_{a,\tau})<\infty.$

\item[(A8)] (Second-order remainder rates.)
For each $q\in\mathcal Q$, define
\begin{align*}
r_{n,q,a,1} &:= \max_{1\le k\le K} \mathbb P \left| \left\{ \widehat\pi_{n,k}(a\mid X)-\pi^*(a\mid X) \right\} \left\{ \widehat S_{n,k}(q\mid a,X)-S^*(q\mid a,X) \right\} \right|, \\
r_{n,q,a,2} &:= \max_{1\le k\le K} \mathbb P \left| \widehat S_{n,k}(q\mid a,X) \int_0^q \left\{ \frac{G^*(u\mid a,X)}{\widehat G_{n,k}(u\mid a,X)} -1 \right\} \times \mathrm d \left\{ \frac{S^*(u\mid a,X)} {\widehat S_{n,k}(u\mid a,X)} -1 \right\} \right|.
\end{align*}
For every deterministic sequence $\delta_n\downarrow0$, it holds that $\sup_{q\in\mathcal Q:\,|q-q^*_{a,\tau}|\le\delta_n} r_{n,q,a,1} = o_p(n^{-1/2})$ and $\sup_{q\in\mathcal Q:\,|q-q^*_{a,\tau}|\le\delta_n} r_{n,q,a,2} = o_p(n^{-1/2})$.
\end{enumerate}

Conditions (A5)--(A8) strengthen the requirements for asymptotic linearity. Conditions (A5) and (A6) imply (A1) and (A4), respectively, so together with (A2) and (A3) they also ensure the consistency established in Theorem~\ref{Thm:consistency}. Condition (A5) makes the approximate-root error negligible at the \(n^{-1/2}\) scale. Condition (A6), together with (A2), requires the nuisance estimators to converge to their true counterparts. Condition (A7) ensures that the marginal distribution is locally well behaved at \(q^*_{a,\tau}\). It allows first-order errors in the estimating equation to be translated into first-order errors in the quantile estimator, with scaling determined by \(f_a(q^*_{a,\tau})^{-1}\). Condition (A8) controls the two second-order remainder terms involving event-time estimation error together with propensity-score and censoring estimation errors, respectively. It requires these terms to be \(o_p(n^{-1/2})\) uniformly over shrinking neighborhoods of \(q^*_{a,\tau}\). Thus, the nuisance estimators need not each converge at the \(n^{-1/2}\) rate. Correctly specified regular parametric models provide a simple setting in which these requirements can be met. For flexible estimators, the attainable rates depend on the complexity of the nuisance functions and whether the estimation methods exploit structure such as smoothness or sparsity. Cross-fitting relaxes empirical-process restrictions but does not by itself guarantee these remainder rates. Section~\ref{app:remainder}  provides an illustrative set of sufficient \(L_2\) rate conditions for (A8), together with a short verification.

\subsection{Sufficient condition for (A8)}
\label{app:remainder}

We provide sufficient conditions for (A8) in the special case of absolutely continuous event-time cumulative hazards. Fix \(a\in\{0,1\}\) and let \(\bar q=\sup\mathcal Q<\infty\). Suppose that, for almost every \(X\) and each fold \(k\),
\[
\Lambda^*(t\mid a,X)
=
\int_0^t\lambda^*(u\mid a,X)\,\mathrm du,
\qquad
\widehat\Lambda_{n,k}(t\mid a,X)
=
\int_0^t\widehat\lambda_{n,k}(u\mid a,X)\,\mathrm du,
\]
for \(t\in[0,\bar q]\), where the hazard functions are nonnegative and integrable. Let the corresponding survival functions be
\[
S^*(t\mid a,X)=\exp\{-\Lambda^*(t\mid a,X)\},
\qquad
\widehat S_{n,k}(t\mid a,X)
=
\exp\{-\widehat\Lambda_{n,k}(t\mid a,X)\}.
\]

Define
\[
e_{\pi,n}
=
\max_{1\le k\le K}
\left[
\mathbb E\left\{
\widehat\pi_{n,k}(a\mid X)-\pi^*(a\mid X)
\right\}^{2}
\right]^{1/2},
\]
and, for \(H\in\{G,\lambda\}\), define
\[
e_{H,n}
=
\max_{1\le k\le K}
\left[
\mathbb E\int_0^{\bar q}
\left\{
\widehat H_{n,k}(u\mid a,X)-H^*(u\mid a,X)
\right\}^{2}\,\mathrm du
\right]^{1/2}.
\]
Here, expectations integrate over the marginal distribution of \(X\), with the fitted nuisance functions held fixed. Assume that these quantities are finite. Under (A3), the product-rate conditions
\[
e_{\pi,n}e_{\lambda,n}=o_p(n^{-1/2}),
\qquad
e_{G,n}e_{\lambda,n}=o_p(n^{-1/2})
\]
are sufficient for (A8).

To verify this claim, suppress the treatment and covariate arguments in the calculations below. Since \(x\mapsto e^{-x}\) has derivative bounded in absolute value by one on \([0,\infty)\), it follows that
\begin{align*}
\sup_{q\in[0,\bar q]}
|\widehat S_{n,k}(q)-S^*(q)|
&\le
\sup_{q\in[0,\bar q]}
|\widehat\Lambda_{n,k}(q)-\Lambda^*(q)|\\
&\le
\int_0^{\bar q}
|\widehat\lambda_{n,k}(u)-\lambda^*(u)|\,\mathrm du\\
&\le
\sqrt{\bar q}
\left[
\int_0^{\bar q}
\{\widehat\lambda_{n,k}(u)-\lambda^*(u)\}^{2}\,\mathrm du
\right]^{1/2},
\end{align*}
where the last inequality is Cauchy–Schwarz applied to the time integral. Multiplying by the absolute propensity-score error and applying Cauchy–Schwarz to the expectation over \(X\) gives
\begin{align*}
\sup_{q\in\mathcal Q}r_{n,q,a,1}
&\le
\sqrt{\bar q}\,
\max_{1\le k\le K}
\mathbb E\left[
|\widehat\pi_{n,k}-\pi^*|
\left\{
\int_0^{\bar q}
(\widehat\lambda_{n,k}(u)-\lambda^*(u))^{2}\,\mathrm du
\right\}^{1/2}
\right]\\
&\le
\sqrt{\bar q}\,e_{\pi,n}e_{\lambda,n}.
\end{align*}

For the second remainder term, absolute continuity yields
\[
\mathrm d\left\{\frac{S^*(u)}{\widehat S_{n,k}(u)}-1\right\}
=
\frac{S^*(u)}{\widehat S_{n,k}(u)}
\{\widehat\lambda_{n,k}(u)-\lambda^*(u)\}\,\mathrm du.
\]
Moreover, the monotonicity of \(\widehat S_{n,k}\) and the bound \(S^*(u)\le1\) imply
\[
0\le
\frac{\widehat S_{n,k}(q)S^*(u)}
{\widehat S_{n,k}(u)}
\le1,
\qquad 0\le u\le q\le\bar q.
\]
On the event where the lower bound \(\widehat G_{n,k}\ge c\) in (A3) holds for every fold, these identities give
\begin{align*}
&\left|
\widehat S_{n,k}(q)
\int_0^q
\left\{\frac{G^*(u)}{\widehat G_{n,k}(u)}-1\right\}
\mathrm d\left\{\frac{S^*(u)}{\widehat S_{n,k}(u)}-1\right\}
\right|\\
&\quad\le
\int_0^q
\frac{\widehat S_{n,k}(q)S^*(u)}{\widehat S_{n,k}(u)}
\frac{|G^*(u)-\widehat G_{n,k}(u)|}{\widehat G_{n,k}(u)}
|\widehat\lambda_{n,k}(u)-\lambda^*(u)|\,\mathrm du\\
&\quad\le
c^{-1}\int_0^{\bar q}
|\widehat G_{n,k}(u)-G^*(u)|
|\widehat\lambda_{n,k}(u)-\lambda^*(u)|\,\mathrm du.
\end{align*}
Applying Cauchy–Schwarz to the joint integration over time and \(X\), we obtain
\begin{align*}
\sup_{q\in\mathcal Q}r_{n,q,a,2}
&\le
c^{-1}\max_{1\le k\le K}
\mathbb E\int_0^{\bar q}
|\widehat G_{n,k}(u)-G^*(u)|
|\widehat\lambda_{n,k}(u)-\lambda^*(u)|\,\mathrm du\\
&\le
c^{-1}\max_{1\le k\le K}
\left[
\mathbb E\int_0^{\bar q}
\{\widehat G_{n,k}(u)-G^*(u)\}^{2}\,\mathrm du
\right]^{1/2}
\left[
\mathbb E\int_0^{\bar q}
\{\widehat\lambda_{n,k}(u)-\lambda^*(u)\}^{2}\,\mathrm du
\right]^{1/2}\\
&\le
c^{-1}e_{G,n}e_{\lambda,n}.
\end{align*}

The positivity event has probability tending to one by (A3). Consequently, the stated product-rate conditions make both remainder terms \(o_p(n^{-1/2})\) uniformly over \(\mathcal Q\), which implies the local uniform requirements in (A8). For example, the product-rate conditions hold if all three error norms are \(o_p(n^{-1/4})\), or if \(e_{\pi,n},e_{G,n}=O_p(n^{-1/2})\) and \(e_{\lambda,n}=o_p(1)\). Thus, the nuisance estimators need not converge at the same rate. This example concerns absolutely continuous cumulative hazard estimators and does not directly cover step-function estimates.

\subsection{Additional details for Wald-type inference}
\label{app:wald}

Wald-type inference requires estimating the marginal density \(f_a(q^*_{a,\tau})\), which enters the influence function for the treatment-specific quantile. This appendix first describes the implementation and consistency requirements of the density estimator and then provides additional details for treatment-specific and QTE inference. We use the notation and estimated influence functions defined in Section~\ref{subsec:infer_qte} of the main paper.

We estimate \(f_a(q^*_{a,\tau})\) by evaluating the negative local slope of an estimated treatment-specific marginal survival curve near \(\widehat q_{a,\tau}\). A two-point finite-difference approximation divides the decrease in estimated survival probability between two nearby time points by their time difference. A local linear approximation instead uses the negative fitted slope from a regression of estimated survival probabilities on time over neighboring grid points.

Condition~(A7) ensures that the true density is continuous near $q_{a,\tau}^{*}$ and positive at this quantile. 
Wald inference additionally requires consistent estimation of this density. 
For the untruncated two-point approximation, a sufficient condition is that both evaluation points converge to $q_{a,\tau}^{*}$ and the local uniform estimation error of the marginal survival curve is $o_p(h_n)$, where $h_n>0$ denotes the distance between the points. A finer search grid can reduce discretization error in quantile estimation, but a smaller differencing interval can amplify errors in the estimated survival curve.

The asymptotic variance of \(\sqrt n(\widehat q_{a,\tau}-q^*_{a,\tau})\) is then estimated by
\[
    \widehat\sigma_{a,\tau}^2
    =
    \mathbb P_n
    \left[
        \left\{
            \widehat\psi_{a,\tau}(O)
            -
            \mathbb P_n\widehat\psi_{a,\tau}(O)
        \right\}^2
    \right].
\]
A pointwise Wald-type \(100(1-\alpha)\%\) confidence interval for \(q^*_{a,\tau}\) is therefore
\[
    \widehat q_{a,\tau}
    \pm
    z_{1-\alpha/2}
    \frac{\widehat\sigma_{a,\tau}}{\sqrt n},
\]
where \(z_{1-\alpha/2}\) denotes the
\((1-\alpha/2)\)-quantile of the standard normal distribution.

For inference on the QTE, we use the difference of the two treatment-specific estimated influence functions and its corresponding empirical variance. Under the conditions of Theorem~\ref{Thm:asymp} and consistent density estimation for both treatment levels, the estimated EIFs converge to their true counterparts in empirical mean square. With cross-fitting, this convergence follows from the bounds and continuity properties established under the stated conditions; see Lemma \ref{lem:nuisbound} in Section~\ref{app:auxiliary} and the proof of Theorem~\ref{Thm:asymp}. Consequently, \(\widehat\sigma_{a,\tau}^{2}\) and \(\widehat\sigma_{\Delta,\tau}^{2}\) consistently estimate the corresponding asymptotic variances. The resulting Wald-type inference for the QTE is summarized in the following corollary.

\begin{corollary}[Wald-type inference for the QTE]
\label{Cor:qte_inference}
Suppose that the conditions of Theorem~\ref{Thm:asymp} hold for both \(a=0\) and \(a=1\). Suppose further that $\widehat\sigma^2_{\Delta,\tau}\overset{p}{\longrightarrow}\sigma^2_{\Delta,\tau}:=\mathbb P\{\psi_{\Delta,\tau}^2(O)\}$, where \(\psi_{\Delta,\tau}(O)=\psi_{1,\tau}(O)-\psi_{0,\tau}(O)\) and \(0<\sigma^2_{\Delta,\tau}<\infty\). Then 
\begin{align*}
    \frac{\widehat\Delta_{\tau}-\Delta^*_{\tau}}{\widehat\sigma_{\Delta,\tau}/\sqrt n}\rightsquigarrow N(0,1).
\end{align*}
Consequently,
\begin{align*}
    \mathbb P\left\{\Delta^*_\tau\in\left[\widehat\Delta_\tau-z_{1-\alpha/2}\frac{\widehat\sigma_{\Delta,\tau}}{\sqrt n},
    \;
    \widehat\Delta_\tau+z_{1-\alpha/2}\frac{\widehat\sigma_{\Delta,\tau}}{\sqrt n}\right]\right\}\longrightarrow 1-\alpha.
\end{align*}
\end{corollary}

The corollary follows directly from the asymptotic linear representation in Theorem~\ref{Thm:asymp}, consistency of the plug-in variance estimator, and Slutsky's theorem.

\subsection{Additional details for the fixed-nuisance empirical bootstrap}
\label{app:bootstrap}

Building on the bootstrap construction in Section~\ref{subsec:infer_qte} of the main paper, we give the complete procedure for \(R\) bootstrap replications. Let \(r=1,\ldots,R\) index the replications, and use \(I_j^{\mathrm b,r}\), \(\widehat M_{n,a,\tau}^{\mathrm b,r}\), \(\widehat q_{a,\tau}^{\mathrm b,r}\), and \(\widehat\Delta_\tau^{\mathrm b,r}\) to denote the corresponding quantities in replication \(r\). The nuisance estimates \(\{\widehat\eta_{n,k}:k=1,\ldots,K\}\), obtained from the original sample, are held fixed across all replications.

In Algorithm~\ref{alg:bootstrap}, the same bootstrap resample is used to compute \(\widehat q^{\mathrm b,r}_{1,\tau}\) and \(\widehat q^{\mathrm b,r}_{0,\tau}\), so that the dependence between the two treatment-specific quantile estimators is preserved when constructing inference for \(\Delta_\tau\). The empirical resampling step also admits an equivalent multinomial-weighted representation. In bootstrap replication \(r\), let \(N_i^{\mathrm b,r}=\sum_{j=1}^n I(I_j^{\mathrm b,r}=i)\) be the number of times \(O_i\) is selected, for \(i=1,\ldots,n\). Then, conditionally on the observed data, 
\[
    (N_1^{\mathrm b,r},\ldots,N_n^{\mathrm b,r})
    \sim
    \mathrm{Multinomial}
    \left(n;\frac1n,\ldots,\frac1n\right),
    \]
and the bootstrap estimating moment can be written equivalently as
\[
    \widehat M^{\mathrm b,r}_{n,a,\tau}(q)
    =
    \frac1n
    \sum_{i=1}^n
    N_i^{\mathrm b,r}
    \phi_{a,\tau}(O_i;q,\widehat\eta_{n,k(i)}).
\]
Thus, explicitly resampling observations and assigning multinomial weights to the original observations produce exactly the same bootstrap estimating equation. In both representations, each observation is evaluated using its original fold-specific nuisance estimate.

\begin{algorithm}[t]
\caption{Fixed-nuisance empirical bootstrap for QTE of time-to-event data}
\label{alg:bootstrap}

\begin{minipage}{\hsize}

\textit{Input:} Observed data \(O_1,\ldots,O_n\), quantile level
\(\tau\), search set \(\mathcal Q\), and number of bootstrap
replications \(R\).

\begin{enumerate}
    \item Fit the nuisance functions on the original sample,
    using the cross-fitting scheme described in
    Section~\ref{sec:estimation}, and denote the resulting
    nuisance estimates by
    \(\widehat\eta=\{\widehat\eta_{n,k}:k=1,\ldots,K\}\).

    \item Compute the treatment-specific quantile estimators
    \(\widehat q_{a,\tau}\), \(a=0,1\). Set
    \(\widehat\Delta_\tau
    =\widehat q_{1,\tau}-\widehat q_{0,\tau}\).

    \item For each bootstrap replication \(r=1,\ldots,R\):
        \renewcommand{\labelenumii}{%
            \arabic{enumi}.\arabic{enumii}%
        }
        \begin{enumerate}
            \item Draw bootstrap indices
            \(I^{\mathrm b,r}_1,\ldots,I^{\mathrm b,r}_n
            \overset{\text{iid}}{\sim}
            \mathrm{Unif}\{1,\ldots,n\}\),
            conditionally on the observed data.

            \item Keeping \(\widehat\eta\) fixed, define
            \[
            \widehat M^{\mathrm b,r}_{n,a,\tau}(q)
            = n^{-1}\sum_{j=1}^n
            \phi_{a,\tau}\bigl(
                O_{I^{\mathrm b,r}_j};
                q,\widehat\eta_{n,k({I^{\mathrm b,r}_j})}
            \bigr),
            \quad a=0,1.
            \]

            \item Recompute
            \(\widehat q^{\mathrm b,r}_{a,\tau}\),
            \(a=0,1\), as an approximate solution to the
            fixed-nuisance bootstrap estimating equation
            \(\widehat M^{\mathrm b,r}_{n,a,\tau}(q)=0\).

            \item Compute the bootstrap QTE
            \(\widehat\Delta^{\mathrm b,r}_\tau
            =\widehat q^{\mathrm b,r}_{1,\tau}
            -\widehat q^{\mathrm b,r}_{0,\tau}\).
        \end{enumerate}
\end{enumerate}

\textit{Output:} Original estimators \(\widehat q_{a,\tau}\),
\(a=0,1\) and \(\widehat\Delta_\tau\), together with bootstrap
estimators
\(\left\{
    \widehat q^{\mathrm b,r}_{a,\tau}:
    r=1,\ldots,R,\ a=0,1
\right\}\)
and
\(\left\{
    \widehat\Delta^{\mathrm b,r}_\tau:
    r=1,\ldots,R
\right\}\).

\end{minipage}
\end{algorithm}

For the theoretical development, we again suppress the bootstrap replication index \(r\) and write \(\widehat M_{n,a,\tau}^{\mathrm b}\) and \(\widehat q_{a,\tau}^{\mathrm b}\) for the estimating moment and quantile estimator from a generic bootstrap replication.
We require the bootstrap estimator to satisfy
\begin{align}
    \left|
    \widehat M^{\mathrm b}_{n,a,\tau}
    (\widehat q^{\mathrm b}_{a,\tau})
    \right|
    =
    o_{\mathbb P_{\mathrm b}}(n^{-1/2}) \label{eq:B1}
\end{align}
in \(\mathbb P\)-probability. This is the bootstrap analogue of Condition~(A5) and requires the residual of the bootstrap estimating equation to be negligible at the \(n^{-1/2}\) scale.


\section{Proofs of the main results}
\label{supp:proofs}

\subsection{Proof of Lemma~\ref{Lem:identify}}
\label{app:proof-identification}

\begin{proof}

Firstly, we have

\begin{align*}
    \tau 
    &= \mathbb P_F(T(a)\leq q_{a,\tau}) \quad \text{(Assumption 4)} \\
    &= \mathbb E[ \mathbb P_F(T(a)\leq q_{a,\tau}|X ) ] \\
    &= \mathbb E[\mathbb P_F(T(a)\leq q_{a,\tau}|A = a, X )] \quad \text{(Assumption 1)} \\
    &= \mathbb E[\mathbb P_F(T\leq q_{a,\tau}|A = a, X )]  \\
    &= 1- \mathbb E[ S(q_{a,\tau}|a, X) ]
\end{align*}
The second equality follows from the law of iterated expectations. The fourth equality follows from consistency. The last equality follows from the definition of $S(t|a, X)$. 

Next, we establish identification of $S(q_{a,\tau} \mid a, X)$ based on proposition 1 of \citet{westling2024inference}. Since $T$ is a positive random variable, by Theorem 11 of \citet{gill1990survey} we then have
\begin{align*}
S(q_{a,\tau} \mid a,X) = \mathbb P_F(T > q_{a,\tau} \mid A=a,X) = \prod_{(0,q_{a,\tau}]} \{1 - \Lambda(\text{d}u \mid a,X)\}
\end{align*}
where $\Lambda(q_{a,\tau} \mid a,X) = -\int_{(0,q_{a,\tau}]} \frac{S(\text{d}u \mid a,X)}{S(u- \mid a,X)}$. Now we consider the identification of $\Lambda(q_{a,\tau} \mid a,X)$. 

Recall that $R(u\mid a,X) := \mathbb P(Y\ge u\mid A=a,X)$. Under the definition of $Y$ and consistency, we have
\begin{align*}
    R(u\mid a,X) 
    &= \mathbb{P}_F(T \geq u, C \geq u \mid A=a, X) \\
    &= \mathbb{P}_F(T(a) \geq u, C(a) \geq u \mid A=a, X)  \\
    &= \mathbb{P}_F(T(a) \geq u \mid A=a, X)\mathbb{P}_F(C(a) \geq u \mid A=a, X) \quad \text{(Assumption 2)}  \\
    &= S(u- \mid a,X)G(u \mid a,X)
\end{align*}

Moreover, by the definition of \(H_1\),
\begin{align*}
    H_1(\text{d}u\mid a,X)
    &= \mathbb P(Y\in \text{d}u,\Delta=1\mid A=a,X) \\
    &= \mathbb P_F(T\in \text{d}u,C\ge u\mid A=a,X) \\
    &= -G(u\mid a,X)S(\text{d}u\mid a,X) \quad \text{(Assumption 2)} 
\end{align*}

Therefore,
\begin{align*}
\Lambda(q_{a,\tau} \mid a,X) =& -\int_{(0,q_{a,\tau}]} \frac{S(\text{d}u \mid a,X)}{S(u- \mid a,X)} \\
=& \int_{(0,q_{a,\tau}]} \frac{-G(u \mid a,X)S(\text{d}u \mid a,X)}{G(u \mid a,X)S(u- \mid a,X)} \\
=& \int_{(0,q_{a,\tau}]} \frac{H_{1}(\text{d}u \mid a,X)}{R(u \mid a,X)}.
\end{align*}
Thus, \(\Lambda(q_{a,\tau}\mid a,X)\), and hence \(S(q_{a,\tau}\mid a,X)\), are identified from the observed-data distribution. Assumption~\ref{Ass:unique_quantile} ensures that the identifying equation has a unique solution, completing the proof.

\end{proof}

\subsection{Proof of Theorem~\ref{Thm:EIF}}
\label{app:proof-eif}

\begin{proof}

First, the observed-data density factors as
\begin{equation*}
    p(o) = [p_1(y,\delta|x)\pi(x)]^A\ [p_0(y,\delta|x)(1-\pi(x))]^{1-A} \ p_X(x),
\end{equation*}
where \(p_j(y,\delta\mid x)\) is the conditional density of \((Y,\Delta)\) given \(A=j,X=x\) for \(j=0,1\), \(p_X(x)\) is the marginal density of \(X\), and \(\pi(x)=\mathbb P(A=1\mid X=x)\) is the propensity score. All densities are taken with respect to suitable dominating measures, with \(\mathrm dx\) denoting the reference measure for \(X\).

We consider a regular parametric submodel indexed by $\epsilon$ as
\begin{equation*}
    p(o;\epsilon) = [p_1(y,\delta|x;\epsilon)\pi(x;\epsilon)]^A\ [p_0(y,\delta|x;\epsilon)(1-\pi(x;\epsilon))]^{1-A} \ p_X(x;\epsilon),
\end{equation*}
which equals $p(o)$ when $\epsilon = 0$. Unless dependence on \(\epsilon\) is explicitly indicated, all nuisance functions are evaluated at the true distribution \(\mathbb P\). We omit the superscript \(*\) for notational convenience.

Then we can derive the corresponding score $\ell(O;\epsilon)$ as
\begin{equation*}
    \ell(O;\epsilon) = 
    A\,\dot{\ell}_1(Y,\Delta \mid X;\epsilon) +
    (1-A)\,\dot{\ell}_0(Y,\Delta \mid X;\epsilon) + 
    \frac{A-\pi(X;\epsilon)}{\pi(X;\epsilon)\{1-\pi(X;\epsilon)\}}
    \dot{\pi}(X;\epsilon) + 
    \dot{\ell}_X(X;\epsilon)
\end{equation*}
where $\dot{\ell}_j(Y,\Delta \mid X;\epsilon) = \frac{\partial}{\partial \epsilon} \log p_j(Y,\Delta \mid X;\epsilon), \  j=0,1$, $\dot{\pi}(X;\epsilon) 
= \frac{\partial}{\partial \epsilon} \pi(X;\epsilon)$, $\dot{\ell}_X(X;\epsilon)
= \frac{\partial}{\partial \epsilon} \log p_X(X;\epsilon)$.

The tangent space is 
\begin{equation*}
    \mathcal{H} = \Big\{A\,h_1(Y,\Delta,X) + (1-A)\,h_0(Y,\Delta,X) + b(X)\{A-\pi(X)\} + h_X(X) \Big\}
\end{equation*}
where all displayed components are square-integrable under \(\mathbb P\), $\mathbb E\{h_j(Y,\Delta,X)\mid X,A=j\}=0,\ j=0,1,$ and \(\mathbb E\{h_X(X)\}=0\).

Then we need to use the observed data to express the target quantity $q_{a,\tau}$, according to lemma \ref{Lem:identify}, we have $\mathbb E\{S(q_{a,\tau}|a, X) - 1 + \tau \} = 0$. Consider the parametric $\epsilon$ and take the partial derivative of both sides of this equation with respect to $\epsilon$ at $0$ as follows: 
\begin{align*}
    0 =& \left.\frac{\partial}{\partial \epsilon}\ \int [S(q_{a,\tau}(\epsilon)|a, x; \epsilon)-1+\tau]p_X(x;\epsilon) \text{d}x \right |_{\epsilon=0}\\
    0 =& \int \frac{\partial}{\partial \epsilon}\left\{[S(q_{a,\tau}(\epsilon)|a, x; \epsilon)-1+\tau]p_X(x;\epsilon)\right\} |_{\epsilon=0} \text{d}x \\
    0 =& \int\left\{\frac{\partial}{\partial \epsilon}[S(q_{a,\tau}(\epsilon)|a, x; \epsilon)-1+\tau] |_{\epsilon=0} \ p_X(x;0)\right\}\text{d}x\ \\ & \ +\ 
    \int[S(q_{a,\tau}(0)|a, x; 0)-1+\tau]\ \dot{\ell}_X(x;0)p_X(x;0)\ \text{d}x \\
    0 =& -f_a(q_{a,\tau}(0)) \left.\frac{\partial q_{a,\tau}(\epsilon)}{\partial \epsilon}\right|_{\epsilon=0} +
    \int \frac{\partial}{\partial \epsilon} S(q_{a,\tau}(0)|a,x;\epsilon)|_{\epsilon=0}\ p_X(x)\ \text{d}x \\ 
    & \  + \int[S(q_{a,\tau}|a, x)-1+\tau]\ \dot{\ell}_X(x)p_X(x)\ \text{d}x
\end{align*}

Then we have 
\begin{align*}
    \frac{\partial q_{a,\tau}(\epsilon)}{\partial \epsilon}\bigg|_{\epsilon=0}
    = \frac{1}{f_a(q_{a,\tau})}\ 
   \bigg\{ 
    \int &\frac{\partial}{\partial \epsilon} S(q_{a,\tau}|a,x;\epsilon)|_{\epsilon=0}\ p_X(x)\ \text{d}x \\ 
    & + \int[S(q_{a,\tau}|a, x)-1+\tau]\ \dot{\ell}_X(x)p_X(x)\ \text{d}x
    \bigg\} 
\end{align*}

Write $\pi(a\mid X) := \pi(X)^a(1-\pi(X))^{1-a}$, and let 
\begin{align*}
    \psi_{a,\tau}(O) 
        = \frac{1}{f_a(q_{a,\tau})} \Big\{  
            S(q_{a,\tau}|a, X)& - 1 + \tau - S(q_{a,\tau}|a, X) \frac{I(A=a)}{\pi(a\mid X)} \\ 
            &\times \big\{ 
                \frac{I(Y \leq q_{a,\tau}\ ,\Delta=1)}{S(Y|a,X)G(Y|a,X)} 
                - \int_0^{q_{a,\tau} \land Y} \frac{\Lambda(\text{d}u|a,X)}{S(u|a,X) G(u|a,X)} 
            \big\} 
        \Big\}
\end{align*}
We can verify that $\psi_{a,\tau}(O)$ belongs to the tangent space $\mathcal{H}$, and
\begin{align} 
    \frac{\partial q_{a,\tau}(\epsilon)}{\partial \epsilon}\bigg|_{\epsilon=0} = \mathbb E \left\{
    \psi_{a,\tau}(O)\cdot \ell(O)
    \right\} \label{ee:verify}
\end{align}
where $\ell(O)=\left.\partial \log p(O;\epsilon)/\partial\epsilon\right|_{\epsilon=0}$, so $\psi_{a,\tau}(O)$ is the efficient influence function in theorem \ref{Thm:EIF}. In order to verify \eqref{ee:verify}, we divide $\left.\frac{\partial q_{a,\tau}(\epsilon)}{\partial \epsilon}\right|_{\epsilon=0}$ into two terms, $\psi_{a,\tau}(O)$ into two terms, and $ \ell(O)$ into three terms as follows:

\begin{align*}
    \left.\frac{\partial q_{a,\tau}(\epsilon)}{\partial \epsilon}\right|_{\epsilon=0}
    = & \frac{1}{f_a(q_{a,\tau})}\ 
    \left\{ 
    \int \frac{\partial}{\partial \epsilon} S(q_{a,\tau}|a,x;\epsilon)|_{\epsilon=0}\ p_X(x)\ \text{d}x \right \} \tag{i} \\
      & + \frac{1}{f_a(q_{a,\tau})}\ 
    \left\{ \int[S(q_{a,\tau}|a, x)-1+\tau]\ \dot{\ell}_X(x)p_X(x)\ \text{d}x
    \right \} \tag{ii}
\end{align*}

\begin{align*}
    \psi_{a,\tau}(O)
    =
    \frac{1}{f_a(q_{a,\tau})}
    \big\{
    S(q_{a,\tau}|a, X)-1 &+\tau \big\} \tag{a} \\
    + \frac{1}{f_a(q_{a,\tau})}
    \bigg\{
    S(q_{a,\tau}|a, X)& \frac{I(A=a)}{\pi(a\mid X) } \tag{b} \\ \big\{
    \int_0^{q_{a,\tau} \land Y}& \frac{\Lambda(\text{d}u|a,X)}{S(u|a,X) G(u|a,X)} - \frac{I(Y \leq q_{a,\tau},\Delta=1)}{S(Y|a,X)G(Y|a,X)}
    \big\}
    \bigg\}  \notag
\end{align*}

\begin{align*}
    \ell(O) = & A\dot{\ell_1}(Y,\Delta|X) + (1-A) \dot{\ell_0}(Y,\Delta|X) \tag{c} \\
    & + \frac{A-\pi(X)}{\pi(X)(1-\pi(X))}\dot{\pi}(X) \tag{d}\\
    & + \dot{\ell}_X(X) \tag{e}
\end{align*}

We verify that the sum of the six expectations corresponding to (a)(c), (a)(d), (a)(e), (b)(c), (b)(d), and (b)(e) equals (i) + (ii).

(a)(c):
\begin{align*}
    & \mathbb E\left\{
    \frac{1}{f_a(q_{a,\tau})}
    \left\{
    S(q_{a,\tau}|a, X)-1+\tau \right\}
    [A\dot{\ell_1}(Y,\Delta|X) + (1-A) \dot{\ell_0}(Y,\Delta|X)]
    \right\} \\
    = &
    \mathbb E\left[\mathbb E\left\{
    \frac{1}{f_a(q_{a,\tau})}
    \left\{
    S(q_{a,\tau}|a, X)-1+\tau \right\}
    [A\dot{\ell_1}(Y,\Delta|X) + (1-A) \dot{\ell_0}(Y,\Delta|X)] \bigg|X
    \right\} \right] \\
    = &
    \mathbb E\bigg[ \sum_{j=0,1}
    \pi(j\mid X) \mathbb E\left\{
    \frac{1}{f_a(q_{a,\tau})}
    \left\{
    S(q_{a,\tau}|a, X)-1+\tau \right\}
    \dot{\ell_j}(Y,\Delta|X) \bigg|X,A=j
    \right\}  
    \bigg]
\end{align*}
These equalities hold by the law of iterated expectation and since $\mathbb E[\dot{\ell_j}(Y,\Delta|X)|X,A=j]=0$ for $j=0,1$, the expectation of (a)(c) equals 0. 

(a)(d):
\begin{align*}
    &\mathbb E\left\{
    \frac{1}{f_a(q_{a,\tau})}
    [S(q_{a,\tau}|a, X)-1+\tau]
    \left[\frac{A-\pi(X)}{\pi(X)(1-\pi(X))}\dot{\pi}(X)\right]
    \right\} \\
    = &
    \mathbb E\left[\mathbb E\left\{
    \frac{1}{f_a(q_{a,\tau})}
    [S(q_{a,\tau}|a, X)-1+\tau]
    \left[\frac{A-\pi(X)}{\pi(X)(1-\pi(X))}\dot{\pi}(X)\right] \bigg|X
    \right\} \right]
\end{align*} 
This expectation is zero because \(\mathbb E(A\mid X)=\pi(X)\).

(a)(e):
\begin{align*}
    & \mathbb E\left\{
    \frac{1}{f_a(q_{a,\tau})}
    [S(q_{a,\tau}|a, X)-1+\tau]\dot{\ell}_X(X)
    \right\} \\
    = & \frac{1}{f_a(q_{a,\tau})}\ 
    \left \{ \int[S(q_{a,\tau}|a, x)-1+\tau]\ \dot{\ell}_X(x)p_X(x)\text{d}x
    \right \}
\end{align*}
The right side of this equation is (ii).

(b)(c):

\begin{align*}
    &\mathbb E\Bigg\{
    \frac{1}{f_a(q_{a,\tau})}
    S(q_{a,\tau}|a, X) \frac{I(A=a)}{\pi(a\mid X)}
    \{
    \int_0^{q_{a,\tau} \land Y} \frac{\Lambda(\text{d}u|a,X)}{S(u|a,X) G(u|a,X)} - \frac{I(Y \leq q_{a,\tau},\Delta=1)}{S(Y|a,X)G(Y|a,X)}
    \} \\
    &\hspace{2.8cm}\times
    [A\dot{\ell_1}(Y,\Delta|X) + (1-A) \dot{\ell_0}(Y,\Delta|X)]
    \Bigg\} \\
    = &
    \mathbb E\bigg\{ 
    \frac{1}{f_a(q_{a,\tau})}
    S(q_{a,\tau}|a, X) \frac{I(A=a)}{\pi(a\mid X)} \\
    & \hspace{2.8cm}\times \{
    \int_0^{q_{a,\tau} \land Y} \frac{\Lambda(\text{d}u|a,X)}{S(u|a,X) G(u|a,X)} - \frac{I(Y \leq q_{a,\tau},\Delta=1)}{S(Y|a,X)G(Y|a,X)}
    \}
    \dot{\ell_a}(Y,\Delta|X)
    \bigg\} \\
    =& \frac{1}{f_a(q_{a,\tau})}\ 
    \left \{ 
    \int \frac{\partial}{\partial \epsilon} S(q_{a,\tau}|a,x;\epsilon)|_{\epsilon=0}\ p_X(x)\ \text{d}x \right \}
\end{align*}
The final expression is term (i). For completeness, we verify the last equality using the product-integral argument of \citet{westling2024inference}. For fixed \(t\in(0,q_{a,\tau}]\), the following identities hold for almost every \(x\) under the marginal distribution of \(X\).
\begin{align*}
    &\quad
    \left.\frac{\partial}{\partial \epsilon}
    S(t \mid a, x;\epsilon) \right|_{\epsilon = 0}
    =
    \left.\frac{\partial}{\partial \epsilon}
    \prod_{(0,t]} \{1 - \Lambda(\mathrm{d}u \mid a, x; \epsilon)\}
    \right|_{\epsilon = 0}
    \\
    &=
    - S(t \mid a, x)
    \int_{0}^{t}
    \frac{S(u- \mid a, x)}{S(u \mid a, x)}
    \left.\frac{\partial}{\partial \epsilon}
    \Lambda(\mathrm{d}u \mid a, x; \epsilon)
    \right|_{\epsilon = 0}
    \\
    &=
    - \int_{0}^{t}
    \frac{S(u- \mid a, x) S(t \mid a, x)}
    {S(u \mid a, x) R(u \mid a, x)}
    \int_{\delta} I(\delta = 1)
    \dot{\ell}_a(u,\delta \mid x)
    \mathbb{P}(\mathrm{d}u,\mathrm{d}\delta \mid A=a, X=x)
    \\
    &\qquad
    + \int_{0}^{t}
    \frac{S(u- \mid a, x) S(t \mid a, x)}
    {S(u \mid a, x) R(u \mid a, x)^2}
    \int_{\delta}\int_{y} I(y \geq u)
    \dot{\ell}_a(y,\delta \mid x)
    \\
    &\qquad\qquad\qquad\qquad\qquad\qquad\qquad\qquad\times
    \mathbb{P}(\mathrm{d}y,\mathrm{d}\delta \mid A=a, X=x)
    H_1(\mathrm{d}u \mid a, x)
    \\
    &=
    -\int_{\delta} \int_{y}
    \frac{S(y- \mid a, x) S(t \mid a, x)}
    {S(y \mid a, x) R(y \mid a, x)}
    I(y \leq t,\delta = 1)
    \dot{\ell}_a(y,\delta \mid x)
    \mathbb{P}(\mathrm{d}y,\mathrm{d}\delta \mid A=a, X=x)
    \\
    &\qquad
    + \int_{u} \int_{\delta} \int_{y}
    \frac{S(u- \mid a, x) S(t \mid a, x)}
    {S(u \mid a, x) R(u \mid a, x)^2}
    I(u \leq t, u \leq y)
    \dot{\ell}_a(y,\delta \mid x)
    \\
    &\qquad\qquad\qquad\qquad\qquad\qquad\qquad\qquad\times
    \mathbb{P}(\mathrm{d}y,\mathrm{d}\delta \mid A=a, X=x)
    H_1(\mathrm{d}u \mid a, x)
    \\
    &=
    -\int_{\delta} \int_{y}
    \frac{S(y- \mid a, x) S(t \mid a, x)}
    {S(y \mid a, x) R(y \mid a, x)}
    I(y \leq t,\delta = 1)
    \dot{\ell}_a(y,\delta \mid x)
    \mathbb{P}(\mathrm{d}y,\mathrm{d}\delta \mid A=a, X=x)
    \\
    &\qquad
    + \int_{\delta} \int_{y}
    S(t \mid a, x)
    \int_{0}^{t \land y}
    \frac{S(u- \mid a, x) H_1(\mathrm{d}u \mid a, x)}
    {S(u \mid a, x) R(u \mid a, x)^2}
    \dot{\ell}_a(y,\delta \mid x)
    \mathbb{P}(\mathrm{d}y,\mathrm{d}\delta \mid A=a, X=x)
    \\
    &=
    \int_{\delta} \int_{y}
    S(t \mid a, x)
    \left\{
    \int_{0}^{t \land y}
    \frac{\Lambda(\mathrm{d}u \mid a, x)}
    {S(u \mid a, x) G(u \mid a, x)}
    \right.
    \\
    &\qquad\qquad\left.
    - \frac{I(y \leq t,\delta = 1)}
    {S(y \mid a, x) G(y \mid a, x)}
    \right\}
    \dot{\ell}_a(y,\delta \mid x)
    \mathbb{P}(\mathrm{d}y,\mathrm{d}\delta \mid A=a, X=x)
    \\
    &=
    \mathbb E\Bigg[
    S(t\mid a,x)
    \Bigg\{
    \int_{0}^{t \land Y}
    \frac{\Lambda(\mathrm{d}u\mid a,x)}
    {S(u\mid a,x)G(u\mid a,x)}
    \\
    &\qquad\qquad
    - \frac{I(Y\le t,\Delta=1)}
    {S(Y\mid a,x)G(Y\mid a,x)}
    \Bigg\}
    \dot{\ell}_a(Y,\Delta\mid X)
    \Biggm| A=a,X=x
    \Bigg]
\end{align*}
The second equality follows from differentiation of the product integral \citep{gill1990survey}. The third equality uses the following identities.
$$\left.\frac{\partial}{\partial \epsilon} H_{1}(\text{d}u \mid a, x;\epsilon) \right|_{\epsilon = 0} = \int_{\delta} I(\delta = 1) \dot{\ell_a}(u,\delta \mid x) \mathbb{P}(\text{d}u,\text{d}\delta \mid a, x),$$
$$\left.\frac{\partial}{\partial \epsilon} R(u \mid a, x;\epsilon) \right|_{\epsilon = 0} = \int_{\delta}\int_{y} I(y \geq u) \dot{\ell_a}(y,\delta|x) \mathbb{P}(\text{d}y,\text{d}\delta \mid a, x),$$ 
and 
$$\left.\frac{\partial}{\partial \epsilon} \Lambda(\text{d}u \mid a, x;\epsilon) \right|_{\epsilon = 0} = \frac{\left.\frac{\partial}{\partial \epsilon} H_{1}(\text{d}u \mid a, x;\epsilon) \right|_{\epsilon = 0}}{R(u \mid a, x)}-\frac{\left.\frac{\partial}{\partial \epsilon} R(u \mid a, x;\epsilon) \right|_{\epsilon = 0}H_1(\text{d}u \mid a, x)}{R(u \mid a, x)^2}.$$ 
In the fourth equality, the integration variable in the event term is relabeled as \(y\). The fifth equality follows from Fubini's theorem, justified by the stated positivity and boundedness conditions and square integrability of the score. The sixth equality uses \(H_1(\mathrm du\mid a,x)/R(u\mid a,x)=\Lambda(\mathrm du\mid a,x)\) and \(R(u\mid a,x)=S(u-\mid a,x)G(u\mid a,x)\). Integrating this conditional identity with respect to the marginal distribution of \(X\) and using the definition of \(\pi(a\mid X)\) yields
\begin{align*}
    \int &\left.\frac{\partial}{\partial \epsilon}S(t \mid a, x;\epsilon) \right|_{\epsilon = 0} p_X(x)\ \text{d}x \\
    = 
    &\mathbb{E}\Bigg[S(t \mid a, X) \frac{I(A=a)}{\pi(a\mid X)} \Big\{\int_{0}^{t \land Y} \frac{\Lambda(\text{d}u \mid a, X)}{S(u \mid a, X) G(u \mid a, X)} \\
    & \qquad \qquad \qquad \qquad \qquad\qquad - \frac{I(Y \leq t,\Delta = 1)}{S(Y \mid a, X) G(Y \mid a, X)}\Big\}  \dot{\ell_a}(Y,\Delta \mid X) \Bigg]
\end{align*}
Taking \(t=q_{a,\tau}\) and dividing by \(f_a(q_{a,\tau})\) proves the claimed equality for (b)(c).

(b)(d):
\begin{align*}
    E\Bigg\{
    \frac{1}{f_a(q_{a,\tau})}
    S(q_{a,\tau}|a, X) \frac{I(A=a)}{\pi(a\mid X)} &\{
    \int_0^{q_{a,\tau} \land Y} \frac{\Lambda(\text{d}u|a,X)}{S(u|a,X) G(u|a,X)} - \frac{I(Y \leq q_{a,\tau},\Delta=1)}{S(Y|a,X)G(Y|a,X)}
    \} \\
    &\times \left[\frac{A-\pi(X)}{\pi(X)(1-\pi(X))}\dot{\pi}(X)\right]
    \Bigg\}
\end{align*}

(b)(e):
\begin{align*}
     E\Bigg\{
    \frac{1}{f_a(q_{a,\tau})}
    S(q_{a,\tau}|a, X) \frac{I(A=a)}{\pi(a\mid X)}
    \Big\{
    \int_0^{q_{a,\tau} \land Y} &\frac{\Lambda(\text{d}u|a,X)}{S(u|a,X) G(u|a,X)} \\ 
    &- \frac{I(Y \leq q_{a,\tau},\Delta=1)}{S(Y|a,X)G(Y|a,X)}
    \Big\} \dot{\ell}_X(X)
    \Bigg\}
\end{align*}
For the following calculation, write \(q=q_{a,\tau}\). For almost every \(x\) under the marginal distribution of \(X\), Tonelli's theorem and the identity \(H_1(\mathrm du\mid a,x)=R(u\mid a,x)\Lambda(\mathrm du\mid a,x)\) give
\begin{align*}
&\mathbb E\left[
\left.
\int_{(0,q\wedge Y]}
\frac{\Lambda(\mathrm du\mid a,x)}
{S(u\mid a,x)G(u\mid a,x)}
\right| A=a,X=x
\right]=
\int_{(0,q]}
\frac{R(u\mid a,x)\Lambda(\mathrm du\mid a,x)}
{S(u\mid a,x)G(u\mid a,x)}\\
=&
\int_{(0,q]}
\frac{H_1(\mathrm du\mid a,x)}
{S(u\mid a,x)G(u\mid a,x)}
=
\mathbb E\left[
\left.
\frac{I(Y\le q,\Delta=1)}
{S(Y\mid a,x)G(Y\mid a,x)}
\right| A=a,X=x
\right].
\end{align*}
These expectations are finite under the positivity and boundedness conditions of Theorem~\ref{Thm:EIF}. The calculation uses the observed-data definitions and remains valid in the presence of jumps. Consequently,
\begin{equation}
\mathbb E\left[
\left.
\int_{(0,q_{a,\tau}\wedge Y]}
\frac{\Lambda(\mathrm du\mid a,X)}
{S(u\mid a,X)G(u\mid a,X)}
-
\frac{I(Y\le q_{a,\tau},\Delta=1)}
{S(Y\mid a,X)G(Y\mid a,X)}
\right| X,A=a
\right]=0.
\label{eq:W2024}
\end{equation}

Let \(B(O)\) denote term (b). Since \(B(O)=0\) when \(A\ne a\), \eqref{eq:W2024} implies $\mathbb E\{B(O)\mid A,X\}=0.$ Both (d) and (e) are measurable functions of \((A,X)\). Therefore, the expectations in (b)(d) and (b)(e) are both zero by the law of iterated expectations.

We have verified \eqref{ee:verify}. It remains to show that \(\psi_{a,\tau}\) belongs to the tangent space \(\mathcal H\). For \(j=0,1\), define
\begin{align*}
    h_j(Y,\Delta,X)
    =
    -I(j=a)\frac{S(q_{a,\tau}\mid a,X)}
    {f_a(q_{a,\tau})\pi(a\mid X)}
    \Big[&
    \frac{I(Y\le q_{a,\tau},\Delta=1)}
    {S(Y\mid a,X)G(Y\mid a,X)}
    \\ 
    \qquad &-
    \int_0^{q_{a,\tau}\wedge Y}
    \frac{\Lambda(\mathrm du\mid a,X)}
    {S(u\mid a,X)G(u\mid a,X)}
    \Big],
\end{align*}
and let \(b(X)=0\) and
\[
h_X(X)
=
\frac{S(q_{a,\tau}\mid a,X)-1+\tau}
{f_a(q_{a,\tau})}.
\]
Then
\[
\psi_{a,\tau}(O)
=
A\,h_1(Y,\Delta,X)
+
(1-A)\,h_0(Y,\Delta,X)
+
h_X(X).
\]

The identifying equation gives \(\mathbb E\{h_X(X)\}=0\). For \(j\ne a\), \(h_j\equiv0\), whereas \eqref{eq:W2024} implies
\[
\mathbb E\{h_a(Y,\Delta,X)\mid X,A=a\}=0.
\]
The positivity and boundedness conditions in Theorem~\ref{Thm:EIF}, together with \(0<f_a(q_{a,\tau})<\infty\), ensure that \(h_0,h_1\), and \(h_X\) are bounded and hence square-integrable. Consequently, \(\psi_{a,\tau}\in L_0^2(\mathbb P)\), and the above decomposition shows that \(\psi_{a,\tau}\in\mathcal H\). Together with \eqref{ee:verify}, this establishes that \(\psi_{a,\tau}\) is the efficient influence function.

\end{proof}

\subsection{Auxiliary lemmas}
\label{app:auxiliary}

Before proving Theorems \ref{Thm:consistency} and \ref{Thm:asymp}, we introduce several supporting lemmas.

\begin{lemma}\label{lem:qte-DR}
For any nuisance value $\eta=(S,G,\pi,\Lambda)$ and $q\in\mathcal Q$, $\mathbb P\{\phi_{a,\tau}(O;q,\eta)\} - \mathbb P\{\phi_{a,\tau}(O;q,\eta^*)\}$ equals
\begin{align*}
\mathbb P\left[ S(q\mid a,X) \int_0^q \frac{S^*(u-\mid a,X)}{S(u\mid a,X)} \left\{ \frac{\pi^*(a\mid X)G^*(u\mid a,X)}
{\pi(a\mid X)G(u\mid a,X)} -1 \right\} (\Lambda-\Lambda^*)(\text{d}u\mid a,X) \right].
\end{align*}
Consequently, if either $S(\cdot\mid a,X)=S^*(\cdot\mid a,X)$ on $[0,q]$, or both $G(\cdot\mid a,X)=G^*(\cdot\mid a,X)$ on $[0,q]$ and $\pi(a\mid X)=\pi^*(a\mid X)$, then $\mathbb P\{\phi_{a,\tau}(O;q,\eta)\}=\mathbb P\{\phi_{a,\tau}(O;q,\eta^*)\}.$ In particular, under the double-robust limit condition (A4), $\mathbb P\{\phi_{a,\tau}(O;q,\eta_\infty)\}=\mathbb P\{\phi_{a,\tau}(O;q,\eta^*)\},\ q\in\mathcal Q.$
\end{lemma}

\begin{proof}
For notational simplicity, let
\begin{align*}
B_{a}(O;q,\eta) := \frac{I(Y\le q,\Delta=1)} {S(Y\mid a,X)G(Y\mid a,X)} - \int_0^{q\wedge Y} \frac{\Lambda(\mathrm{d}u\mid a,X)} {S(u\mid a,X)G(u\mid a,X)}.
\end{align*}
Then
\begin{align*}
\phi_{a,\tau}(O;q,\eta) = S(q\mid a,X)\left[ 1-\frac{I(A=a)}{\pi(a\mid X)}B_{a}(O;q,\eta)\right]-(1-\tau).
\end{align*}

We first compute the conditional expectation of $B_{a}(O;q,\eta)$ given $A=a$ and $X=x$. Under the true data-generating distribution, we have $$\mathbb P(Y \in \text{d}u,\Delta=1\mid A=a,X=x) = S^*(u-\mid a,x)G^*(u\mid a,x)\Lambda^*(\text{d}u\mid a,x)$$ and $$\mathbb P(Y\ge u\mid A=a,X=x) = S^*(u-\mid a,x)G^*(u\mid a,x).$$ 
Therefore
\begin{align*}
&\mathbb E\{B_{a}(O;q,\eta)\mid A=a,X=x\} \\
&= \int_0^q \frac{S^*(u-\mid a,x)G^*(u\mid a,x)}{S(u\mid a,x)G(u\mid a,x)} \Lambda^*(\text{d}u\mid a,x) - \int_0^q \frac{S^*(u-\mid a,x)G^*(u\mid a,x)}{S(u\mid a,x)G(u\mid a,x)} \Lambda(\text{d}u\mid a,x)\\
&= -\int_0^q \frac{S^*(u-\mid a,x)G^*(u\mid a,x)}{S(u\mid a,x)G(u\mid a,x)}(\Lambda-\Lambda^*)(\text{d}u\mid a,x)
\end{align*}
It follows that
\begin{align*}
&\mathbb P\{\phi_{a,\tau}(O;q,\eta)\}-\mathbb P\{\phi_{a,\tau}(O;q,\eta^*)\} \\
&= \mathbb E\left[ S(q\mid a,X) - S^*(q\mid a,X) - S(q\mid a,X) \frac{\pi^*(a\mid X)}{\pi(a\mid X)} \mathbb E\{B_{a}(O;q,\eta)\mid A=a,X\} \right]\\
&= \mathbb E\Big[ S(q\mid a,X) - S^*(q\mid a,X) + S(q\mid a,X) \frac{\pi^*(a\mid X)}{\pi(a\mid X)} \\
&\qquad \qquad \qquad \qquad \int_0^q \frac{S^*(u-\mid a,X)G^*(u\mid a,X)}{S(u\mid a,X)G(u\mid a,X)}(\Lambda-\Lambda^*)(\text{d}u\mid a,X) \Big].
\end{align*}
By the Duhamel equation for product integrals \citep[Theorem~6]{gill1990survey}, we have
\begin{align*}
    S(q\mid a,x)-S^*(q\mid a,x) = - S(q\mid a,x)\int_0^q \frac{S^*(u-\mid a,x)}{S(u\mid a,x)}(\Lambda-\Lambda^*)(\text{d}u\mid a,x).
\end{align*}
Combining the last two displays yields
\begin{align*}
&\mathbb P\{\phi_{a,\tau}(O;q,\eta)\}-\mathbb P\{\phi_{a,\tau}(O;q,\eta^*)\}\\
&= \mathbb E\left[ S(q\mid a,X) \int_0^q \frac{S^*(u-\mid a,X)}{S(u\mid a,X)}\left\{ \frac{\pi^*(a\mid X)G^*(u\mid a,X)}{\pi(a\mid X)G(u\mid a,X)}-1 \right\}(\Lambda-\Lambda^*)(\text{d}u\mid a,X)\right].
\end{align*}
The double-robust conclusion follows immediately. If $S(\cdot\mid a,X)=S^*(\cdot\mid a,X)$ on $[0,q]$, then $\Lambda=\Lambda^*$ on $[0,q]$, so the integrator $(\Lambda-\Lambda^*)$ is zero. If $G(\cdot\mid a,X)=G^*(\cdot\mid a,X)$ on $[0,q]$ and $\pi(a\mid X)=\pi^*(a\mid X)$, then the multiplicative factor in braces is zero. In either case, \[ \mathbb P\{\phi_{a,\tau}(O;q,\eta)\} = \mathbb P\{\phi_{a,\tau}(O;q,\eta^*)\}. \] Taking $\eta=\eta_\infty$ gives the final statement.

\end{proof}

\begin{lemma}\label{lem:nuisbound}
    Under Condition (A3), there exists a constant \(C<\infty\), depending only on the positivity constant, such that the following bound holds simultaneously for all folds with probability tending to one.
    \begin{align*}
    \left\{ \mathbb P \left[ \sup_{q\in\mathcal Q} \left| \phi_{a,\tau}(O;q,\widehat\eta_{n,k})-\phi_{a,\tau}(O;q,\eta_\infty) \right|^2 \right] \right\}^{1/2} \le C \left( A_{1,n,k,a} + A_{2,n,k,a} + A_{3,n,k,a} \right),
    \end{align*}
    where
    \begin{align*}
    A_{1,n,k,a}^2 &:= \mathbb P\left[ \left\{ \sup_{q\in\mathcal Q} \sup_{u\in[0,q]} \sup_{v\in[0,u]} \bigg| \frac{\widehat S_{n,k}(u\mid a,X)} {\widehat S_{n,k}(v\mid a,X)} - \frac{S_\infty(u\mid a,X)} {S_\infty(v\mid a,X)} \bigg| \right\}^2 \right], \\ 
    A_{2,n,k,a}^2 &:= \mathbb P\left[ \left\{ \frac{1}{\widehat\pi_{n,k}(a\mid X)} - \frac{1}{\pi_\infty(a\mid X)} \right\}^2 \right], \\ 
    A_{3,n,k,a}^2 &:= \mathbb P\left[ \left\{ \sup_{u\in[0,\bar q]} \bigg| \frac{1}{\widehat G_{n,k}(u\mid a,X)} - \frac{1}{G_\infty(u\mid a,X)} \bigg| \right\}^2 \right],
    \end{align*}
    where $\bar q:=\sup\mathcal Q$.
    \end{lemma}
\begin{proof}
We decompose $\phi_{a,\tau}(O;q,\widehat\eta_{n,k})-\phi_{a,\tau}(O;q,\eta_\infty) = \sum_{j=1}^6 U_{j,n,k,a,q}(O)$, where, for $O=(X,A,Y,\Delta)$,
\begin{align*}
U_{1,n,k,a,q}(O) &:= \widehat S_{n,k}(q\mid a,X)-S_\infty(q\mid a,X), \\
U_{2,n,k,a,q}(O) &:= -I(A=a) \left\{ \frac{1}{\widehat\pi_{n,k}(a\mid X)} - \frac{1}{\pi_\infty(a\mid X)} \right\} \bigg[ \frac{I(Y\le q,\Delta=1)S_\infty(q\mid a,X)}{S_\infty(Y\mid a,X)G_\infty(Y\mid a,X)} \\ 
& \qquad \qquad - \int_0^{q\wedge Y} \frac{S_\infty(q\mid a,X)}{S_\infty(u\mid a,X)G_\infty(u\mid a,X)} \Lambda_\infty(\text{d}u\mid a,X) \bigg], \\
U_{3,n,k,a,q}(O) &:= -\frac{I(A=a,Y\le q,\Delta=1)}{\widehat\pi_{n,k}(a\mid X)G_\infty(Y\mid a,X)} \left[ \frac{\widehat S_{n,k}(q\mid a,X)}{\widehat S_{n,k}(Y\mid a,X)} - \frac{S_\infty(q\mid a,X)}{S_\infty(Y\mid a,X)} \right], \\
U_{4,n,k,a,q}(O) &:= -\frac{I(A=a,Y\le q,\Delta=1)\widehat S_{n,k}(q\mid a,X)}{\widehat\pi_{n,k}(a\mid X)\widehat S_{n,k}(Y\mid a,X)} \left[ \frac{1}{\widehat G_{n,k}(Y\mid a,X)} - \frac{1}{G_\infty(Y\mid a,X)} \right], \\
U_{5,n,k,a,q}(O) &:= \frac{I(A=a)}{\widehat\pi_{n,k}(a\mid X)} \int_0^{q\wedge Y} \left[ \frac{1}{\widehat G_{n,k}(u\mid a,X)} - \frac{1}{G_\infty(u\mid a,X)} \right] \frac{S_\infty(q\mid a,X)}{S_\infty(u\mid a,X)} \Lambda_\infty(\text{d}u\mid a,X), \\
U_{6,n,k,a,q}(O) &:= \frac{I(A=a)}{\widehat\pi_{n,k}(a\mid X)} \int_0^{q\wedge Y} \frac{1}{\widehat G_{n,k}(u\mid a,X)} \\ & \qquad \qquad \qquad \times \left[ \frac{\widehat S_{n,k}(q\mid a,X)}{\widehat S_{n,k}(u\mid a,X)} \widehat\Lambda_{n,k}(\text{d}u\mid a,X) - \frac{S_\infty(q\mid a,X)}{S_\infty(u\mid a,X)} \Lambda_\infty(\text{d}u\mid a,X) \right].
\end{align*}

we have $\sup_{q\in\mathcal Q} \left| \phi_{a,\tau}(O;q,\widehat\eta_{n,k})-\phi_{a,\tau}(O;q,\eta_\infty) \right| \le \sum_{j=1}^6 \sup_{q\in\mathcal Q} |U_{j,n,k,a,q}|$. Hence, by the triangle inequality in $L_2(\mathbb P)$,
\begin{align*}
\left\{ \mathbb P \Big[ \sup_{q\in\mathcal Q} \left| \phi_{a,\tau}(O;q,\widehat\eta_{n,k})-\phi_{a,\tau}(O;q,\eta_\infty) \right|^2 \Big] \right\}^{1/2}
&\le \sum_{j=1}^6 \left\{ \mathbb P \Big[ \sup_{q\in\mathcal Q} |U_{j,n,k,a,q}|^2 \Big] \right\}^{1/2}.
\end{align*}
We bound the six terms separately. 

First, since $\widehat S_{n,k}(0\mid a,X)=S_\infty(0\mid a,X)=1$,
\begin{align*}
\left\{ \mathbb P \Big[ \sup_{q\in\mathcal Q} |U_{1,n,k,a,q}|^2 \Big] \right\}^{1/2}
&= \left\{ \mathbb P \Big[ \sup_{q\in\mathcal Q} | \widehat S_{n,k}(q\mid a,X)-S_\infty(q\mid a,X) |^2 \Big] \right\}^{1/2} \\
&= \left\{ \mathbb P \left[ \sup_{q\in\mathcal Q} \left| \frac{\widehat S_{n,k}(q\mid a,X)}{\widehat S_{n,k}(0\mid a,X)} - \frac{S_\infty(q\mid a,X)}{S_\infty(0\mid a,X)} \right|^2 \right] \right\}^{1/2} \le A_{1,n,k,a}.
\end{align*}

For $U_2$, by positivity and the backwards equation,
the term in square brackets multiplying $\{\widehat\pi_{n,k}(a\mid X)\}^{-1} - \{\pi_\infty(a\mid X)\}^{-1}$
is uniformly bounded over $q\in\mathcal Q$. Therefore,
\begin{align*}
\left\{ \mathbb P \left[ \sup_{q\in\mathcal Q} |U_{2,n,k,a,q}|^2 \right] \right\}^{1/2} \le C A_{2,n,k,a}.
\end{align*}

For $U_3$, positivity gives
\begin{align*}
\left\{ \mathbb P \left[ \sup_{q\in\mathcal Q} |U_{3,n,k,a,q}|^2 \right] \right\}^{1/2}
&\le C \left\{ \mathbb P \left[ \sup_{q\in\mathcal Q} \sup_{u\in[0,q]} \left| \frac{\widehat S_{n,k}(q\mid a,X)}{\widehat S_{n,k}(u\mid a,X)} - \frac{S_\infty(q\mid a,X)}{S_\infty(u\mid a,X)} \right|^2 \right] \right\}^{1/2} \le C A_{1,n,k,a}.
\end{align*}

For $U_4$, using positivity,
\begin{align*}
\left\{ \mathbb P \left[ \sup_{q\in\mathcal Q} |U_{4,n,k,a,q}|^2 \right] \right\}^{1/2}
&\le C \left\{ \mathbb P \left[ \sup_{u\in[0,\bar q]} \left| \frac{1}{\widehat G_{n,k}(u\mid a,X)} - \frac{1}{G_\infty(u\mid a,X)} \right|^2 \right] \right\}^{1/2} = C A_{3,n,k,a}.
\end{align*}

Similarly, for $U_5$, by positivity and the backward equation,
\begin{align*}
\left\{ \mathbb P \left[ \sup_{q\in\mathcal Q} |U_{5,n,k,a,q}|^2 \right] \right\}^{1/2} \le C A_{3,n,k,a}.
\end{align*}

Finally, for $U_6$, define $B_{n,k,q}(u\mid a,X) := \widehat S_{n,k}(q\mid a,X) / \widehat S_{n,k}(u\mid a,X)$ , $B_{\infty,q}(u\mid a,X) := S_\infty(q\mid a,X)/ S_\infty(u\mid a,X)$. By the backward equation, $B_{n,k,q}(\text{d}u\mid a,X) = B_{n,k,q}(u\mid a,X)\widehat\Lambda_{n,k}(\text{d}u\mid a,X)$ and $B_{\infty,q}(\text{d}u\mid a,X) = B_{\infty,q}(u\mid a,X)\Lambda_\infty(\text{d}u\mid a,X)$. Thus, using integration by parts and positivity,
\begin{align*}
\sup_{q\in\mathcal Q}|U_{6,n,k,a,q}| \le C \sup_{q\in\mathcal Q} \sup_{u\in[0,q]} \left| B_{n,k,q}(u\mid a,X)-B_{\infty,q}(u\mid a,X) \right|.
\end{align*}
Therefore,
\begin{align*}
\left\{ \mathbb P \left[ \sup_{q\in\mathcal Q} |U_{6,n,k,a,q}|^2 \right] \right\}^{1/2}
&\le C \left\{ \mathbb P \left[ \sup_{q\in\mathcal Q} \sup_{u\in[0,q]} \left| \frac{\widehat S_{n,k}(q\mid a,X)}{\widehat S_{n,k}(u\mid a,X)} - \frac{S_\infty(q\mid a,X)}{S_\infty(u\mid a,X)} \right|^2 \right] \right\}^{1/2} \le C A_{1,n,k,a}.
\end{align*}

Combining the six bounds yields
\begin{align*}
\left\{ \mathbb P \left[ \sup_{q\in\mathcal Q} \left| \phi_{a,\tau}(\cdot;q,\widehat\eta_{n,k})-\phi_{a,\tau}(\cdot;q,\eta_\infty) \right|^2 \right] \right\}^{1/2}
&\le C \left( A_{1,n,k,a} + A_{2,n,k,a} + A_{3,n,k,a} \right).
\end{align*}

\end{proof}

\begin{lemma}\label{lem:qte-donsker}
Fix $a\in\{0,1\}$ and $\tau \in \mathcal{T}_a$, and let $\eta_\infty=(S_\infty,G_\infty,\pi_\infty,\Lambda_\infty)$.
Assume that $q \mapsto S_\infty(q\mid a,x)$ is non-increasing for all $x$, and there exists $c>0$ such that, for $\mathbb P$-almost every $x$, $\pi_\infty(a\mid x)\ge c$, \ $\inf_{u\in[0,\bar q]} G_\infty(u\mid a,x)\ge c$, where $\bar q:=\sup\mathcal Q$. Define the class
$\mathcal F_{\infty,a,\tau} := \left\{ O \mapsto \phi_{a,\tau}(O;q,\eta_\infty) : q\in\mathcal Q \right\}$. Then $\mathcal F_{\infty,a,\tau}$ is uniformly bounded and satisfies a
polynomial entropy bound. In particular, it is $\mathbb P$-Donsker, and $\sup_{q\in\mathcal Q} \left| (\mathbb P_n - \mathbb P)\phi_{a,\tau}(O;q,\eta_\infty) \right| = O_p(n^{-1/2})$.
\end{lemma}

\begin{proof}
For each $q\in\mathcal Q$, write
\begin{align*}
\phi_{a,\tau}(O;q,\eta_\infty)=f_{1,q}(O)-f_{2,q}(O)+f_{3,q}(O)-(1-\tau),
\end{align*}
where
\begin{align*}
f_{1,q}(O) &:= S_\infty(q\mid a,X), \\
f_{2,q}(O) &:= \frac{I(A=a,Y\le q,\Delta=1) S_\infty(q\mid a,X)}{\pi_\infty(a\mid X)S_\infty(Y\mid a,X)G_\infty(Y\mid a,X)}, \\
f_{3,q}(O) &:= \frac{I(A=a)}{\pi_\infty(a\mid X)} \int_0^{q\wedge Y} \frac{S_\infty(q\mid a,X)}{S_\infty(u\mid a,X)G_\infty(u\mid a,X)} \Lambda_\infty(\text{d}u\mid a,X), 
\end{align*}
Define $\mathcal F_j = \{f_{j,q}:q\in\mathcal Q\}, \ j=1,2,3.$ Since the constant $1-\tau$ does not depend on $q$, it does not affect the covering numbers or the Donsker property. By positivity, monotonicity of $S_\infty$, and the backward equation for product integrals, the three classes above are uniformly bounded. Hence, $\mathcal F_{\infty,a,\tau}$ admits a finite constant envelope $F$.

First, since $q\mapsto S_\infty(q\mid a,x)$ is monotone and bounded, Lemma~4 of \citet{westling2024inference} implies \[ \sup_Q N\left( \varepsilon\|F\|_{Q,2}, \mathcal F_1, L_2(Q) \right) \lesssim \varepsilon^{-2}, \] where the supremum is taken over finitely supported probability measures $Q$.

Next, consider $\mathcal F_2$. Define
\[
r_q(O) := I(Y\le q) \frac{S_\infty(q\mid a,X)} {S_\infty(Y\mid a,X)}.
\]
For $Y\le q$, monotonicity of $S_\infty$ implies
$0\le S_\infty(q\mid a,X)/S_\infty(Y\mid a,X)\le1$.
Moreover,
\[
r_q(O) = I(Y\le q) - I(Y\le q) \left\{ 1- \frac{S_\infty(q\mid a,X)} {S_\infty(Y\mid a,X)} \right\}.
\]
For each $O$, both terms on the right-hand side are bounded and non-decreasing functions of $q$. Thus, the class $\{r_q:q\in\mathcal Q\}$ is contained in the difference of two bounded monotone classes. Since $f_{2,q}(O) = r_q(O) \times \{I(A=a,\Delta=1, Y\leq \bar{q})/\pi_\infty(a\mid X)G_\infty(Y\mid a,X)\},$ and the second factor is a bounded singleton class by positivity, standard entropy bounds for sums and products of classes yield
\[
\sup_Q N\left( \varepsilon\|F\|_{Q,2}, \mathcal F_2, L_2(Q) \right) \lesssim \varepsilon^{-4}.
\]

Finally, consider $\mathcal F_3$. For fixed $\eta_\infty$, define
\[
m_q(O,u) := I(u\le q\wedge Y) \frac{ S_\infty(q\mid a,X) }{ S_\infty(u\mid a,X) G_\infty(u\mid a,X) }, \  q\in\mathcal Q,
\]
and let $\mathcal M := \{m_q:q\in\mathcal Q\}.$ Then
\[
f_{3,q}(O) = \frac{I(A=a)}{\pi_\infty(a\mid X)} \int m_q(O,u)\, \Lambda_\infty(\mathrm{d}u\mid a,X),
\]
where the hazard measure $\Lambda_\infty(\mathrm{d}u\mid a,X)$ does not depend on the class index $q$. The dependence on $q$ therefore enters through the
threshold $I(u\le q)$ and the survival ratio $S_\infty(q\mid a,X)/S_\infty(u\mid a,X)$. On the set $u\le q$, monotonicity of $S_\infty$ implies that this ratio is bounded by one, while positivity uniformly bounds $1/G_\infty(u\mid a,X)$. Thus, $\mathcal M$ is generated by bounded threshold and monotone classes. Using the standard entropy bounds for products and integrals of such classes, together with positivity, gives
\[
\sup_Q N\left( \varepsilon\|F\|_{Q,2}, \mathcal F_3, L_2(Q) \right) \lesssim \varepsilon^{-4}.
\]

Since $\mathcal F_{\infty,a,\tau} \subset \mathcal F_1-\mathcal F_2+\mathcal F_3-(1-\tau),$ Lemma 5.1 of \citet{van2006estimating} (see also Theorem 2.10.20 in \citet{van1996weak}) implies
\[
\sup_Q N\left( \varepsilon\|F\|_{Q,2}, \mathcal F_{\infty,a,\tau}, L_2(Q) \right) \lesssim \varepsilon^{-10}.
\]
Moreover, the constant envelope $F$ and the constants implicit in the preceding entropy bounds can be chosen uniformly over nuisance collections satisfying the same monotonicity, product-integral, and positivity conditions. They depend only on the common positivity lower bound $c$ and the fixed search interval $\mathcal Q$, rather than on the particular nuisance functions. Consequently, on the event in condition (A3), the same entropy bound applies conditionally and uniformly over $k$ to the fold-specific classes $\{\phi_{a,\tau}(\cdot;q,\widehat\eta_{n,k}):q\in\mathcal Q\}$.
The resulting uniform entropy integral is finite. Therefore, $\mathcal F_{\infty,a,\tau}$ is $\mathbb P$-Donsker, and hence
\[
\sup_{q\in\mathcal Q} \left| (\mathbb P_n-\mathbb P) \phi_{a,\tau}(O;q,\eta_\infty) \right| = O_p(n^{-1/2}).
\]

\end{proof}

Let \(n_k=|\mathcal O_{n,k}|\), let \(\mathbb P_n^k\) denote the empirical measure over the validation fold \(\mathcal O_{n,k}\), and define \(\mathbb G_n^k=\sqrt{n_k}(\mathbb P_n^k-\mathbb P)\).

\begin{lemma} \label{lem:qte-emp}
Suppose the nuisance convergence condition (A2) and positivity (A3) hold, and let $K$ be fixed. Then
\begin{align*}
\frac{1}{K} \sum_{k=1}^K \frac{K n_k^{1/2}}{n} \sup_{q\in\mathcal Q} \left| \mathbb G_n^k \left\{ \phi_{a,\tau}(\cdot;q,\widehat\eta_{n,k}) - \phi_{a,\tau}(\cdot;q,\eta_\infty) \right\} \right| = o_p(n^{-1/2}).
\end{align*}
In particular,
\begin{align*}
\sup_{q\in\mathcal Q} \left| \frac{1}{K} \sum_{k=1}^K \frac{K n_k^{1/2}}{n} \mathbb G_n^k \left\{ \phi_{a,\tau}(\cdot;q,\widehat\eta_{n,k}) - \phi_{a,\tau}(\cdot;q,\eta_\infty) \right\} \right| = o_p(n^{-1/2}).
\end{align*}
\end{lemma}

\begin{proof}
Since \(n_k\le n\) and \(K\) is fixed,
\[
    \frac{K\sqrt{n_k}}{n}
    \le \frac{K}{\sqrt n}
    = O(n^{-1/2}),
    \qquad k=1,\ldots,K.
\] 
Hence, by the triangle inequality and the definition of the supremum,
\begin{align*}
& \sup_{q\in\mathcal Q} \left| \frac{1}{K} \sum_{k=1}^K \frac{K n_k^{1/2}}{n} \mathbb G_n^k \left\{ \phi_{a,\tau}(\cdot;q,\widehat\eta_{n,k}) - \phi_{a,\tau}(\cdot;q,\eta_\infty) \right\} \right| \\ 
&\qquad\le O(n^{-1/2}) \cdot \frac{1}{K} \sum_{k=1}^K \sup_{q\in\mathcal Q} \left| \mathbb G_n^k \left\{ \phi_{a,\tau}(\cdot;q,\widehat\eta_{n,k}) - \phi_{a,\tau}(\cdot;q,\eta_\infty) \right\} \right|.
\end{align*}
Thus, it suffices to show that
\begin{align}
\frac{1}{K} \sum_{k=1}^K \sup_{q\in\mathcal Q} \left| \mathbb G_n^k \left\{ \phi_{a,\tau}(\cdot;q,\widehat\eta_{n,k}) - \phi_{a,\tau}(\cdot;q,\eta_\infty) \right\} \right| = o_p(1).
\label{eq:emp-remainder}
\end{align}

Define the function class $\mathcal G_{n,k,a,\tau} := \{ \phi_{a,\tau}(\cdot;q,\widehat\eta_{n,k}) - \phi_{a,\tau}(\cdot;q,\eta_\infty) : q\in\mathcal Q \}.$ We use the law of iterated expectations
\begin{align*}
& \mathbb E\left[ \sup_{q\in\mathcal Q} \left| \mathbb G_n^k \left\{ \phi_{a,\tau}(\cdot;q,\widehat\eta_{n,k}) - \phi_{a,\tau}(\cdot;q,\eta_\infty) \right\} \right| \right] \\ &= \mathbb E\Bigg[ \mathbb E\Bigg\{ \sup_{q\in\mathcal Q} \left| \mathbb G_n^k \left\{ \phi_{a,\tau}(\cdot;q,\widehat\eta_{n,k}) - \phi_{a,\tau}(\cdot;q,\eta_\infty) \right\} \right| \;\Bigm|\; \mathcal O_{n,-k} \Bigg\} \Bigg].
\end{align*}
Conditioning on the training sample $\mathcal O_{n,-k}$, the nuisance estimators $\widehat\eta_{n,k}$ are fixed, and hence $\mathcal G_{n,k,a,\tau}$ is a fixed function class. By the same entropy argument as in Lemma~\ref{lem:qte-donsker}, together with the positivity condition, the conditional class $\left\{ \phi_{a,\tau}(\cdot;q,\widehat\eta_{n,k}) : q\in\mathcal Q \right\}$ satisfies a uniform polynomial entropy bound. Lemma~\ref{lem:qte-donsker} gives the corresponding bound for $\left\{ \phi_{a,\tau}(\cdot;q,\eta_\infty) : q\in\mathcal Q \right\}.$ Standard entropy bounds for differences of function classes therefore imply that $\mathcal G_{n,k,a,\tau}$ also satisfies a uniform polynomial entropy bound, conditionally on $\mathcal O_{n,-k}$.

Let $\overline{\mathcal G}_{n,k,a,\tau}(O) := \sup_{q\in\mathcal Q} \left| \phi_{a,\tau}(O;q,\widehat\eta_{n,k}) - \phi_{a,\tau}(O;q,\eta_\infty) \right|$ be an envelope for $\mathcal G_{n,k,a,\tau}$. On events with probability tending to one under condition (A3), the preceding entropy argument yields constants $B<\infty$, $C_0\ge e$, and $v<\infty$, independent of $n$ and $k$, such that $\overline{\mathcal G}_{n,k,a,\tau}\le B$ and
\[
\sup_Q N\left( \varepsilon B,\mathcal G_{n,k,a,\tau},L_2(Q) \right) \le (C_0/\varepsilon)^v, \qquad 0<\varepsilon\le1,
\]
where the supremum is taken over finitely supported probability measures $Q$. Define
\[
J_0(\delta) := \int_0^\delta \sqrt{1+v\log(C_0/u)}\,\mathrm du, \qquad 0\le\delta\le1.
\]
The function $J_0$ is increasing and concave, with $J_0(\delta)\to0$ as $\delta\downarrow0$. By the refined uniform-entropy maximal inequality \citep[equation (2.1)]{van2011local} and Jensen's inequality, there exists a constant $C$, independent of $n$ and $k$, such that
\begin{align*}
\mathbb E\left[ \sup_{g\in\mathcal G_{n,k,a,\tau}} |\mathbb G_n^k g| \;\Bigm|\;\mathcal O_{n,-k} \right]
&\le CB\,\mathbb E\left[ J_0\left( \frac{ \{\mathbb P_n^k\overline{\mathcal G}_{n,k,a,\tau}^{\,2}\}^{1/2} }{B} \right) \;\Bigm|\;\mathcal O_{n,-k} \right]\\ 
&\le CB\,J_0\left( \frac{ \{\mathbb P\overline{\mathcal G}_{n,k,a,\tau}^{\,2}\}^{1/2} }{B} \right).
\end{align*}
The second inequality uses the monotonicity and concavity of $J_0$ and the conditional independence of the validation observations from the training sample, which gives 
\[\mathbb E\left[ \mathbb P_n^k\overline{\mathcal G}_{n,k,a,\tau}^{\,2} \;\Bigm|\;\mathcal O_{n,-k} \right] = \mathbb P\overline{\mathcal G}_{n,k,a,\tau}^{\,2}.\]

By Lemma~\ref{lem:nuisbound},
\begin{align*}
\left\{ \mathbb P\left[ \sup_{q\in\mathcal Q} \left| \phi_{a,\tau}(O;q,\widehat\eta_{n,k}) - \phi_{a,\tau}(O;q,\eta_\infty) \right|^2 \right] \right\}^{1/2} \le C\left( A_{1,n,k,a} + A_{2,n,k,a} + A_{3,n,k,a} \right).
\end{align*}
By condition (A2) and the definitions in
Lemma~\ref{lem:nuisbound}, we have $\max_{1\le k\le K} A_{j,n,k,a} \overset{p}{\longrightarrow}0, \  j=1,2,3.$ Hence, $\max_{1\le k\le K} \mathbb E\left[ \sup_{g\in\mathcal G_{n,k,a,\tau}} |\mathbb G_n^k g| \;\big|\; \mathcal O_{n,-k} \right] \overset{p}{\longrightarrow}0.$ By the conditional Markov inequality, for each fixed $k$, $\sup_{g\in\mathcal G_{n,k,a,\tau}} \allowbreak |\mathbb G_n^k g| = o_p(1).$ Since $K$ is fixed and the convergence above is uniform in $k$,
\[
\frac{1}{K} \sum_{k=1}^K \sup_{q\in\mathcal Q} \left| \mathbb G_n^k \left\{ \phi_{a,\tau}(\cdot;q,\widehat\eta_{n,k}) - \phi_{a,\tau}(\cdot;q,\eta_\infty) \right\} \right| = o_p(1).
\]
which proves \eqref{eq:emp-remainder}.

Combining this result with $K n_k^{1/2} / n = O(n^{-1/2})$ uniformly in $k$ gives
\begin{align*}
\frac{1}{K} \sum_{k=1}^K \frac{K n_k^{1/2}}{n} \sup_{q\in\mathcal Q} \left| \mathbb G_n^k \left\{ \phi_{a,\tau}(\cdot;q,\widehat\eta_{n,k}) - \phi_{a,\tau}(\cdot;q,\eta_\infty) \right\} \right| = o_p(n^{-1/2}).
\end{align*}

The second conclusion follows from the triangle inequality displayed at the beginning of the proof and has the same $o_p(n^{-1/2})$ rate.

\end{proof}

\subsection{Proof of Theorem~\ref{Thm:consistency}}
\label{app:proof-consistency}

\begin{proof}
For notational convenience, we define
\begin{align*}
    M_{a,\tau}(q,\eta) := \mathbb P\{\phi_{a,\tau}(O;q,\eta)\}, \qquad M^{\mathrm{cf}}_{n,a,\tau}(q) := \frac{1}{n} \sum_{k=1}^K \sum_{O_i\in\mathcal O_{n,k}} \phi_{a,\tau}(O_i;q,\widehat\eta_{n,k}).
\end{align*}
Let $\varepsilon>0$ be arbitrary. Choose a sufficiently small $\delta>0$ such that $\delta\le\varepsilon$ and assumption~\ref{Ass:unique_quantile} holds for $\delta$. By assumption~\ref{Ass:unique_quantile} and the monotonicity of the distribution function of $T(a)$, 
\[ c_\delta := \inf_{\substack{q\in\mathcal Q\\ |q-q^*_{a,\tau}|>\delta}} \left| M_{a,\tau}(q,\eta^*) \right| >0. 
\]
Therefore, 
\begin{align*} 
    \mathbb P\left( |\widehat q_{a,\tau}-q^*_{a,\tau}|>\varepsilon \right) &\le \mathbb P\left( \left| M_{a,\tau}(\widehat q_{a,\tau},\eta^*) \right| \ge c_\delta \right). 
\end{align*}
Hence, it suffices to show that \( \left| M_{a,\tau}(\widehat q_{a,\tau},\eta^*) \right| =o_p(1). \) By the triangle inequality,
\begin{align}
\left| M_{a,\tau}(\widehat q_{a,\tau},\eta^*) \right| 
&\le \left| M_{a,\tau}(\widehat q_{a,\tau},\eta^*) - M_{a,\tau}(\widehat q_{a,\tau},\eta_\infty) \right| \label{eq:cons-t1} \\ 
&\quad+ \left| M_{a,\tau}(\widehat q_{a,\tau},\eta_\infty) - M^{\mathrm{cf}}_{n,a,\tau}(\widehat q_{a,\tau}) \right| \label{eq:cons-t2} \\ 
&\quad+ \left| M^{\mathrm{cf}}_{n,a,\tau}(\widehat q_{a,\tau}) \right|. \label{eq:cons-t3}
\end{align}
We control the three terms separately.

For \eqref{eq:cons-t1}, Lemma~\ref{lem:qte-DR} and condition (A4)
imply that $M_{a,\tau}(q,\eta_\infty)=M_{a,\tau}(q,\eta^*)$ for all $q\in\mathcal Q$. Therefore, $\left| M_{a,\tau}(\widehat q_{a,\tau},\eta^*) - M_{a,\tau}(\widehat q_{a,\tau},\eta_\infty) \right| =0.$

We next consider \eqref{eq:cons-t2}. 
For each $q\in\mathcal Q$,
\begin{align}
M^{\mathrm{cf}}_{n,a,\tau}(q)-&M_{a,\tau}(q,\eta_\infty) 
= \frac{1}{n} \sum_{k=1}^K \sum_{O_i\in\mathcal O_{n,k}} \phi_{a,\tau}(O_i;q,\widehat\eta_{n,k})- \mathbb P\{\phi_{a,\tau}(O;q,\eta_\infty)\} \nonumber \\
&=(\mathbb P_n-\mathbb P)\phi_{a,\tau}(O;q,\eta_\infty) + \frac{1}{K} \sum_{k=1}^{K} \frac{Kn_k}{n} \frac{1}{n_k} \sum_{O_i \in \mathcal{O}_{n,k}}\{\phi_{a,\tau}(O_i;q,\widehat\eta_{n,k})-\phi_{a,\tau}(O;q,\eta_\infty)\} \nonumber \\
&=(\mathbb P_n-\mathbb P)\phi_{a,\tau}(O;q,\eta_\infty) + \frac{1}{K} \sum_{k=1}^{K} \frac{Kn_k}{n} \mathbb{P}_n^k \{\phi_{a,\tau}(O;q,\widehat\eta_{n,k})-\phi_{a,\tau}(O;q,\eta_\infty)\} \nonumber \\
&=(\mathbb P_n-\mathbb P) \phi_{a,\tau}(O;q,\eta_\infty) + \frac{1}{K} \sum_{k=1}^K \frac{K n_k^{1/2}}{n} \mathbb G_n^k \left\{ \phi_{a,\tau}(O;q,\widehat\eta_{n,k}) - \phi_{a,\tau}(O;q,\eta_\infty) \right\} \nonumber\\
& \qquad \qquad + \frac{1}{K} \sum_{k=1}^K \frac{K n_k}{n} \mathbb P \left\{ \phi_{a,\tau}(O;q,\widehat\eta_{n,k}) - \phi_{a,\tau}(O;q,\eta_\infty) \right\}.  \label{eq:McfM}
\end{align}

We show that $\sup_{q\in\mathcal Q} \left| M^{\mathrm{cf}}_{n,a,\tau}(q) - M_{a,\tau}(q,\eta_\infty) \right| =o_p(1)$ by controlling the three terms in \eqref{eq:McfM} uniformly over $q\in\mathcal Q$. For the first term, Lemma~\ref{lem:qte-donsker} gives
\[
\sup_{q\in\mathcal Q} \left| (\mathbb P_n-\mathbb P) \phi_{a,\tau}(O;q,\eta_\infty) \right| = O_p(n^{-1/2}) = o_p(1).
\]
For the second term, Lemma~\ref{lem:qte-emp} gives
\begin{align*}
\sup_{q\in\mathcal Q} \left| \frac{1}{K} \sum_{k=1}^K \frac{K n_k^{1/2}}{n} \mathbb G_n^k \left\{ \phi_{a,\tau}(O;q,\widehat\eta_{n,k}) - \phi_{a,\tau}(O;q,\eta_\infty) \right\} \right| =o_p(1).
\end{align*}

For the third term, the triangle inequality gives
\begin{align*}
\sup_{q\in\mathcal Q} \left| \frac{1}{K} \sum_{k=1}^K \frac{K n_k}{n} \mathbb P \left\{ \phi_{a,\tau}(O;q,\widehat\eta_{n,k}) - \phi_{a,\tau}(O;q,\eta_\infty) \right\} \right| \\
\le \max_{1\le k\le K} \mathbb P \left[ \sup_{q\in\mathcal Q} \left| \phi_{a,\tau}(O;q,\widehat\eta_{n,k}) - \phi_{a,\tau}(O;q,\eta_\infty) \right| \right].
\end{align*}
By the Cauchy--Schwarz inequality,
\begin{align*}
\mathbb P \left[ \sup_{q\in\mathcal Q} \left| \phi_{a,\tau}(O;q,\widehat\eta_{n,k}) - \phi_{a,\tau}(O;q,\eta_\infty) \right| \right] \le \left\{ \mathbb P \left[ \sup_{q\in\mathcal Q} \left| \phi_{a,\tau}(O;q,\widehat\eta_{n,k}) - \phi_{a,\tau}(O;q,\eta_\infty) \right|^2 \right] \right\}^{1/2}.
\end{align*}
Hence, by Lemma~\ref{lem:nuisbound},
\begin{align*}
\max_{1\le k\le K} \left\{ \mathbb P \left[ \sup_{q\in\mathcal Q} \left| \phi_{a,\tau}(O;q,\widehat\eta_{n,k}) - \phi_{a,\tau}(O;q,\eta_\infty) \right|^2 \right] \right\}^{1/2} \\
\le C \max_{1\le k\le K} \left( A_{1,n,k,a} + A_{2,n,k,a} + A_{3,n,k,a} \right).
\end{align*}
By condition (A2) and the definitions of
$A_{j,n,k,a}, \ j=1,2,3$, we have $\max_{1\le k\le K}A_{j,n,k,a} = o_p(1).$ Therefore,
\begin{align*}
\sup_{q\in\mathcal Q} \left| \frac{1}{K} \sum_{k=1}^K \frac{K n_k}{n} \mathbb P \left\{ \phi_{a,\tau}(O;q,\widehat\eta_{n,k}) - \phi_{a,\tau}(O;q,\eta_\infty) \right\} \right| =o_p(1).
\end{align*}
Combining the three bounds yields $\sup_{q\in\mathcal Q} \left| M^{\mathrm{cf}}_{n,a,\tau}(q) - M_{a,\tau}(q,\eta_\infty) \right| = o_p(1).$ It follows immediately that \eqref{eq:cons-t2} is $o_p(1)$.

Finally, condition (A1) gives directly $\left| M^{\mathrm{cf}}_{n,a,\tau}(\widehat q_{a,\tau}) \right| = o_p(1),$ so \eqref{eq:cons-t3} is $o_p(1)$.

Combining \eqref{eq:cons-t1}--\eqref{eq:cons-t3}, we obtain $\left| M_{a,\tau}(\widehat q_{a,\tau},\eta^*) \right| = o_p(1).$ Since $c_\delta>0$ is fixed, we have
\begin{align*}
\mathbb P\left( |\widehat q_{a,\tau}-q^*_{a,\tau}|>\varepsilon \right) &\le \mathbb P\left( \left| M_{a,\tau}(\widehat q_{a,\tau},\eta^*) \right| \ge c_\delta \right) \longrightarrow0.
\end{align*}
Since $\varepsilon>0$ was arbitrary, $\widehat q_{a,\tau} \overset{p}{\longrightarrow} q^*_{a,\tau}.$

\end{proof}

\subsection{Proof of Theorem~\ref{Thm:asymp}}
\label{app:proof-asymptotic}

\begin{proof}


Since (A5) and (A6) imply (A1) and (A4), respectively,
Theorem~\ref{Thm:consistency} yields $\widehat q_{a,\tau}\xrightarrow{p}q^*_{a,\tau}$.
Hence, $\mathbb{P}(|\widehat q_{a,\tau}-q^*_{a,\tau}|
\le\delta_n)\to1$ for some deterministic sequence
$\delta_n\downarrow0$.

We first establish a local asymptotic linear expansion of the cross-fitted moment. By condition (A6), $\eta_\infty=\eta^*$. For $q\in\mathcal Q$ satisfying $|q-q^*_{a,\tau}|\le\delta_n$, the same decomposition as in the proof of Theorem~\ref{Thm:consistency} gives
\begin{align}
& M^{\mathrm{cf}}_{n,a,\tau}(q) - M_{a,\tau}(q,\eta^*) - (\mathbb P_n-\mathbb P) \phi_{a,\tau}(\cdot;q,\eta^*) \label{eq:local-decomp} \\ 
=& \frac{1}{K} \sum_{k=1}^K \frac{K n_k^{1/2}}{n} \mathbb G_n^k \left\{ \phi_{a,\tau}(\cdot;q,\widehat\eta_{n,k}) - \phi_{a,\tau}(\cdot;q,\eta^*) \right\} \nonumber \\
& \qquad + \frac{1}{K} \sum_{k=1}^K \frac{K n_k}{n} \mathbb P \left\{ \phi_{a,\tau}(O;q,\widehat\eta_{n,k}) - \phi_{a,\tau}(O;q,\eta^*) \right\}. \nonumber
\end{align}

By Lemma~\ref{lem:qte-emp} and condition (A6),
\begin{align*}
\sup_{|q-q^*_{a,\tau}|\le\delta_n} \left| \frac{1}{K} \sum_{k=1}^K \frac{K n_k^{1/2}}{n} \mathbb G_n^k \left\{ \phi_{a,\tau}(\cdot;q,\widehat\eta_{n,k}) - \phi_{a,\tau}(\cdot;q,\eta^*) \right\} \right| = o_p(n^{-1/2}).
\end{align*}
We next control the second term in \eqref{eq:local-decomp}. By Lemma~\ref{lem:qte-DR}, with $\eta=\widehat\eta_{n,k}$,
\begin{align*}
&
\mathbb P \left\{ \phi_{a,\tau}(O;q,\widehat\eta_{n,k}) - \phi_{a,\tau}(O;q,\eta^*) \right\} \nonumber \\ 
=& \mathbb P\Bigg[ \widehat S_{n,k}(q\mid a,X) \int_0^q \frac{S^*(u-\mid a,X)} {\widehat S_{n,k}(u\mid a,X)} \left\{ \frac{ \pi^*(a\mid X)G^*(u\mid a,X) }{ \widehat\pi_{n,k}(a\mid X) \widehat G_{n,k}(u\mid a,X) } -1 \right\} (\widehat\Lambda_{n,k}-\Lambda^*) (\mathrm du\mid a,X) \Bigg].
\end{align*}
We use the decomposition
\begin{align*}
\frac{ \pi^*(a\mid X)G^*(u\mid a,X) }{ \widehat\pi_{n,k}(a\mid X) \widehat G_{n,k}(u\mid a,X) } -1 = \left\{ \frac{\pi^*(a\mid X)} {\widehat\pi_{n,k}(a\mid X)} -1 \right\} + \frac{\pi^*(a\mid X)} {\widehat\pi_{n,k}(a\mid X)} \left\{ \frac{G^*(u\mid a,X)} {\widehat G_{n,k}(u\mid a,X)} -1 \right\}.
\end{align*}
Accordingly, write $\mathbb P \left\{ \phi_{a,\tau}(O;q,\widehat\eta_{n,k}) - \phi_{a,\tau}(O;q,\eta^*) \right\} = R_{n,k,1}(q)+R_{n,k,2}(q),$ where
\begin{align*}
R_{n,k,1}(q) 
&:= \mathbb P\Bigg[ \widehat S_{n,k}(q\mid a,X) \left\{ \frac{\pi^*(a\mid X)} {\widehat\pi_{n,k}(a\mid X)} -1 \right\} \times \int_0^q \frac{S^*(u-\mid a,X)} {\widehat S_{n,k}(u\mid a,X)} (\widehat\Lambda_{n,k}-\Lambda^*) (\mathrm du\mid a,X) \Bigg],\\ 
R_{n,k,2}(q) 
&:= \mathbb P\Bigg[ \widehat S_{n,k}(q\mid a,X) \frac{\pi^*(a\mid X)} {\widehat\pi_{n,k}(a\mid X)} \times \int_0^q \frac{S^*(u-\mid a,X)} {\widehat S_{n,k}(u\mid a,X)} \\
& \qquad \qquad \qquad \qquad \qquad \qquad \left\{ \frac{G^*(u\mid a,X)} {\widehat G_{n,k}(u\mid a,X)} -1 \right\}(\widehat\Lambda_{n,k}-\Lambda^*) (\mathrm du\mid a,X) \Bigg].
\end{align*}
By the Duhamel equation,
\[
\widehat S_{n,k}(q\mid a,X) \int_0^q \frac{S^*(u-\mid a,X)} {\widehat S_{n,k}(u\mid a,X)} (\widehat\Lambda_{n,k}-\Lambda^*) (\mathrm du\mid a,X) = -\left\{ \widehat S_{n,k}(q\mid a,X) - S^*(q\mid a,X) \right\}.
\]
Therefore, by positivity,
\begin{align*}
|R_{n,k,1}(q)| \le C\, \mathbb P \left| \left\{ \widehat\pi_{n,k}(a\mid X) - \pi^*(a\mid X) \right\} \left\{ \widehat S_{n,k}(q\mid a,X) - S^*(q\mid a,X) \right\} \right|\le C r_{n,q,a,1}.
\end{align*}
Moreover, the ratio form of the Duhamel equation gives
\[
\mathrm d \left\{ \frac{S^*(u\mid a,X)} {\widehat S_{n,k}(u\mid a,X)} -1 \right\} = \frac{S^*(u-\mid a,X)} {\widehat S_{n,k}(u\mid a,X)} (\widehat\Lambda_{n,k}-\Lambda^*) (\mathrm du\mid a,X).
\]
Hence, using positivity again,
\begin{align*}
|R_{n,k,2}(q)| &\le C\, \mathbb P\Bigg| \widehat S_{n,k}(q\mid a,X) \int_0^q \left\{ \frac{G^*(u\mid a,X)} {\widehat G_{n,k}(u\mid a,X)} -1 \right\} \times \mathrm d \left\{ \frac{S^*(u\mid a,X)} {\widehat S_{n,k}(u\mid a,X)} -1 \right\} \Bigg| \le C r_{n,q,a,2}.
\end{align*}
It follows that
\begin{align*}
\sup_{|q-q^*_{a,\tau}|\le\delta_n} \left| \frac{1}{K} \sum_{k=1}^K \frac{K n_k}{n} \mathbb P \left\{ \phi_{a,\tau}(O;q,\widehat\eta_{n,k}) - \phi_{a,\tau}(O;q,\eta^*) \right\} \right| \\ \le C \sup_{|q-q^*_{a,\tau}|\le\delta_n} \left( r_{n,q,a,1} + r_{n,q,a,2} \right) = o_p(n^{-1/2}),
\end{align*}
where the last equality follows from condition (A8).

Combining the two bounds in \eqref{eq:local-decomp} yields
\begin{align}
\sup_{|q-q^*_{a,\tau}|\le\delta_n} \Big| M^{\mathrm{cf}}_{n,a,\tau}(q) - M_{a,\tau}(q,\eta^*) - (\mathbb P_n-\mathbb P) \phi_{a,\tau}(\cdot;q,\eta^*) \Big| = o_p(n^{-1/2}). \label{eq:localAL}
\end{align}

Since $\mathbb P\left( |\widehat q_{a,\tau}-q^*_{a,\tau}| \le\delta_n \right) \longrightarrow1,$ evaluating \eqref{eq:localAL} at $q=\widehat q_{a,\tau}$ gives
\begin{align}
M^{\mathrm{cf}}_{n,a,\tau}(\widehat q_{a,\tau}) &= M_{a,\tau}(\widehat q_{a,\tau},\eta^*) + (\mathbb P_n-\mathbb P) \phi_{a,\tau} (\cdot;\widehat q_{a,\tau},\eta^*) + o_p(n^{-1/2}). \label{eq:qhat-exp}
\end{align}

By condition (A5), $M^{\mathrm{cf}}_{n,a,\tau}(\widehat q_{a,\tau}) = o_p(n^{-1/2}).$ Therefore, \eqref{eq:qhat-exp} implies
\begin{align}
0 = M_{a,\tau}(\widehat q_{a,\tau},\eta^*) + (\mathbb P_n-\mathbb P) \phi_{a,\tau} (\cdot;\widehat q_{a,\tau},\eta^*) + o_p(n^{-1/2}).
\label{eq:main-eq}
\end{align}
Under conditions (A3) and (A7), the map $q \longmapsto \phi_{a,\tau}(\cdot;q,\eta^*)$ is $L_2(\mathbb P)$-continuous at $q^*_{a,\tau}$. Since $\widehat q_{a,\tau}\overset p\longrightarrow q^*_{a,\tau}$ and, by Lemma~\ref{lem:qte-donsker}, the class $\left\{ \phi_{a,\tau}(\cdot;q,\eta^*) : q\in\mathcal Q \right\}$ is $\mathbb P$-Donsker, stochastic equicontinuity gives
\begin{align*}
(\mathbb P_n-\mathbb P) \Big\{ \phi_{a,\tau} (\cdot;\widehat q_{a,\tau},\eta^*) - \phi_{a,\tau} (\cdot;q^*_{a,\tau},\eta^*) \Big\} = o_p(n^{-1/2}).
\end{align*}
Hence, \eqref{eq:main-eq} becomes
\begin{align}
0 = M_{a,\tau}(\widehat q_{a,\tau},\eta^*) + (\mathbb P_n-\mathbb P) \phi_{a,\tau} (\cdot;q^*_{a,\tau},\eta^*) + o_p(n^{-1/2}).
\label{eq:main-fixed}
\end{align}
At the true nuisance value, $M_{a,\tau}(q,\eta^*) = \mathbb P \{\phi_{a,\tau}(O;q,\eta^*)\} = \tau - \mathbb P_F\{T(a)\le q\}.$ Therefore, condition (A7) implies that
$M_{a,\tau}(q,\eta^*)$ is continuously differentiable in a
neighborhood of $q^*_{a,\tau}$, with $\dot M_{a,\tau}(q^*_{a,\tau},\eta^*) = -f_a(q^*_{a,\tau}) \neq0.$ A Taylor expansion around $q^*_{a,\tau}$ gives
\begin{align*}
M_{a,\tau}(\widehat q_{a,\tau},\eta^*) = M_{a,\tau}(q^*_{a,\tau},\eta^*) + \dot M_{a,\tau}(q^*_{a,\tau},\eta^*) (\widehat q_{a,\tau}-q^*_{a,\tau}) + o_p\left( |\widehat q_{a,\tau}-q^*_{a,\tau}| \right).
\end{align*}
Since $M_{a,\tau}(q^*_{a,\tau},\eta^*)=0,$ substituting this expansion into \eqref{eq:main-fixed} yields
\begin{align}
0 = \dot M_{a,\tau}(q^*_{a,\tau},\eta^*) (\widehat q_{a,\tau}-q^*_{a,\tau}) + (\mathbb P_n-\mathbb P) \phi_{a,\tau} (\cdot;q^*_{a,\tau},\eta^*) + o_p\left( |\widehat q_{a,\tau}-q^*_{a,\tau}| \right) + o_p(n^{-1/2}).
\label{eq:pre-rate}
\end{align}

Since $(\mathbb P_n-\mathbb P) \phi_{a,\tau} (\cdot;q^*_{a,\tau},\eta^*) = O_p(n^{-1/2})$ and
$\dot M_{a,\tau}(q^*_{a,\tau},\eta^*)\neq0$, consistency allows the $o_p(|\widehat q_{a,\tau}-q^*_{a,\tau}|)$ term to be absorbed into the leading linear term in \eqref{eq:pre-rate}. Hence, $\widehat q_{a,\tau}-q^*_{a,\tau}=O_p(n^{-1/2}).$ Consequently, $o_p\left( |\widehat q_{a,\tau}-q^*_{a,\tau}| \right) = o_p(n^{-1/2}).$ Solving \eqref{eq:pre-rate} for
$\widehat q_{a,\tau}-q^*_{a,\tau}$ therefore gives
\begin{align*}
\widehat q_{a,\tau}-q^*_{a,\tau} = \frac{1} {f_a(q^*_{a,\tau})} (\mathbb P_n-\mathbb P) \phi_{a,\tau} (\cdot;q^*_{a,\tau},\eta^*) + o_p(n^{-1/2}).
\end{align*}
This establishes the stated asymptotic linear representation.

Finally, $\mathbb P \{\phi_{a,\tau}(O;q^*_{a,\tau},\eta^*)\} = M_{a,\tau}(q^*_{a,\tau},\eta^*) = 0.$ Since the estimating function is square-integrable under positivity,
the central limit theorem gives
\begin{align*}
\sqrt n (\mathbb P_n-\mathbb P) \phi_{a,\tau} (\cdot;q^*_{a,\tau},\eta^*) \rightsquigarrow N\left( 0, \mathbb P \left[ \{ \phi_{a,\tau} (O;q^*_{a,\tau},\eta^*) \}^2 \right] \right).
\end{align*}
Combining this result with the asymptotic linear representation and Slutsky's theorem yields
\begin{align*}
\sqrt n (\widehat q_{a,\tau}-q^*_{a,\tau}) \rightsquigarrow N\left( 0, \frac{ \mathbb P \left[ \{ \phi_{a,\tau} (O;q^*_{a,\tau},\eta^*) \}^2 \right] }{ f_a(q^*_{a,\tau})^2 } \right).
\end{align*}

\end{proof}

\subsection{Proof of Theorem~\ref{Thm:boot_valid}}
\label{app:proof-bootstrap}

\begin{proof}

For each observation $O_i$, let $k(i)$ denote the fold such that
$O_i\in\mathcal O_{n,k(i)}$, and define, on the observed sample, $\widehat\phi_{n,a,\tau}(O_i;q) := \phi_{a,\tau} (O_i;q,\widehat\eta_{n,k(i)}).$ Then we have $M^{\mathrm{cf}}_{n,a,\tau}(q) = \mathbb P_n\widehat\phi_{n,a,\tau}(\cdot;q)$ and $\widehat M^{\mathrm b}_{n,a,\tau}(q) = \mathbb P_n^{\mathrm b} \widehat\phi_{n,a,\tau}(\cdot;q).$ 
Theorem~\ref{Thm:asymp} and its proof imply $\widehat q_{a,\tau}-q^*_{a,\tau} = O_p(n^{-1/2}),\  M^{\mathrm{cf}}_{n,a,\tau}(\widehat q_{a,\tau}) = o_p(n^{-1/2}),$ and, for every deterministic sequence $\delta_n\downarrow0$,
\begin{align}
\sup_{\substack{q\in\mathcal Q: |q-q^*_{a,\tau}|\le\delta_n}} \Big| M^{\mathrm{cf}}_{n,a,\tau}(q) - M_{a,\tau}(q,\eta^*) - (\mathbb P_n-\mathbb P) \phi_{a,\tau}(\cdot;q,\eta^*) \Big| = o_p(n^{-1/2}).
\label{eq:boot-local-expansion-original}
\end{align}
Also, since $\eta_\infty=\eta^*$ by (A6), the proof of Theorem~\ref{Thm:consistency} gives
\begin{align}
\sup_{q\in\mathcal Q} \left| M^{\mathrm{cf}}_{n,a,\tau}(q) - M_{a,\tau}(q,\eta^*) \right| = o_p(1).
\label{eq:boot-global-convergence-original}
\end{align}

We first establish a uniform replacement result for the bootstrap
moment. By definition,
\begin{align*}
\widehat M^{\mathrm b}_{n,a,\tau}(q) - M^{\mathrm{cf}}_{n,a,\tau}(q) 
&= (\mathbb P_n^{\mathrm b}-\mathbb P_n) \widehat\phi_{n,a,\tau}(\cdot;q) \\ 
&= (\mathbb P_n^{\mathrm b}-\mathbb P_n) \phi_{a,\tau}(\cdot;q,\eta^*) + (\mathbb P_n^{\mathrm b}-\mathbb P_n) \left\{ \widehat\phi_{n,a,\tau}(\cdot;q) - \phi_{a,\tau}(\cdot;q,\eta^*) \right\}.
\end{align*}
We show that
\begin{align}
\sup_{q\in\mathcal Q} \left| \sqrt n (\mathbb P_n^{\mathrm b}-\mathbb P_n) \left\{ \widehat\phi_{n,a,\tau}(\cdot;q) - \phi_{a,\tau}(\cdot;q,\eta^*) \right\} \right| = o_{\mathbb P_{\mathrm b}}(1).
\label{eq:boot-score-replacement}
\end{align}

For each $k$, define $G_{n,k}(O) := \sup_{q\in\mathcal Q} \left| \phi_{a,\tau}(O;q,\widehat\eta_{n,k}) - \phi_{a,\tau}(O;q,\eta^*) \right|.$ Since $\eta_\infty=\eta^*$ by (A6), Lemma~\ref{lem:nuisbound}, together with (A2), gives $\max_{1\le k\le K} \mathbb P G_{n,k}^2 = o_p(1).$ For each fixed $k$, conditional on the training sample $\mathcal O_{n,-k}$, the nuisance estimator $\widehat\eta_{n,k}$ is fixed and the observations in $\mathcal O_{n,k}$ are independent of it. Hence, by conditional Markov's inequality, $\max_{1\le k\le K} \mathbb P_n^k G_{n,k}^2 = o_p(1),$ where $\mathbb P_n^k$ denotes the empirical measure over $\mathcal O_{n,k}$.
Define the envelope on the observed sample by $\widehat G_n(O_i) := G_{n,k(i)}(O_i).$ Since $K$ is fixed,
\begin{align*}
\mathbb P_n\widehat G_n^2 &= \sum_{k=1}^K \frac{n_k}{n} \mathbb P_n^k G_{n,k}^2 = o_p(1).
\end{align*}

Conditionally on the observed data, the function class
\[
\widehat{\mathcal G}_{n,a,\tau} := \left\{ \widehat\phi_{n,a,\tau}(\cdot;q) - \phi_{a,\tau}(\cdot;q,\eta^*) : q\in\mathcal Q \right\}
\]
is fixed. On events with probability tending to one under condition (A3), the same foldwise entropy argument as in Lemma~\ref{lem:qte-donsker}, together with the standard entropy closure property for differences and the fact that $K$ is fixed, yields constants $B<\infty$, $C_0\ge e$, and $v_K<\infty$, independent of $n$, such that $\widehat G_n(O_i)\le B$ for every $i$ and
\begin{align*}
\sup_Q N\left( \varepsilon B, \widehat{\mathcal G}_{n,a,\tau}, L_2(Q) \right) \le \left(\frac{C_0}{\varepsilon}\right)^{v_K}, \qquad 0<\varepsilon\le1,
\end{align*}
where $Q$ ranges over probability measures supported on the observed indices. Define
\[
J_K(\delta) := \int_0^\delta \sqrt{1+v_K\log(C_0/u)}\,\mathrm du.
\]
Applying the same refined uniform-entropy maximal-inequality argument as in the proof of Lemma~\ref{lem:qte-emp}, now conditionally on the observed data under the empirical bootstrap law, gives
\begin{align*}
&\mathbb E_{\mathrm b} \left[ \sup_{q\in\mathcal Q} \left| \sqrt n(\mathbb P_n^{\mathrm b}-\mathbb P_n) \left\{ \widehat\phi_{n,a,\tau}(\cdot;q) - \phi_{a,\tau}(\cdot;q,\eta^*) \right\} \right| \right] \\
&\qquad\le CB J_K\left( \frac{ \{\mathbb P_n\widehat G_n^2\}^{1/2} }{B} \right) =o_p(1),
\end{align*}
where we used Jensen's inequality and $\mathbb E_{\mathrm b} [\mathbb P_n^{\mathrm b}\widehat G_n^2] =\mathbb P_n\widehat G_n^2$. Conditional Markov's inequality therefore yields \eqref{eq:boot-score-replacement}. Consequently,
\begin{align}
\sup_{q\in\mathcal Q} \Big| \widehat M^{\mathrm b}_{n,a,\tau}(q) - M^{\mathrm{cf}}_{n,a,\tau}(q) - (\mathbb P_n^{\mathrm b}-\mathbb P_n) \phi_{a,\tau}(\cdot;q,\eta^*) \Big| = o_{\mathbb P_{\mathrm b}}(n^{-1/2}).
\label{eq:boot-moment-replacement}
\end{align}

We next establish bootstrap consistency. By \eqref{eq:boot-global-convergence-original}, \eqref{eq:boot-moment-replacement}, and the empirical-bootstrap tightness of the $\mathbb P$-Donsker class $\left\{ \phi_{a,\tau}(\cdot;q,\eta^*) : q\in\mathcal Q \right\},$ we have 
\begin{align}
\sup_{q\in\mathcal Q} \left| \widehat M^{\mathrm b}_{n,a,\tau}(q) - M_{a,\tau}(q,\eta^*) \right| = o_{\mathbb P_{\mathrm b}}(1).
\label{eq:boot-global-convergence}
\end{align}
By assumption~\ref{Ass:unique_quantile}, $q^*_{a,\tau}$ is a
well-separated zero of $q\mapsto M_{a,\tau}(q,\eta^*)$. Thus, for
every sufficiently small $\varepsilon>0$, there exists
$c_\varepsilon>0$ such that $\inf_{\substack{q\in\mathcal Q: |q-q^*_{a,\tau}|>\varepsilon}} \left| M_{a,\tau}(q,\eta^*) \right| \ge c_\varepsilon.$
Using \eqref{eq:boot-global-convergence} and the bootstrap approximate-solution condition \eqref{eq:B1},
\begin{align*}
\mathbb P_{\mathrm b} &\left( |\widehat q^{\mathrm b}_{a,\tau}-q^*_{a,\tau}| >\varepsilon \right) \\
&\le \mathbb P_{\mathrm b} \left( \sup_{q\in\mathcal Q} \left| \widehat M^{\mathrm b}_{n,a,\tau}(q) - M_{a,\tau}(q,\eta^*) \right| \ge \frac{c_\varepsilon}{2} \right) + \mathbb P_{\mathrm b} \left( \left| \widehat M^{\mathrm b}_{n,a,\tau} (\widehat q^{\mathrm b}_{a,\tau}) \right| \ge \frac{c_\varepsilon}{2} \right) \longrightarrow0.
\end{align*}
Hence, $\widehat q^{\mathrm b}_{a,\tau} - q^*_{a,\tau} = o_{\mathbb P_{\mathrm b}}(1).$ Since $\widehat q_{a,\tau}-q^*_{a,\tau}=o_p(1)$, it follows that
\begin{align}
\widehat q^{\mathrm b}_{a,\tau} - \widehat q_{a,\tau} = o_{\mathbb P_{\mathrm b}}(1).
\label{eq:boot-consistency-qhat}
\end{align}
We can choose a deterministic sequence $\delta_n\downarrow0$ such that $\mathbb P\left( |\widehat q_{a,\tau}-q^*_{a,\tau}| \le\delta_n \right) \rightarrow 1$ and $\mathbb P_{\mathrm b}\left( |\widehat q^{\mathrm b}_{a,\tau}-q^*_{a,\tau}| \le\delta_n \right) \rightarrow 1$ in $\mathbb P$-probability. We now derive a local expansion around $\widehat q_{a,\tau}$. Applying \eqref{eq:boot-local-expansion-original} at $q=\widehat q^{\mathrm b}_{a,\tau}$ and $q=\widehat q_{a,\tau}$ and subtracting gives
\begin{align*}
& M^{\mathrm{cf}}_{n,a,\tau} (\widehat q^{\mathrm b}_{a,\tau}) - M^{\mathrm{cf}}_{n,a,\tau} (\widehat q_{a,\tau}) \\ 
=& M_{a,\tau} (\widehat q^{\mathrm b}_{a,\tau},\eta^*) - M_{a,\tau} (\widehat q_{a,\tau},\eta^*) + (\mathbb P_n-\mathbb P) \Big\{ \phi_{a,\tau} (\cdot;\widehat q^{\mathrm b}_{a,\tau},\eta^*) - \phi_{a,\tau} (\cdot;\widehat q_{a,\tau},\eta^*) \Big\} + o_{\mathbb P_{\mathrm b}}(n^{-1/2}).
\end{align*}
Under (A7), $q\mapsto M_{a,\tau}(q,\eta^*)$ is continuously differentiable near $q^*_{a,\tau}$ with $\dot M_{a,\tau}(q^*_{a,\tau},\eta^*) = -f_a(q^*_{a,\tau}) \neq0.$ Since both $\widehat q^{\mathrm b}_{a,\tau}$ and $\widehat q_{a,\tau}$ converge to $q^*_{a,\tau}$,
\begin{align*}
M_{a,\tau} (\widehat q^{\mathrm b}_{a,\tau},\eta^*) - M_{a,\tau} (\widehat q_{a,\tau},\eta^*) = \dot M_{a,\tau}(q^*_{a,\tau},\eta^*) \left( \widehat q^{\mathrm b}_{a,\tau} - \widehat q_{a,\tau} \right) + o_{\mathbb P_{\mathrm b}} \left( |\widehat q^{\mathrm b}_{a,\tau} - \widehat q_{a,\tau}| \right).
\end{align*}
Moreover, under (A3) and (A7), the map $q\mapsto\phi_{a,\tau}(\cdot;q,\eta^*)$ is $L_2(\mathbb P)$-continuous at $q^*_{a,\tau}$. By Lemma~\ref{lem:qte-donsker} and stochastic equicontinuity,
\begin{align*}
(\mathbb P_n-\mathbb P) \Big\{ \phi_{a,\tau} (\cdot;\widehat q^{\mathrm b}_{a,\tau},\eta^*) - \phi_{a,\tau} (\cdot;\widehat q_{a,\tau},\eta^*) \Big\} = o_{\mathbb P_{\mathrm b}}(n^{-1/2}).
\end{align*}
Therefore,
\begin{align}
M^{\mathrm{cf}}_{n,a,\tau} (\widehat q^{\mathrm b}_{a,\tau}) - M^{\mathrm{cf}}_{n,a,\tau} (\widehat q_{a,\tau}) = \dot M_{a,\tau}(q^*_{a,\tau},\eta^*) \left( \widehat q^{\mathrm b}_{a,\tau} - \widehat q_{a,\tau} \right) + o_{\mathbb P_{\mathrm b}} \left( |\widehat q^{\mathrm b}_{a,\tau} - \widehat q_{a,\tau}| \right) + o_{\mathbb P_{\mathrm b}}(n^{-1/2}).
\label{eq:boot-local-original-around-qhat}
\end{align}
Next, conditional stochastic equicontinuity of the empirical bootstrap process indexed by the same Donsker class gives
\begin{align}
(\mathbb P_n^{\mathrm b}-\mathbb P_n) \Big\{ \phi_{a,\tau} (\cdot;\widehat q^{\mathrm b}_{a,\tau},\eta^*) - \phi_{a,\tau} (\cdot;q^*_{a,\tau},\eta^*) \Big\} = o_{\mathbb P_{\mathrm b}}(n^{-1/2}).
\label{eq:boot-stoch-equicont}
\end{align}
Evaluating \eqref{eq:boot-moment-replacement} at $q=\widehat q^{\mathrm b}_{a,\tau}$ and combining it with \eqref{eq:boot-local-original-around-qhat} and \eqref{eq:boot-stoch-equicont} yields
\begin{align}
\widehat M^{\mathrm b}_{n,a,\tau} (\widehat q^{\mathrm b}_{a,\tau}) = M^{\mathrm{cf}}_{n,a,\tau}& (\widehat q_{a,\tau}) + \dot M_{a,\tau}(q^*_{a,\tau},\eta^*) \left( \widehat q^{\mathrm b}_{a,\tau} - \widehat q_{a,\tau} \right) + (\mathbb P_n^{\mathrm b}-\mathbb P_n) \phi_{a,\tau} (\cdot;q^*_{a,\tau},\eta^*) \nonumber \\
& + o_{\mathbb P_{\mathrm b}} \left( |\widehat q^{\mathrm b}_{a,\tau} - \widehat q_{a,\tau}| \right) + o_{\mathbb P_{\mathrm b}}(n^{-1/2}).
\label{eq:boot-local-expansion}
\end{align}
By condition (A5), $M^{\mathrm{cf}}_{n,a,\tau} (\widehat q_{a,\tau}) = o_p(n^{-1/2}),$ and by \eqref{eq:B1}, $\widehat M^{\mathrm b}_{n,a,\tau} (\widehat q^{\mathrm b}_{a,\tau}) = o_{\mathbb P_{\mathrm b}}(n^{-1/2}).$ Hence, \eqref{eq:boot-local-expansion} implies
\begin{align}
0 = \dot M_{a,\tau}(q^*_{a,\tau},\eta^*) \left( \widehat q^{\mathrm b}_{a,\tau} - \widehat q_{a,\tau} \right) + (\mathbb P_n^{\mathrm b}-\mathbb P_n) \phi_{a,\tau} (\cdot;q^*_{a,\tau},\eta^*) + o_{\mathbb P_{\mathrm b}} \left( |\widehat q^{\mathrm b}_{a,\tau} - \widehat q_{a,\tau}| \right) + o_{\mathbb P_{\mathrm b}}(n^{-1/2}).
\label{eq:bootstrap-root-equation}
\end{align}

The empirical bootstrap process satisfies $(\mathbb P_n^{\mathrm b}-\mathbb P_n) \phi_{a,\tau} (\cdot;q^*_{a,\tau},\eta^*) = O_{\mathbb P_{\mathrm b}}(n^{-1/2}).$ Together with \eqref{eq:boot-consistency-qhat} and $\dot M_{a,\tau}(q^*_{a,\tau},\eta^*)\neq0$, equation \eqref{eq:bootstrap-root-equation} first gives $\widehat q^{\mathrm b}_{a,\tau} - \widehat q_{a,\tau} = O_{\mathbb P_{\mathrm b}}(n^{-1/2}).$ Consequently, $o_{\mathbb P_{\mathrm b}} \left( |\widehat q^{\mathrm b}_{a,\tau} - \widehat q_{a,\tau}| \right) = o_{\mathbb P_{\mathrm b}}(n^{-1/2}).$ Solving \eqref{eq:bootstrap-root-equation} therefore gives
\begin{align*}
\sqrt n \left( \widehat q^{\mathrm b}_{a,\tau} - \widehat q_{a,\tau} \right) = \frac{1} {f_a(q^*_{a,\tau})} \sqrt n (\mathbb P_n^{\mathrm b}-\mathbb P_n) \phi_{a,\tau} (\cdot;q^*_{a,\tau},\eta^*) + o_{\mathbb P_{\mathrm b}}(1).
\end{align*}
This proves the stated conditional asymptotic linear representation.

Finally, the empirical bootstrap central limit theorem therefore gives
\begin{align*}
\sqrt n (\mathbb P_n^{\mathrm b}-\mathbb P_n) \phi_{a,\tau} (\cdot;q^*_{a,\tau},\eta^*) \rightsquigarrow_{\mathbb P_{\mathrm b}} N\left( 0, \mathbb P \left[ \{ \phi_{a,\tau} (O;q^*_{a,\tau},\eta^*) \}^2 \right] \right).
\end{align*}
Combining this result with the conditional asymptotic linear representation and Slutsky's theorem yields
\begin{align*}
\sqrt n \left( \widehat q^{\mathrm b}_{a,\tau} - \widehat q_{a,\tau} \right) \rightsquigarrow_{\mathbb P_{\mathrm b}} N\left( 0, \frac{ \mathbb P \left[ \{ \phi_{a,\tau} (O;q^*_{a,\tau},\eta^*) \}^2 \right] }{ f_a(q^*_{a,\tau})^2 } \right).
\end{align*}

\end{proof}

\section{Additional simulation details}
\label{supp:simulation}


\subsection{Data-generating mechanisms}
\label{app:sim-dgp}

This appendix provides the data-generating mechanisms for the three simulation studies in Section~\ref{sec:sim} of the main paper.


All three simulation studies used a common data-generating framework. For each simulated individual, the baseline covariates \(X_1,\ldots,X_p\) were generated independently from \(\mathrm{Uniform}(-1,1)\). Conditional on \(X\), treatment \(A\) was generated from a Bernoulli distribution with success probability \(\mathrm{expit}\{\eta_A(X)\}\), where \(\mathrm{expit}(x)=\{1+\exp(-x)\}^{-1}\). Under the shape--scale parameterization, \(T\mid A,X\) followed a Weibull distribution with shape \(\beta_T(A,X)\) and scale \(\lambda_T\exp\{\eta_T(A,X)\}\). 
Likewise, \(C\mid A,X\) followed a Weibull distribution with shape \(\beta_C\) and scale \(\lambda_C\exp\{-\eta_C(A,X)/\beta_C\}\). 
We fixed \(\lambda_T=20\) and \(\beta_C=2\), whereas \(\beta_T\), \(\eta_A\), \(\eta_T\), and \(\eta_C\) varied across studies. For each data-generating configuration, \(\lambda_C\) was calibrated separately to achieve a marginal censoring rate of approximately \(25\%\).

Within this common framework, the three studies differed in the
covariate dimension and in the specifications of the treatment,
event-time, and censoring mechanisms, as described below.

\begin{enumerate}
\item Study 1: Benchmark under correct specification.
We set \(p=3\) and used the predictors $\eta_A^{\mathrm{lin}}(X) = 0.2-X_1+0.3X_2-0.2X_3$, $\eta_C^{\mathrm{lin}}(A,X) = 0.2A-0.2X_1+0.15X_2-0.1X_3$, $\eta_T(A,X) = -1+A-X_1+0.3X_2-0.2X_3$, and $\beta_T(A,X)=2$.
These specifications produced a logit-linear treatment mechanism and proportional-hazards event-time and censoring mechanisms. The logistic and Cox working models were therefore correctly specified.

\item Study 2: Robustness under nuisance-model misspecification.
For each of the treatment, event-time, and censoring mechanisms, we considered linear specifications used in Study~1 and nonlinear alternatives defined as follows:
$\eta_A^{\mathrm{nonlin}}(X) = \eta_A^{\mathrm{lin}}(X) + 0.25\left(X_1^2-1/3\right) \allowbreak - 0.20\sin(\pi X_2) + 0.20X_1X_3$, 
$\eta_C^{\mathrm{nonlin}}(A,X) = \eta_C^{\mathrm{lin}}(A,X) + 0.20\left(X_1^2-1/3\right) + 0.20AX_2 \allowbreak - 0.20\sin(\pi X_3)$ 
and 
$\eta_T^{\mathrm{nonlin}}(A,X) = -1-X_1+0.3X_2-0.2X_3 + 0.45\left(X_1^2-1/3 \right)  + 0.35\sin(\pi X_3) \allowbreak  + A\left\{ 0.7-0.8X_1 +0.5\left(X_2^2-1/3\right) \right\} $. For the nonlinear event-time mechanism, we also set $\beta_T(A,X)=2\exp(0.25AX_1)$. 
We considered the following three configurations:
\begin{enumerate}
    \item[(i)] a linear event-time mechanism with nonlinear treatment and censoring mechanisms;
    \item[(ii)] a nonlinear event-time mechanism with linear treatment and censoring mechanisms;
    \item[(iii)] nonlinear treatment, event-time, and censoring mechanisms.
\end{enumerate}
Under the parametric working models used for estimation, scenario~(i) yields a correctly specified event-time survival model but misspecified treatment and censoring models. Scenario~(ii) yields correctly specified treatment and censoring models but a misspecified event-time survival model. These are the two routes to consistency implied by double robustness. All three working models are misspecified in scenario~(iii).

\item Study 3: Flexible nuisance estimation under complex mechanisms.
We set \(p=20\). Only \(X_1,\ldots,X_8\) entered the data-generating mechanisms, while the remaining 12 covariates were noise variables. Treatment was generated using $\eta_A(X) = 0.15 +0.85\sin(\pi X_1) -0.75\left(X_2^2-1/3\right) +0.65X_3X_4-0.55 I (X_5>0) +0.45X_6X_7 -0.35\cos(\pi X_8)$. To avoid extreme propensity scores, this predictor was truncated to the interval \([-2.5,2.5]\). For the event time, we set $\eta_T(A,X) = \eta_{T,0}(X)+A \eta_{T,1}(X),$ where $\eta_{T,0}(X) = -1.25 +0.65\sin(\pi X_1) +0.65\left(X_2^2-1/3\right) -0.55X_3X_4 +0.45 I (X_5>0) -0.35X_6$ and $\eta_{T,1}(X) = 0.55 +0.95\sin(\pi X_1) -0.80X_2X_3 +0.70 I (X_4>0) -0.55\left(X_5^2-1/3\right) +0.45X_6X_7.$ The event-time shape parameter was $\beta_T(A,X) = 2\exp(0.12AX_1-0.08X_2)$. The censoring predictor was $\eta_C(A,X) = 0.25A +0.55\sin(\pi X_1) -0.45\left(X_2^2-1/3\right) +0.45X_3X_4 +0.40A I (X_5>0) -0.30X_6X_8.$ 
\end{enumerate}

\subsection{Estimators and implementation settings}
\label{app:sim-settings}

This appendix provides the implementation details for the three simulation studies in Section~\ref{sec:sim} of the main paper.

When parametric nuisance estimators were used, the propensity score was estimated by logistic regression, and the conditional event-time and censoring survival functions were estimated by Cox proportional hazards models. 
The logistic model included an intercept and linear main effects for all baseline covariates. Both Cox models included treatment and all baseline covariates as main effects, with the censoring model treating \(1-\Delta\) as the event indicator. No nonlinear terms or interactions were included in these parametric working models.
A working model was regarded as correctly specified when the corresponding data-generating mechanism belonged to that model class. 

We considered the following estimators.
\begin{enumerate}
    \item \textbf{Naive.}
    The naive estimator ignored censoring and treated \(Y\) as the event time, estimating \(q_{a,\tau}\) by the empirical \(\tau\)-quantile of \(Y\) among subjects with \(A=a\).

    \item \textbf{Complete-case.}
    The complete-case estimator discarded censored observations and estimated \(q_{a,\tau}\) by the empirical \(\tau\)-quantile among subjects with \(A=a\) and \(\Delta=1\).

    \item \textbf{IPCW.}
    The IPCW estimator combined inverse propensity-score and inverse censoring weighting. Specifically, each uncensored event time in treatment arm \(a\) was assigned a weight proportional to \( \{ \widehat\pi(a \mid X_i) \widehat G(Y_i\mid A_i,X_i) \}^{-1}, \) and \(q_{a,\tau}\) was estimated as the corresponding weighted empirical \(\tau\)-quantile. Both nuisance models were fitted to the full sample.

    \item \textbf{Cox-Std.}
    The Cox standardization estimator fitted a Cox model for the conditional event-time survival function, averaged the predicted survival probabilities over the empirical covariate distribution to obtain the marginal treatment-specific survival curve, and inverted this curve to estimate \(q_{a,\tau}\). For Cox-Std, the event-time model was fitted to the full sample. Quantiles were obtained on the same time grid used for EIFgrid by minimizing the absolute difference between the standardized survival estimate and \(1-\tau\).

    \item \textbf{2SKM.}
    The two-step Kaplan--Meier estimator \citep{sant2016program} combined inverse propensity score weighting with arm-specific Kaplan--Meier estimation to estimate the treatment-specific distribution under right censoring, which was then inverted to obtain \(q_{a,\tau}\). The estimator was implemented using the Kaplan--Meier weighting and quantile-inversion routines of the R package \texttt{kmte}.

    \item \textbf{EIFgrid.}
    The proposed EIFgrid estimator evaluated the cross-fitted EIF-based estimating equation on a grid of $200$ equally spaced time points between \(0.1\) and the empirical \(98\)th percentile of the observed follow-up times. Grid points beyond the largest uncensored event time were removed, and the remaining point with the smallest absolute estimating-equation residual was selected. Five-fold cross-fitting was used. Folds were formed by random allocation within strata defined by the event indicator \(\Delta\). 

    \item \textbf{EIFiter.}
    The proposed EIFiter estimator was initialized at the EIFgrid estimate and performed a single update of the iterative procedure in Studies 1 and 2. The weighted \(L_1\) subproblem was implemented using \texttt{quantreg::rq}.
\end{enumerate}

\vspace{-0.15cm}

The naive and complete-case estimators were included as simple reference methods to illustrate the impact of ignoring or discarding censored observations. IPCW and Cox-Std were included to assess sensitivity to different nuisance-model components. The 2SKM estimator is a closely related existing approach for distributional and quantile treatment effects with right-censored outcomes, and therefore serves as a natural benchmark. The two implementations, EIFgrid and EIFiter, use the same EIF-based estimating equation and nuisance estimators, differing only in the numerical procedure used to obtain \(\widehat q_{a,\tau}\). Study 1 included all seven estimators. Study 2 included IPCW, Cox-Std, 2SKM, EIFgrid, and EIFiter. Study 3 included EIFgrid-Cox, EIFgrid-RF, and 2SKM.

In Study 3, EIFgrid-Cox and EIFgrid-RF used the same EIF-based estimating equation and five-fold cross-fitting but estimated the nuisance functions using parametric models and random forests, respectively. For EIFgrid-RF, the propensity score was estimated using a probability forest implemented in \texttt{ranger}, whereas the event-time and censoring survival functions were estimated using survival forests implemented in \texttt{randomForestSRC}. All 20 baseline covariates were included, with treatment additionally included in the two survival forests. Each forest used 300 trees and a node-size parameter of 10. The numbers of candidate variables considered at each split were 8, 8, and 4 for the propensity, event-time, and censoring forests, respectively.

For all studies, we used \(B=500\) Monte Carlo replications with sample size \(n=1000\). We report results for the quantile levels \(\tau\in\{0.2,0.3,0.4,0.5,0.6,0.7\}\). For each data-generating configuration, the censoring scale parameter \(\lambda_C\) was calibrated using a separate Monte Carlo sample of size 100,000 to achieve approximately 25\% marginal censoring and was then held fixed across replications. The true values of \(q_{1,\tau}\), \(q_{0,\tau}\), and \(\Delta_\tau\) were approximated by a large Monte Carlo sample of size 300,000 generated from the corresponding uncensored potential event-time distributions. For point estimation, we report the empirical bias and Monte Carlo standard deviation of \(\widehat\Delta_\tau\) across the \(B\) replications. For inference, we report the empirical coverage of nominal 95\% Wald and fixed-nuisance percentile bootstrap confidence intervals for \(\Delta_\tau\). 

For Wald inference, the marginal density at \(\widehat q_{a,\tau}\) was estimated by a two-point finite difference of the estimated treatment-specific marginal survival curve. We selected the grid point nearest \(\widehat q_{a,\tau}\) and used the points three grid indices to its left and right, truncating the indices at the grid boundaries. The resulting negative slope was bounded below by \(10^{-4}\). The QTE standard error was calculated as the sample standard deviation of the difference between the two estimated treatment-specific influence functions, divided by \(\sqrt{n}\).

Each fixed-nuisance percentile bootstrap interval was based on 299 resamples. In each resample, \(n\) observation indices were sampled with replacement. The same resampled indices were used for both treatment levels, and each treatment-specific quantile was obtained by minimizing the absolute bootstrap estimating-equation residual over the original grid. The confidence limits were the empirical 2.5th and 97.5th percentiles of the resulting bootstrap QTE estimates.

In Studies 1 and 2, the empirical coverage probabilities of EIFgrid and EIFiter were similar for both the Wald and fixed-nuisance bootstrap intervals, so inference results are reported for EIFgrid in Studies 1 and 2 and for EIFgrid-RF in Study 3.